\documentclass[12pt,a4paper,reqno]{article}
\usepackage{pgfplots}
\usepgfplotslibrary{groupplots}
\pgfplotsset{compat=1.17}

\usepackage{amssymb,amsmath,amsfonts,eurosym,geometry,ulem,graphicx,caption,color,setspace,comment,caption,pdflscape,subfigure,array,hyperref,amsmath,amsthm,float,ascmac,bm,tikz,lipsum,sgamevar,natbib,url,enumerate}
 
\usepackage{tcolorbox}
\tcbuselibrary{theorems}

\usepackage{colortbl}

\usetikzlibrary{decorations.pathreplacing}
\usepackage[T1]{fontenc}
\usepackage{newpxmath}
\usepackage{newpxtext}
 \usepackage{diagbox}
 \usepackage{threeparttable}
\usetikzlibrary{patterns}
\definecolor{cdPool}{RGB}{144,170,217}
\definecolor{cdBlue}{RGB}{70,114,191}
\definecolor{cdNavy}{RGB}{42,68,115}
\definecolor{cdOrange}{RGB}{234,127,63}
\tikzset{
  cd figure/.style={font=\footnotesize, line cap=butt, line join=round},
  cd axis/.style={black,line width=1.05pt},
  cd tick/.style={black,line width=1.05pt},
  cd pool/.style={cdPool,line width=7pt},
  cd curve/.style={cdBlue,line width=1.05pt},
  cd original/.style={cdNavy,line width=1.05pt},
  cd guide/.style={cdOrange,line width=.85pt,densely dotted},
  cd note/.style={font=\footnotesize},
  cd blue label/.style={text=cdBlue,font=\footnotesize},
  cd orange label/.style={text=cdOrange,font=\footnotesize}
}

\usepackage[titletoc]{appendix}

\usepackage[immediate]{silence}
\usepackage{sectsty}
\DeactivateWarningFilters[temp]

\allowdisplaybreaks

\newtheorem{theorem}{Theorem}[]

\theoremstyle{definition}
\newtheorem{corollary}{Corollary}
\newtheorem{definition}{Definition}
\newtheorem{assumption}{Assumption}
\newtheorem{proposition}{Proposition}
\newtheorem{lemma}{Lemma}

\newcommand{\mR}{\mathbb{R}}
\newcommand{\mE}{\mathbb{E}}
\newcommand{\mN}{\mathbb{N}}
\newcommand{\mP}{\mathbb{P}}
\newcommand{\mF}{\mathbb{F}}

\newcommand{\mV}{\mathbb{V}}

\newcommand{\mS}{\mathbb{S}}

\usetikzlibrary{calc}
\usetikzlibrary{positioning}
\usetikzlibrary{matrix,fit}

\makeatletter
\let\@makefntextOring\@makefntext
\def\@makefntext#1{\@makefntextOring{\baselineskip=15pt#1}}
\makeatother

\definecolor{navyblue}{rgb}{0.0, 0.0, 0.5}
\definecolor{green}{rgb}{0.2, 0.5, 0.2}

\hypersetup{
    colorlinks=true,
    citecolor=navyblue,
    linkcolor=navyblue,
    urlcolor=navyblue,
}

\def\citeapos#1{\citeauthor{#1}\textcolor{navyblue}{'s} (\citeyear{#1})}
\usepackage{multirow}

\usepackage{lscape}

\usepackage{booktabs}
\usepackage{multirow}
\usepackage{quoting}

\usepackage{etoolbox}
\patchcmd{\thanks}{#1}{\protect\doublespacing}{}{}

\usepackage{silence}
\DeclareFontShape{OT1}{cmr}{m}{n}{<->cmr10}{}
\usepackage{fix-cm}

\usepackage{subfiles}
\usepackage{xr}
\usepackage{titlesec}

\begin{document}

\begin{titlepage}

\title{Coasian Delegation\thanks{\protect Initial draft: December 2026. We are grateful to Piotr Dworczak, Nathan Hancart, Bård Harstad, Johannes Hörner, Stephen Morris, Antonio Penta, Juuso Välimäki, and Alex Wolitzky as well as the audience at the University of Oslo for insightful comments.
Shirakawa acknowledges the financial support from Funai Foundation for Information Technology.
All errors are our own.}}
\author{
Mikael Mäkimattila\thanks{University of Oslo and GRAPE. Email: \url{m.p.e.makimattila@econ.uio.no}.}
\and 
Ryo Shirakawa\thanks{Massachusetts Institute of Technology. Email: \url{shira723@mit.edu}.}
} 

\date{\today}

\maketitle

\begin{abstract}
We study repeated delegation to an agent who privately observes a persistent type and prefers higher actions than the principal. The principal chooses which actions to allow in each period but cannot commit to future delegation rules. The agent may therefore conceal information to preserve her discretion. We show that, when players are sufficiently patient, delegation in a natural class of Markov equilibria takes the form of bottom skimming. A large interval of the highest types pool at a cap, and over time, small groups separate from the bottom of this pool by choosing actions below the cap, after which the principal takes control of their decisions. The principal trades off faster learning through skimming against tighter control. We show that she resolves this trade-off by granting less discretion than she would under commitment. The inability to commit thus harms not only the principal but also almost every type of agent.

\vspace{0in}
\end{abstract}
\setcounter{page}{0}
\thispagestyle{empty}
\end{titlepage}

\newcolumntype{C}[1]{>{\centering\arraybackslash}p{#1}}
\onehalfspacing

\setlength{\abovedisplayskip}{5pt}
\setlength{\belowdisplayskip}{5pt}


\newpage
\section{Introduction}

A principal may wish to delegate a decision to an agent when the agent is better informed about the decision at hand. If their interests are imperfectly aligned, however, the principal also has reason to limit the agent’s discretion. For example, a regulated firm may know more about its production costs than the regulator does, yet prefer to charge a higher price at any given cost. Similarly, a division within a firm may be better informed than headquarters about its spending needs, yet prefer to spend more than headquarters would like. The delegation literature studies how much discretion the principal should grant in such settings and under what conditions simple delegation rules, such as price caps or spending limits, are optimal.

While the canonical delegation model is static, many delegation relationships are long-term. In such relationships, the agent's choices may reveal the very information that led the principal to delegate in the first place. To the extent that this information remains relevant, what the principal learns today may change how much discretion she wishes to grant tomorrow. Consider, for example, a division whose spending needs persist from one year to the next. Spending less than its budget may reveal that the division's needs are modest, giving headquarters an incentive to set next year's budget below what the division actually spent this year. Anticipating the cut, the division may instead exhaust its budget. How, then, should headquarters delegate spending decisions?

We study \emph{Coasian delegation}: repeated delegation with persistent private information and limited intertemporal commitment. In our model, the agent privately observes a type that remains fixed over time and determines the principal's preferred action, while the agent prefers an action higher by a constant amount. In each period, the principal chooses a set of feasible actions and the agent selects from it. The principal observes the agent's choice but cannot commit to future delegation sets. We ask how the resulting ratchet effect shapes the allocation of discretion and the revelation of private information over time.

Our first main result (Theorem \ref{thm: equilibrium partition}) shows that, when players are sufficiently patient, delegation in a natural class of Markov equilibria  takes the form of \emph{bottom skimming}. In each period, the principal sets a cap at which a large interval of the highest types pool. As long as learning continues, small groups of types separate from the bottom of this interval by choosing actions below the cap. The principal then withdraws discretion from these types, imposing a common action on each such group in all subsequent periods. The lowest types are the first to forgo future discretion: their preferred actions lie furthest below the cap, making it particularly costly for them to pool there. Only the types who continue to pool at the cap may be screened further.

The interval of types who remain pooled at the cap even in the long run is larger than under optimal one-shot delegation. For example, with uniformly distributed types, this interval is twice as large in the patient limit. Under general log-concave distributions, the principal learns as much as she would from a single decision under a static-optimal delegation to an agent with twice the bias (Corollary \ref{cor: limit partition}). Thus, even with infinitely many periods to screen the agent, the principal learns less than static delegation. 

Our second main result concerns the discretion the principal grants. As a benchmark, we show that a principal who can commit to future delegation rules finds it optimal to repeat the optimal one-shot delegation set in every period, regardless of what she learns. Theorem \ref{thm: equilibrium delegation} shows that limited commitment leads to more restrictive delegation. In a principal-optimal equilibrium, the discounted average action of every type lies strictly below the optimal one-shot cap. As a consequence, almost every agent type strictly prefers that the principal have commitment power (Corollary \ref{cor: welfare}).

To understand this result, consider the trade-off the principal faces in setting the cap. Under Coasian delegation, the pool at the cap includes lower types than under optimal one-shot delegation. The principal's preferred action for this pool is therefore lower, giving her an incentive to reduce the cap. At the same time, a higher cap makes it more costly for the lowest types to remain in the pool and thus encourages them to separate earlier. The principal therefore trades off the benefit of faster learning against the cost of allowing a higher action today.

To characterize how the principal resolves this trade-off, we exploit the observation that the mass of types skimmed in each period vanishes uniformly as players become arbitrarily patient. This allows us to formulate the limiting problem as a continuous-time optimal control problem in which the principal chooses the cap and the speed of learning, linked by the agent's incentive compatibility constraint. In this limiting problem, we show that the principal sets the cap above her preferred action for the pool to accelerate learning, but never as high as the optimal one-shot cap.

Our results have implications for the design of regulatory policies and the allocation of discretion within organizations. Returning to our budgeting example, headquarters may optimally respond to the prospect of divisions exhausting their budgets by imposing tighter spending limits than in a one-shot relationship. Similarly, a regulator may find it optimal to impose a tighter price cap, anticipating that even a firm with relatively low production costs may charge the highest permissible price to avoid tighter regulation in the future.

We also provide a rationale for institutional arrangements that limit the principal's ability to revise delegation rules. For example, the U.S. Department of Defense has advised against reducing future funding for programs whose managers release unused funds for other purposes.\footnote{See Robert F. Hale and Frank Kendall, "Department of Defense Management of Unobligated Funds; Obligation Rate Tenets," U.S. Department of Defense memorandum, September 10, 2012, pp. 1--2.} Our analysis suggests that such assurances, if credible, may benefit both headquarters and program managers. A similar rationale applies to multiyear price caps, which allow firms to lower their prices without immediately facing tighter regulation.

Finally, consider how our analysis relates to the Coase conjecture. In durable-good monopoly, the seller has an incentive to lower the price once high-valuation buyers have purchased. Since buyers anticipate this, the seller effectively competes with her future selves, driving down prices. In our setting, limited commitment similarly undermines the principal's ability to screen: because the principal will want to exploit revealed information, she cannot credibly promise the future discretion needed to elicit it. Unlike in durable-good monopoly, however, limited commitment also harms the agent. Buyers of durable goods delay their purchases in anticipation of more favorable terms, whereas the agent in Coasian delegation delays revelation to avoid less favorable ones.

The organization of this paper is as follows. After reviewing the related literature, we introduce the model in Section \ref{sec: model}. Section \ref{sec: main} presents our main results and sketches their proofs. In Section \ref{sec: discussion}, we discuss the model, and Section \ref{sec: conclusion} concludes. All proofs are in the Appendix. 

\subsection{Literature}

This paper belongs to the literature on the Coase conjecture and, more broadly, Coasian dynamics under limited commitment. Starting from \citet{coase1972durability}, the classical durable-good monopoly literature studies how limited intertemporal commitment constrains the monopolist's market power; see, among others, \citet{stokey1981rational}, \citet{bulow1982durable}, \citet{fudenberg1985infinite}, \citet{gul1986foundations}, and \citet{ausubel1989reputation}. Recent work studies the robustness of this logic to richer environments. For example, \citet{board2014outside} show that any positive outside option can induce monopoly pricing as a unique equilibrium outcome, while \citet{nava2019differentiated} find a robust version of the Coase conjecture with differentiated durable goods and claim that market clearing is the essence of the Coasian insight.\footnote{For other recent studies on this topic, see also \citet{brzustowski2023smart}, \citet{li2022sequentially}, \citet{ortner2017durable}, \citet{laiho2026coasian}, \citet{kostadinov2026regret}, \citet{horner2026dynamic}, and \citet{wang2026coasian}, as well as those discussed below.} Relative to the standard Coasian dynamics of durable-good monopoly, where the buyer exits the market upon purchasing the good, the agent in our model continues to interact with the principal in all subsequent periods. Consequently, information revealed through current interactions affects the terms of future interactions, generating a ratchet effect as in \citet{freixas1985planning}, \citet{laffont1988dynamics}, and \citet{hart1988contract}. We identify an analogous effect in delegation, where limited commitment weakens the principal's screening power. Our contribution is to examine the implications of this effect for the allocation of discretion and welfare, which are less well understood in the literature. 

Another literature to which our paper relates is on delegation problems. Following \citet{holmstrom1980theory} and \citet{melumad1991communication}, this literature studies how an uninformed principal should delegate an action of a privately informed but biased agent. For example, \citet{alonso2008optimal} characterize optimal delegation in canonical one-dimensional environments, while \citet{kovavc2009stochastic}, \citet{amador2013theory}, and \citet{kolotilin2025persuasion} develop a more general approach and provide conditions for interval delegation to be optimal. More recently, \citet{kleiner2022optimal} gives a general characterization of optimal delegation, including multidimensional environments, by characterizing the class of feasible indirect utility functions of the agent. Our analysis requires substantially different techniques especially due to the sequential optimality constraints. For example, in contrast to what \citet{kleiner2021extreme} show, the set of equilibrium payoff functions need not be convex, and one cannot reduce our problem to a simple linear program.   

More related is the growing literature on dynamic delegation problems. \citet{guo2016dynamic} studies the delegation of experimentation, \citet{alonso2007relational}, \citet{lipnowski2020repeated}, and \citet{bag2026signaling} study repeated delegation problems where the private types are independent across time, \citet{guo2021dynamic} characterize optimal dynamic allocation without transfers when private values evolve over time, and \citet{chen2022dynamic} studies a continuous-time delegation problem in which the state follows a Brownian motion and the principal has full commitment power. Among others, the paper by \citet{ali2023sequential} is relatively close to ours. They study a sequential veto bargaining game in which the principal makes a single proposal in each period to an agent with veto power. They show that the commitment payoff, characterized by the static delegation problem studied by \citet{kartik2021delegation}, can be approximately attained through a "leapfrogging" strategy. In our setting, the principal sequentially chooses delegation sets, the relationship continues after each action, and a strict commitment gap persists even in the patient limit. 

Our model is also related to the literature on dynamic strategic communication. Among others, \citet{golosov2014dynamic} study a repeated version of \citeapos{crawford1982strategic} cheap talk with persistent private information, and show that repeated communication may substantially improve information transmission relative to static cheap talk. In particular, some environments admit fully revealing equilibria through non-monotone communication, where distant types initially pool and separate only later. In Section \ref{sec: discussion}, we discuss a connection between Coasian delegation and dynamic cheap talk. However, repeated interaction has contrasting welfare implications in the two settings. While repeated communication can benefit the principal relative to static cheap talk, the principal is generally worse off under Coasian delegation than under static delegation. 

Finally, this paper contributes to the literature on mechanism design with limited commitment. \citet{skreta2006sequentially}, \citet{skreta2015optimal}, and \citet{doval2024optimal} study sequential mechanism design problems under limited commitment in the context of durable-good monopoly. Our analysis parallels this agenda in an environment without transfers, where the designer instead uses discretion as the screening instrument. Recent papers such as \citet{bester2001contracting}, \citet{bester2007contracting}, \citet{sugaya2021revelation}, and \citet{doval2022mechanism} study revelation principles and canonical representations for dynamic mechanism design under imperfect or limited commitment. In our setting, the canonical mechanisms of \citet{doval2022mechanism} (with deterministic disclosure rules) can be represented by delegation sets that allow multiple, distinctly labeled copies of the same action. The proofs of our main results extend to this richer class of mechanisms under the corresponding equilibrium refinement. 

\section{Model}\label{sec: model}

Coasian delegation problems are repeated delegation problems with two features: persistent private information and limited intertemporal commitment. 

There are two players, a principal and an agent. At the outset, the agent privately observes a type $\theta\in \Theta=[0,1]$, drawn from a commonly known distribution with cumulative distribution function $\mF$. The type remains fixed throughout the relationship. We assume that $\mF$ has a continuously differentiable density $f$ that is strictly positive on $\Theta$. We maintain the following assumption throughout.

\begin{assumption}\label{assump: log-concave}
    The density function $f$ is log-concave.
\end{assumption} 

Time is discrete and infinite. At period $t\in \{1,2,\dots\}$, the principal chooses a nonempty, measurable, and compact \emph{delegation set} $D_{t}\subset A$, where $A\subset \mR$ is a sufficiently large set of actions.\footnote{The proofs extend to menus of lotteries over actions, $D_{t}\subset\Delta(A)$, under the conditions stated after Definition \ref{def: monotone PBE}.} Assume $A$ is compact and convex. The agent then selects an action $a_{t}\in D_{t}$. Each action $a\in A$ gives flow payoffs 
\begin{align*}
    u_{P}(a,\theta) &= 2a\theta - a^{2}, \\
    u_{A}(a,\theta) &= 2a(\theta+\beta) - a^{2}, 
\end{align*}
respectively, where $\beta>0$ represents a constant bias. Both players maximize expected discounted payoffs with a common discount factor $\delta\in(0,1)$.  

The delegation literature typically formulates preferences in terms of quadratic loss functions, namely $-(a-\theta)^{2}$ for the principal and $-(a-\theta-\beta)^{2}$ for the agent. However, the two representations differ only by terms independent of the action, $\theta^{2}$ and $(\theta+\beta)^{2}$, and thus induce the same preferences. We use both representations throughout, depending on which is more convenient. 

A public history at the beginning of period $t$ consists of a sequence of delegation sets and chosen actions, $h_{t}=(D_{s}, a_{s})_{s\leq t-1}$. The principal's period-$t$ (pure) strategy is a measurable mapping $\sigma_{t}:H_{t}\to 2^{A}$, and the agent's is a measurable mapping $\alpha_{t}:H_{t}\times 2^{A}\times \Theta\to A$, where $H_{t}$ is the space of all period-$t$ public histories. Write $\sigma=(\sigma_{t})_{t}$ and $\alpha=(\alpha_{t})_{t}$ for their strategies. 

We study (pure-strategy) Markov perfect Bayesian equilibrium (henceforth MPBE) of this game, which is a pair of a strategy profile $(\sigma,\alpha)$ and a belief system $\mu:\bigcup_{t} H_{t}\to \Delta\Theta$ assigning a posterior distribution to each public history. The principal's strategy at each history depends only on her current belief, and the agent's action depends only on this belief, the delegation set, and her type. Strategies must be sequentially optimal. Following any delegation set, including one that the principal offers off the equilibrium path, beliefs are updated according to Bayes' rule whenever applicable. We assume that, if an action is chosen by no type in the support, the principal assigns probability one to the lowest type in the support of the current belief.\footnote{As we show in Proposition \ref{prop: pooling} in the Appendix, without any restriction on off-path beliefs, then for sufficiently large $\delta$, we can always construct an equilibrium in which all agent types pool on a common action at every history. Our restriction rules out this trivial equilibrium.}

\subsection{Commitment}\label{subsec: commitment} 

We first discuss a benchmark where the principal has intertemporal commitment power: she can commit to her entire strategy at the very beginning of the game. To characterize the optimal commitment policy, consider the one-period version of our model, which reduces to the classic delegation problem studied by \citet{holmstrom1980theory},  \citet{melumad1991communication}, and \citet{amador2013theory}. 

Let $D^{*}\subset A$ denote an optimal delegation set in this static problem. Under log-concavity of Assumption \ref{assump: log-concave}, an interval delegation set is optimal even when the principal can offer lotteries over actions \citep{kleiner2022optimal}. In particular, if $\mE[\theta]>\beta$, it is optimal to impose a cap $D^{*}=[0,c^{*}+\beta]$, where the cutoff $c^{*}$ solves $ \mE[\theta|\theta\geq c^{*}]=c^{*}+\beta$.  Types $\theta<c^{*}$ choose their ideal actions $\theta+\beta$ and therefore reveal their types, while types $\theta\geq c^{*}$ pool at the cap $c^{*}+\beta$. The optimal cap therefore coincides with both the cutoff type's ideal action and the principal's preferred action conditional on the agent choosing the cap. If instead $\mE[\theta]\leq\beta$, it is optimal to give no discretion to the agent, so that $D^{*}=\{\mE[\theta]\}$.

The following result shows that, with commitment, the principal cannot improve upon repeating the optimal one-shot delegation set in every period.

\begin{proposition}\label{prop: commitment}
    Suppose that the principal can commit to her strategy. Then, it is optimal for her to post a static-optimal delegation set $D^{*}$ at every history. 
\end{proposition}

To see the intuition, consider any dynamic delegation rule and imagine drawing a period $t$ at random with probability $(1-\delta)\delta^{t-1}$. This induces a lottery over actions. The resulting menu of lotteries is incentive compatible because each type can mimic the entire action path of any other type. Since allowing lotteries does not improve the static optimum, the principal cannot improve on offering $D^{*}$ in every period. An analogous observation is made in various contexts, such as in \citet{laffont1988dynamics}: with persistent private information, commitment eliminates dynamics and the ratchet effect. 

The commitment payoff is typically not attainable under limited commitment, even approximately. To see the intuition, assume $D^{*}$ is a non-degenerate interval. If a sequence of PBEs asymptotically induces the commitment payoff, then the agent's actions must converge to her preferred action in $D^{*}$. Hence, for a positive measure of types, the principal can infer the type almost perfectly from the first-period action and secure a continuation payoff arbitrarily close to her first-best payoff of zero. However, all future actions remain close to $\theta+\beta$ and her continuation loss in quadratic form is at least $\beta^{2}$. This contradicts the principal's sequential optimality. Note, however, that there is no commitment gap if $D^{*}$ is a singleton, because no information is revealed and the principal has no incentive to revise her policy at any history. 

\subsection{Equilibrium refinement}\label{subsec: refinement} 

We focus on monotone equilibria for the reasons discussed below. Similar restrictions have been imposed, for example, by \citet{krishna2001model} and \citet{kartik2009strategic} in models of strategic communication. 

\begin{definition}\label{def: monotone PBE}
    An MPBE is \emph{monotone} if, at every history and for every delegation set, higher types in the support of the principal's current belief choose weakly higher actions.
\end{definition}

If two types choose the same action, every type between them must choose it as well. It follows that the agent's choices partition the support into intervals at every on-path history.\footnote{The proofs also go through if the principal offers lotteries over actions and observes which lottery the agent chooses. In this case, we require that higher types choose weakly higher actions in expectation and that the types choosing any given lottery form an interval.}

We focus on monotone equilibria for two reasons. The first is tractability. In each period, the principal faces a mechanism design problem of choosing a delegation set, and the posterior beliefs induced by the agent's actions can be arbitrarily complex. For example, \citet{laffont1988dynamics} show that even a two-period contracting problem can exhibit \emph{infinite reswitching}, in which the choice alternates between two actions infinitely often, so the set of types choosing either action consists of infinitely many disjoint intervals. By ensuring that the agent's choices partition the type space into intervals, monotonicity preserves the log-concavity of the principal's beliefs at continuation histories. 

Second, we view monotonicity as a natural equilibrium selection. Since the agent's flow preferences satisfy single crossing, higher types have a greater incentive to choose higher actions. Yet expectations about future delegation sets may reverse this ordering through self-fulfilling beliefs. If the principal interprets a lower action as evidence of a higher type, she may respond by allowing higher actions in the future, which in turn makes choosing the lower action today particularly attractive to higher types. In our budgeting example, this would mean that a division with greater spending needs spends less today precisely because headquarters interprets lower spending as a sign of greater needs.  

This consideration is particularly relevant off the equilibrium path. Suppose, for example, that the principal currently imposes a common action on all types but considers allowing a slightly lower action as well. Without monotonicity, she might expect that it is the highest types who would choose the lower action. Such expectations may discourage the principal from granting discretion in the first place. We find equilibria that rely on such sophisticated coordination of beliefs less economically compelling.

The restriction serves only to strengthen Theorem \ref{thm: equilibrium partition} from an existence result to a characterization of all equilibria. Without it, there would still exist a class of equilibria with the structure described in Theorem \ref{thm: equilibrium partition}, within which all subsequent results such as Theorem \ref{thm: equilibrium delegation} would continue to hold. 

\section{Main results}\label{sec: main} 

This section presents our main results. We are interested in the equilibria when $\delta$ is large, which is where the game is the most different from static delegation problems. 

Let $\mathcal{P}_{t}$ denote the \emph{information partition} of the type space $[0,1]$ after period $t$. Two types belong to the same element of $\mathcal{P}_{t}$ if they have chosen the same actions through period $t$ and hence the principal cannot yet distinguish between them. By monotonicity, each element of $\mathcal{P}_{t}$ is an interval. Moreover, $\mathcal{P}_{t}$ is a refinement of $\mathcal{P}_{t-1}$.\footnote{In the proof, we use the following notation. At each on-path history $h_{t}$, we let $\Theta(h_{t})$ denote the support of the principal's posterior $\mF(\theta|h_{t})$ and $\mathcal{P}_{t}(h_{t})$ the partition of $\Theta(h_{t})$ induced by the agent's period-$t$ choice. We sometimes represent intervals by their closures, so that adjacent intervals may share an endpoint.} We say that an interval is \emph{absorbing} if it is never refined in subsequent periods.

The first theorem shows that the equilibrium information partitions have a \emph{bottom skimming} property.\footnote{We prove the existence of a monotone MPBE in the Appendix.}  

\begin{theorem}\label{thm: equilibrium partition}
    Suppose that $\delta$ is sufficiently large. Then, for any monotone MPBE, at each period $t$, $\mathcal{P}_{t}$ contains at most one non-absorbing interval. If there is one, it is at the top. 
\end{theorem} 

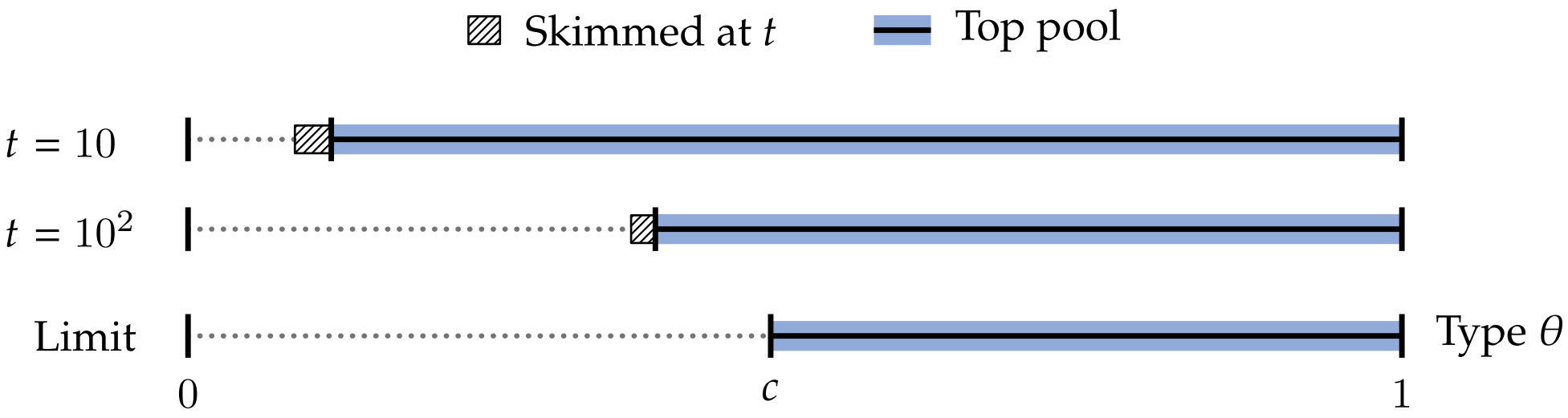
\begin{figure}[htbp]
\centering
\begin{tikzpicture}[
    cd figure,x=1cm,y=1cm,
    bar/.style={cd axis,line width=1.3pt},
    tick/.style={cd tick,line width=1.3pt},
    past/.style={black!55,line cap=round,line width=1.2pt,
                 dash pattern=on 0pt off 2.65pt}]
  \newcommand{\skimbox}[3]{%
    \begin{scope}[shift={(#1,#3)},x=1pt,y=1pt]
      \pgfmathsetmacro{\boxwidthpt}{(#2-#1)*28.45274}
      \begin{scope}
        \clip (0,-3.25) rectangle (\boxwidthpt,3.25);
        \foreach \p in {-6,-4,...,10}
          \draw[black,line width=.42pt] (\p,-3.25)--++(6.5,6.5);
      \end{scope}
      \draw[black,line width=.5pt] (0,-3.25) rectangle (\boxwidthpt,3.25);
    \end{scope}%
  }
  \skimbox{2.31}{2.57}{2.52}
  \node[anchor=west] at (2.63,2.52) {Skimmed at $t$};
  \draw[cd pool] (5.65,2.52)--(6.12,2.52);
  \draw[bar] (5.65,2.52)--(6.12,2.52);
  \node[anchor=west] at (6.17,2.52) {Top pool};

  \foreach \row/\old/\cut/\period in
      {1.62/.88/1.18/10^{\phantom{2}},.88/3.65/3.85/10^{2}}{
    \node[anchor=east] at (-.28,\row) {$t=\period$};
    \draw[past] (0,\row)--(\old,\row);
    \skimbox{\old}{\cut}{\row}
    \draw[cd pool] (\cut,\row)--(10,\row);
    \draw[bar] (\cut,\row)--(10,\row);
    \draw[tick] (\cut,{\row-.18})--(\cut,{\row+.18});
  }
  \node[anchor=east] at (-.28,0) {Limit};
  \draw[past] (0,0)--(4.80,0);
  \draw[cd pool] (4.80,0)--(10,0);
  \draw[bar] (4.80,0)--(10,0);
  \foreach \row in {1.62,.88,0}{
    \foreach \xx in {0,10}{
      \draw[tick] (\xx,{\row-.18})--(\xx,{\row+.18});
    }
  }
  \draw[tick] (4.80,-.18)--(4.80,.18);
  \foreach \xx/\lab in {0/0,4.80/c,10/1}{
    \node[below=1pt] at (\xx,-.18) {$\lab$};
  }
  \node[anchor=west] at (10.13,0) {Type $\theta$};
\end{tikzpicture}
\caption{Bottom skimming. 
}
\label{fig: skimming}
\end{figure}

Theorem \ref{thm: equilibrium partition} is an analogue of the skimming property in Coasian bargaining. In durable-good monopoly, the highest-valuation buyers purchase the good first and exit the market.\footnote{See, e.g., \citet{fudenberg1985infinite}.} In our setting, skimming proceeds from the bottom. In each period, a large interval of the highest types pool at the highest action, that period's "cap." As long as learning continues, small groups of types separate from the bottom of this interval by choosing actions below the cap. Only the types who continue to pool at the cap may be screened further. Hence, the skimmed types exit the screening problem and give up their future discretion: in every subsequent period, they get a common action. See Figure \ref{fig: skimming} for visual illustration.

Furthermore, we show that the mass of types skimmed in each period vanishes uniformly as $\delta\to 1$. Therefore, the principal learns only gradually, but an agent who chooses an action below the cap reveals her type almost perfectly. Hence, at any given point in time, the resulting information partition has qualitatively the same \emph{upper-censorship} structure as that induced by delegation with commitment.\footnote{Recall from Section \ref{subsec: commitment} that under optimal one-shot delegation, low types fully separate while high types pool at the cap.}

How does the lack of commitment affect how much the principal ultimately learns? Under delegation with commitment, the cutoff $c^{*}$ between separation and pooling satisfies $\mE[\theta|\theta\geq c^{*}]=c^{*}+\beta$ whenever $\mE[\theta]>\beta$. The following corollary shows that the long-run pooling interval under Coasian delegation is larger in the patient limit.\footnote{Formally, in considering its convergence, we identify each interval partition with the closure of the set of its boundary points and endow the resulting space of closed subsets of $[0,1]$ with the Hausdorff metric.}

\begin{corollary}\label{cor: limit partition} 
    Let $c$ solve $\mE[\theta|\theta\geq c]=c+2\beta$  if $\mE[\theta]>2\beta$, and let $c=0$ otherwise.  
    As $\delta\to 1$, the limit partition $\lim_{t\to\infty}\mathcal{P}_{t}$ contains singletons $\{\theta\}$ for each $\theta\leq c$ and a single interval $[c,1]$. 
\end{corollary}

Therefore, in the patient limit, the principal ultimately learns as much as she would under optimal one-shot delegation to an agent with twice the bias. In particular, $c<c^{*}$ whenever $\mE[\theta]>\beta$: whenever optimal one-shot delegation reveals some information, the principal learns strictly less under Coasian delegation. For example, with uniformly distributed types and $\beta<1/4$, we have $c=1-4\beta$ and $c^{*}=1-2\beta$, so that the long-run pooling interval is twice as large as under optimal one-shot delegation. If $\beta \geq 1/4$, the limiting partition under Coasian delegation pools all types. 

To understand why the long-run pooling interval cannot be smaller, suppose that its cutoff were some $d>c$. The long-run cap $\mE[\theta |\theta \geq d]$ would then be less than $2\beta$ above $d$. So, types just below $d$ would strictly prefer the long-run cap to the action the principal would assign if she knew their types. For sufficiently patient agents, the benefit from choosing an action below the cap today would be insufficient to compensate for the loss of future discretion.

Our second theorem shows that limited commitment leads to more restrictive delegation. Let $a_{t}(\theta)$ denote the equilibrium action of type $\theta$ in period $t$. Her discounted average action is given by 
\begin{align*}
    A(\theta) = (1-\delta)\sum_{t=1}^{\infty}
    \delta^{t-1}a_{t}(\theta).
\end{align*}
If $D^{*}$ is a singleton, the principal can attain the commitment payoff by offering $D^{*}$ in every period, so there is no commitment gap. We therefore focus on the case in which $D^{*}$ is nondegenerate and consider monotone MPBEs that are optimal or nearly optimal for the principal.\footnote{We allow for near-optimality to avoid assuming that the supremum of the principal's equilibrium payoffs is attained. More precisely, there exists some $\epsilon>0$, independent of $\delta$, such that the following result holds for every monotone MPBE giving the principal a normalized payoff within $\epsilon$ of the supremum over monotone MPBEs at the same discount factor.}

\begin{theorem}\label{thm: equilibrium delegation}
    Suppose that $D^{*}$ is nondegenerate and $\delta$ is sufficiently large. In every nearly optimal monotone MPBE, the discounted average action of every type lies strictly below the optimal one-shot cap $\max D^{*}$.  
\end{theorem}


Theorem \ref{thm: equilibrium partition} establishes the bottom skimming property of equilibrium information partitions. Theorem \ref{thm: equilibrium delegation} further shows that the discounted average action of every type lies strictly below the cap of the static-optimal delegation set. In this sense, the principal grants less discretion to the agent than she would with commitment. 

To understand the result, consider the trade-off the principal faces in setting the cap. By Corollary \ref{cor: limit partition}, even in the long run, the pool at the cap includes lower types than under one-shot delegation. Therefore, the principal's preferred action for this pool is lower, which gives her an incentive to reduce the gap. At the same time, by raising the cap, the principal can encourage low types to separate earlier and hence accelerate learning. In the continuous-time approximation discussed in Section \ref{subsec: proof sketch}, we show that the incentive to accelerate learning is never so high that the principal would optimally raise the cap as high as the optimal one-shot cap. 


Note that Theorem \ref{thm: equilibrium delegation} concerns present-discounted average actions and does not imply that equilibrium actions lie strictly below the static-optimal cap in every period. The reason is that the action in any single period has a negligible effect on present-discounted average actions and hence on the players' incentives. However, it may be worthwhile to note that the proof of Theorem \ref{thm: equilibrium delegation} explicitly constructs an asymptotically optimal monotone MPBE in which equilibrium actions lie strictly below the optimal one-shot cap in every period. 

Theorem \ref{thm: equilibrium delegation} has a sharp implication for the agent's welfare. 

\begin{corollary}\label{cor: welfare}
   Under the conditions of Theorem \ref{thm: equilibrium delegation}, almost every agent type strictly prefers that the principal have intertemporal commitment power.
\end{corollary}

To see why, consider first the types $\theta \geq c^{*}$, who pool at the optimal one-shot cap under commitment. Since their ideal actions are at least as high as the cap, a lower discounted average action makes them strictly worse off, even before accounting for the cost of variation in actions over time. Types $\theta < c^{*}$ obtain their first-best payoffs under commitment. Under Coasian delegation, however, the skimmed types receive an action strictly below the agent's ideal action for sufficiently high $\delta$, and out of the types that remain pooled, at most one can obtain her ideal action in every period. 

This welfare implication contrasts sharply with that of standard Coasian dynamics in durable-good monopoly. A durable-good monopolist without commitment power effectively competes with its future selves, driving the equilibrium price toward the competitive price. Therefore, the lack of intertemporal commitment improves buyers' welfare. In Coasian delegation, by contrast, the lack of commitment power leads to more restrictive delegation, harming both the principal and the agent.

\subsection{Proof sketch}\label{subsec: proof sketch}

The formal proof is relegated to the Appendix. Here, we sketch the proofs of Theorems \ref{thm: equilibrium partition} and \ref{thm: equilibrium delegation} while abstracting from several technical complications, which we briefly discuss afterward. For exposition, assume a uniform distribution. 

The proof of Theorem \ref{thm: equilibrium partition} consists of three main steps. First, we derive the conditions under which the support of a posterior belief is absorbing. Second, we show that if a posterior belief is non-absorbing, the loss of the highest type in its support is strictly above $\beta^{2}$. Third, we establish that no absorbing interval can lie above a non-absorbing interval in any period's information partition. 

Below, we sketch each of these steps in sequence. To simplify the exposition, suppose for now that there exists a finite period, independent of $\delta$, by which all intervals are absorbing. Here, we adopt the quadratic specification of the players' payoffs, namely $-(a-\theta-\beta)^{2}$ for the agent and $-(a-\theta)^{2}$ for the principal. 

First, to examine when an interval is absorbing, suppose $[x,y]$ is non-absorbing. Its last refinement induces an absorbing interval $[z,y]$, and types in it take its mean $(z+y)/2$ thereafter. Since the eventual action of the cutoff type $z$ in the lower interval is at most $z$, cutoff indifference in the patient limit requires $(z+y)/2$ to lie at least $\beta$ above her ideal action $z+\beta$. This implies $y-x\geq y-z\geq 4\beta$. Conversely, if $y-x>4\beta$, then $[x,y]$ cannot be absorbing. Otherwise, the principal could induce information revelation by adding an action slightly below the posterior mean $m=(x+y)/2$. Pooling on either action would induce type $x$ to deviate to the off-path action, securing the continuation action $x$, which she strictly prefers to $m$. Under static delegation, $D^{*}$ is a singleton if and only if $m-x\leq\beta$. The ratchet effect thus doubles the pooling threshold.

\begin{figure}[ht]
\centering
\definecolor{refOrange}{HTML}{CD661F}
\begin{tikzpicture}[
    cd figure, x=62.8pt, y=1cm,
    bar/.style={cd axis,line width=1.3pt},
    tick/.style={cd tick,line width=1.3pt},
    guide/.style={black!55,line cap=round,line width=1.2pt,
                  dash pattern=on 0pt off 2.65pt},
    orange mark/.style={refOrange,draw opacity=.80,line cap=butt},
    ruler/.style={orange mark,line width=2.5pt,
                  shorten <=1.3pt,shorten >=1.3pt,
                  dash pattern=on 5.25pt off 2.6pt}
]
  \draw[cd pool] (1,0)--(5,0);
  \draw[bar] (0,0)--(5,0);
  \foreach \start in {1,3}{
    \draw[ruler] (\start,0)--++(2,0);
    \node[refOrange] at ({\start+1},-.46) {$\boldsymbol{2\beta}$};
  }
  \foreach \pos/\lab in {0/x,1/c,3/m,5/y}{
    \draw[tick] (\pos,-.18)--(\pos,.18);
    \node[above=2pt,text height=1.25ex,text depth=.3ex]
      at (\pos,.18) {$\lab$};
  }
  \foreach \pos in {1,3,5}{
    \draw[orange mark,line width=1.6pt] (\pos,-.13)--(\pos,.13);
    \draw[guide] (\pos,-.24)--(\pos,-1.36);
  }
  \draw[guide] (5,-1.36)--(5,-1.57);
  \begin{scope}[yshift=-1.60cm]
    \draw[bar] (1,0)--(6,0);
    \foreach \start/\stop/\dist in {1/2/\beta,2/3/\beta,3/6/3\beta}{
      \draw[ruler] (\start,0)--(\stop,0);
      \node[refOrange] at ({(\start+\stop)/2},-.46) {$\boldsymbol{\dist}$};
    }
    \foreach \pos in {1,2,3,6}{
      \draw[tick] (\pos,-.18)--(\pos,.18);
      \draw[orange mark,line width=1.6pt] (\pos,-.13)--(\pos,.13);
    }
    \foreach \pos/\lab in {2/c+\beta,6/y+\beta}{
      \node[above=2pt,text height=1.25ex,text depth=.3ex]
        at (\pos,.18) {$\lab$};
    }
  \end{scope}
\end{tikzpicture}
\caption{The highest type of any non-absorbing interval.}
\label{fig: top type loss}
\end{figure}
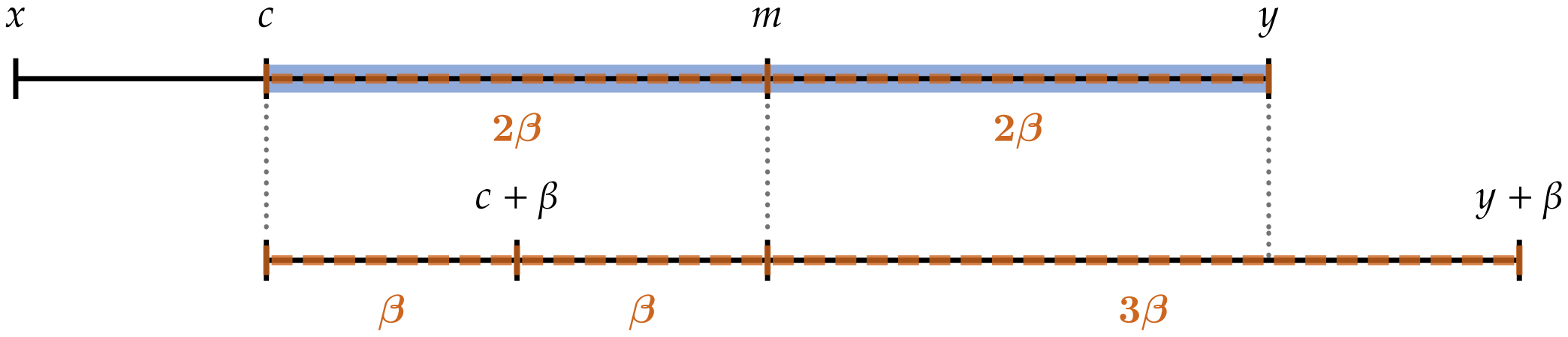

Second, consider any non-absorbing interval $[x,y]$. Under our simplifying assumption, type $y$ eventually belongs to an absorbing interval $[c,y]$ with mean $m=(c+y)/2$. At the last refinement of the interval containing $y$, type $c$ must be indifferent between joining $[c,y]$ and joining the interval immediately below it. As in the above step, indifference therefore requires $m\geq c+2\beta$. Figure \ref{fig: top type loss} illustrates the case in which $m-c=2\beta$. Under the uniform distribution, $y-m=m-c\geq 2\beta$. Thus, type $y$ incurs an eventual loss of at least $9\beta^{2}$, which strictly exceeds $\beta^{2}$.\footnote{The difficulty in the formal proof is that information revelation may take a long time, so that the actions before reaching the final partition also matter, but we show that these actions cannot be favorable to type $y$ for too long, as otherwise the lower types would prefer to separate earlier.} 

\begin{figure}[ht]
\centering
\definecolor{refOrange}{HTML}{CD661F}
\begin{tikzpicture}[
    cd figure,x=1cm,y=1cm,
    bar/.style={cd axis,line width=1.3pt},
    tick/.style={cd tick,line width=1.3pt},
    guide/.style={black!55,line cap=round,line width=1.2pt,
                  dash pattern=on 0pt off 2.65pt},
    orange mark/.style={refOrange,draw opacity=.80,line cap=butt},
    ruler/.style={orange mark,line width=2.5pt,
                  dash pattern=on 5.25pt off 2.6pt}
]
  \def\Y{3.45}
  \def\W{4.73}
  \def\twoBeta{1.65}
  \newcommand{\drawTwoBeta}[1]{%
    \begin{scope}[yshift=#1cm]
      \draw[ruler,shorten <=1.2pt,shorten >=1.2pt] (\Y,0)--++(\twoBeta,0);
      \node[refOrange] at ({\Y+.5*\twoBeta},-.46) {$\boldsymbol{4\beta}$};
    \end{scope}%
  }
  \newcommand{\drawOrangeTicks}[1]{%
    \begin{scope}[yshift=#1cm]
      \draw[orange mark,line width=1.6pt]
        (\Y,-.13)--(\Y,.13)
        ({\Y+\twoBeta},-.13)--({\Y+\twoBeta},.13);
    \end{scope}%
  }
  \foreach \offsetX/\Z/\hasSplit in
           {0/4.73/0,6.12/7.55/1}{
    \begin{scope}[xshift=\offsetX cm]
      \draw[cd pool] (0,0)--(\Y,0);
      \draw[bar] (0,0)--(\Z,0);
      \drawTwoBeta{0}
      \foreach \pos/\lab in {0/x,\Y/y,\Z/z}{
        \draw[tick] (\pos,-.18)--(\pos,.18);
        \node[above=2pt,text height=1.25ex,text depth=.3ex] at (\pos,.18) {$\lab$};
      }

      \ifnum\hasSplit=1\relax
        \draw[guide] (\Y,-.24)--(\Y,-1.11) (\Z,-.24)--(\Z,-1.11);
        \draw[bar] (\Y,-1.32)--(\Z,-1.32);
        \drawTwoBeta{-1.32}
        \foreach \pos in {\Y,\W,\Z}{
          \draw[tick] (\pos,-1.50)--(\pos,-1.14);
        }
        \node[above=2pt] at (\W,-1.14) {$w$};
      \fi

      \drawOrangeTicks{0}
      \ifnum\hasSplit=1\relax
        \drawOrangeTicks{-1.32}
      \fi
    \end{scope}
  }
\end{tikzpicture}
\caption{Any non-absorbing interval is at the top.}
\label{fig: non-absorbing top}
\end{figure}
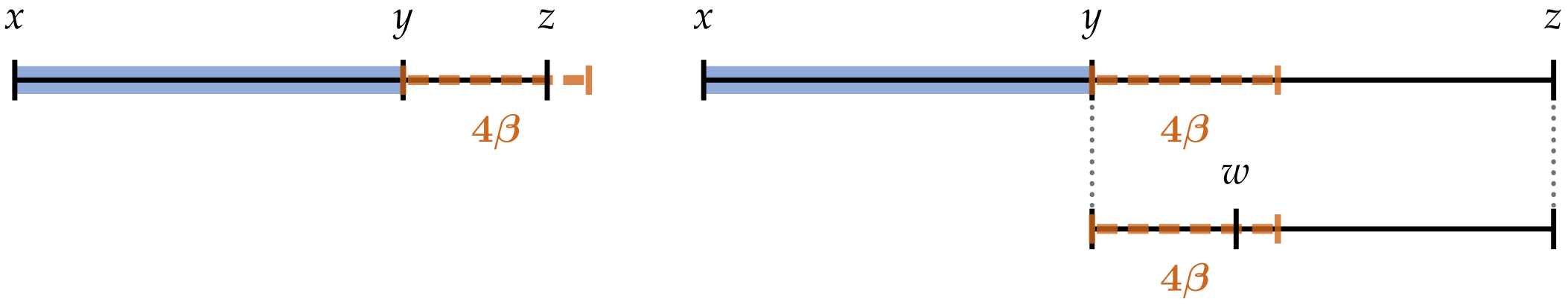

Third, the preceding two observations imply that a non-absorbing interval cannot lie below another interval. To see this, consider the final period in which a delegation set induces a pair of adjacent intervals, $[x,y]$ and $[y,z]$, where the lower interval $[x,y]$ is non-absorbing. As in Figure \ref{fig: non-absorbing top}, there are two cases. If $[y,z]$ is absorbing, the first step implies that type $y$ incurs a continuation loss of at most $\beta^{2}$ in the patient limit. If $[y,z]$ is non-absorbing, then, by assumption, an absorbing interval $[y,w]$ must separate from its bottom in the next period, and hence, the continuation loss is at most $\beta^{2}$. However, the second step shows that type $y$ incurs a continuation loss strictly greater than $\beta^{2}$ from belonging to $[x,y]$. In the patient limit, type $y$ cannot be indifferent between the two intervals, which is necessary for incentive compatibility. 

We now turn to the proof of Theorem \ref{thm: equilibrium delegation}, which builds on Theorem \ref{thm: equilibrium partition}. 

We first observe that the lengths of absorbing intervals below the top interval become arbitrarily small. Consider any absorbing interval $[x,y]$ that has another interval $[y,z]$ above it. By belonging to $[x,y]$, type $y$ will receive a constant action $m=(x+y)/2$ for all future periods and therefore incurs a continuation loss of $(y+\beta-m)^{2}$. Since $m$ is farther apart from $y+\beta$ than $y$ is, the continuation loss exceeds $\beta^{2}$. By belonging to $[y,z]$, however, whether or not the interval $[y,z]$ is absorbing, type $y$ incurs a continuation loss of at most $\beta^{2}$ in the patient limit, by an argument similar to that in the preceding step. In order for the cutoff indifference to hold in the patient limit, $m$ must converge to a point in $[y,y+2\beta]$. Hence, $m$ converges to $y$, which implies that the length of $[x,y]$ vanishes as $\delta$ approaches one. 

Thus, in the patient limit, types are gradually skimmed from below, and each skimmed type fully reveals her private information. This observation suggests that we can approximate the principal's problem by a continuous-time problem of minimizing
\begin{align*}
    \int_{0}^{\infty}e^{-s}\left\{\int_{x(s)}^{1}(a(s)-\theta)^{2}d\mF(\theta)\right\}ds,  
\end{align*}
where, at each date $s\in\mR_{+}$, the principal chooses a cutoff $x(s)$ below which types have been fully revealed and an action $a(s)$ ("cap") assigned to the remaining types.\footnote{For compactness, we allow $a(s)\in \Delta(A)$ in the limit problem and take expectations in the objective. We show that the optimal action is deterministic.} 

Incentive compatibility links these two choice variables. For type $x$, mimicking a slightly higher type $x+dx$ has two effects. First, since it delays revelation by $ds$, the agent incurs an additional loss of $((a-x-\beta)^{2}-\beta^{2})ds$. Second, by inducing the principal to assign a higher action $x+dx$ forever after exit, the agent gains $\beta^{2}-(\beta-dx)^{2}$, which is approximately $2\beta dx$. Equating these two effects implies the law of motion 
\begin{align*}
    \dot{x}(s)
    = \frac{(a(s)-x(s)-\beta)^{2}-\beta^{2}}{2\beta}.
\end{align*}
Therefore, the principal faces an optimal control problem, and the first-order conditions associated with the Hamiltonian characterize the solution. 

In the proof, we characterize the optimal paths of $x(s)$ and $a(s)$ by a system of two differential equations. Figure \ref{fig: uniform-limit-top-action} plots the numerical solutions under a uniform prior for $\beta=0.1$ (left) and $\beta=0.2$ (right). The dashed orange lines indicate the cap and the cutoff under static-optimal delegation. In general, there is a finite date $T$ and skimming continues until $T$. In both examples in the figure, the cap $a(s)$ initially increases, and then decreases towards the terminal condition $a(T)=\mE[\theta|\theta\geq c]=1-2\beta$. As we discuss below, the cap in Coasian delegation is below the  optimal static cap $1-\beta$. 

\begingroup
\definecolor{limitBlue}{HTML}{145B95}
\definecolor{limitRust}{HTML}{CD661F}
\tikzset{
  limit stroke/.style={line width=1.6pt,line join=round},
  limit dynamic/.style={limit stroke,line width=1.8pt,limitBlue,no marks},
  limit static/.style={limit stroke,line width=1.8pt,limitRust,dashed,no marks},
  limit dots/.style={limit stroke,line cap=round,dash pattern=on 0pt off 2.55pt,no marks},
  limit guide/.style={limit dots,black!53},
  limit ideal/.style={limit dots,line width=1.8pt,black!80}
}
\pgfplotsset{
  limit pair/.style={
    scale only axis,width={\dimexpr.5\linewidth-1.94cm\relax},height=3.6cm,
    axis lines*=left,axis line style={limit stroke,black},
    tick style={limit stroke,black},tick align=outside,major tick length=2.5pt,
    tick label style={font=\footnotesize,inner sep=2.5pt},
    scaled ticks=false,enlargelimits=false,xmin=0
  },
  limit time/.style={xmax=4,ymax=1.02,xticklabels={$T$}},
  limit action/.style={
    limit time,ymin=.56,yticklabels={$1{-}2\beta$,$1{-}\beta$,$1$}
  },
  limit cutoff/.style={
    limit time,ymin=0,yticklabels={$1{-}4\beta$,$1{-}2\beta$,$1$}
  }
}
\newcommand{\limitAxes}[3]{%
  \foreach \col in {1,2}{
    \node[above=2pt,font=\small] at (group c\col r#1.north west) {$#2$};
    \node[right=3pt,font=\small] at (group c\col r#1.south east) {$#3$};
  }
  \path ([xshift=-1.28cm]group c1r#1.west) -- ([xshift=.64cm]group c2r#1.east);
}

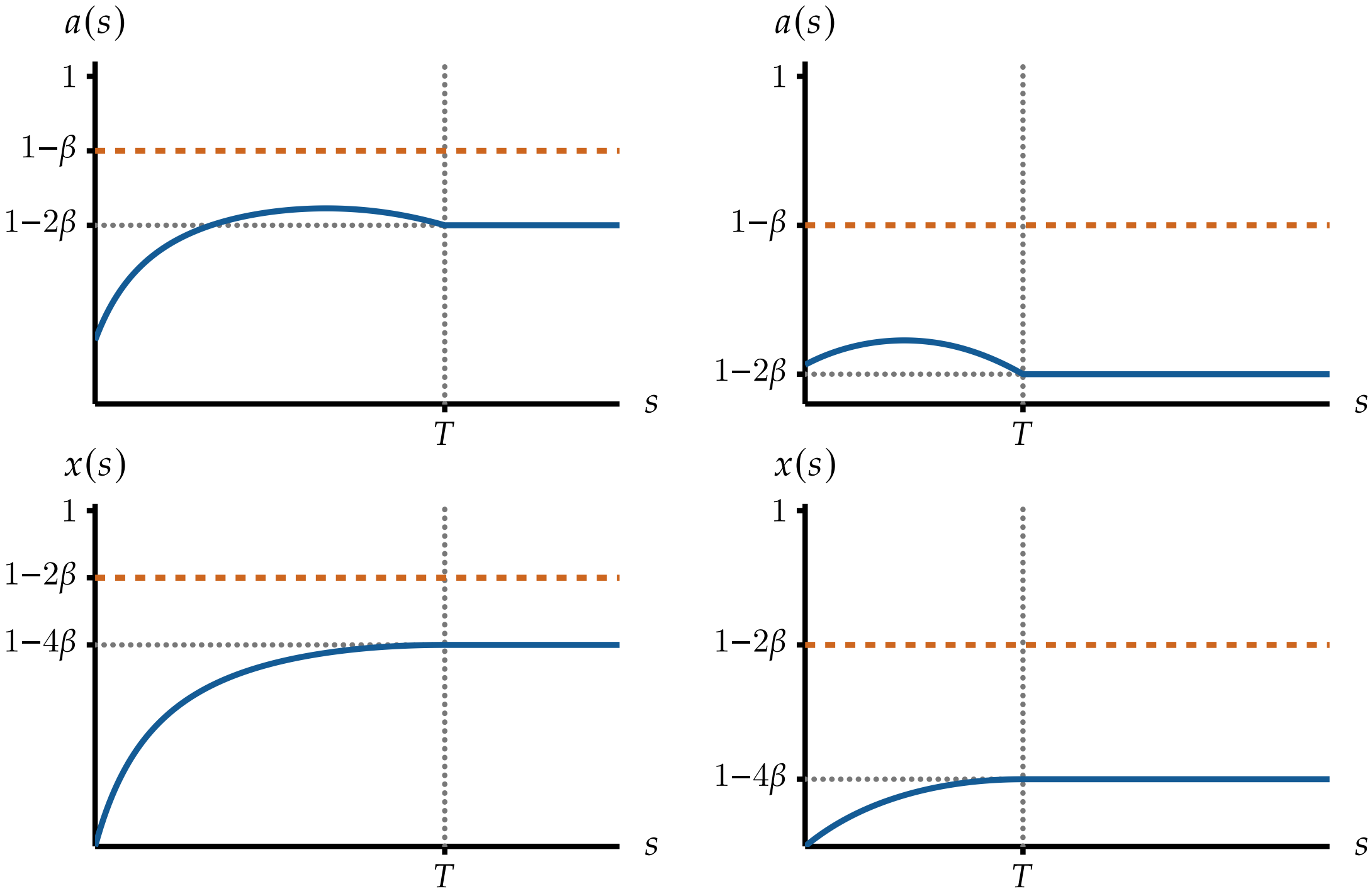
\begin{figure}[htbp]
  \centering
  \begin{tikzpicture}
  \begin{groupplot}[
    group style={group size=2 by 2,horizontal sep=1.95cm,vertical sep=1.05cm},
    limit pair
  ]
    \nextgroupplot[limit action,xtick={2.6666029},ytick={0.8,0.9,1}]
    \addplot[limit guide] coordinates {(2.6666029,0.56) (2.6666029,1.02)};
    \addplot[limit guide] coordinates {(0,0.8) (2.6666029,0.8)};
    \addplot[limit static] coordinates {(0,0.9) (4,0.9)};
    \addplot[limit dynamic] coordinates {
      (0,0.6453815) (0.0213328,0.6550883) (0.0426656,0.6640836) (0.0639985,0.6724411)
      (0.0853313,0.6802247) (0.1066641,0.68749) (0.1279969,0.6942856) (0.1493298,0.7006543)
      (0.1706626,0.7066337) (0.1919954,0.7122573) (0.2133282,0.7175546) (0.2346611,0.7225522)
      (0.2559939,0.7272737) (0.2773267,0.7317402) (0.2986595,0.7359709) (0.3199923,0.7399831)
      (0.3413252,0.7437921) (0.362658,0.7474123) (0.3839908,0.7508562) (0.4053236,0.7541358)
      (0.4266565,0.7572615) (0.4479893,0.760243) (0.4693221,0.7630894) (0.4906549,0.7658087)
      (0.5119878,0.7684085) (0.5333206,0.7708957) (0.5546534,0.7732766) (0.5759862,0.7755571)
      (0.5973191,0.7777426) (0.6186519,0.7798382) (0.6399847,0.7818485) (0.6613175,0.7837778)
      (0.6826503,0.7856301) (0.7039832,0.7874091) (0.725316,0.7891184) (0.7466488,0.7907611)
      (0.7679816,0.7923402) (0.7893145,0.7938585) (0.8106473,0.7953187) (0.8319801,0.7967232)
      (0.8533129,0.7980742) (0.8746458,0.799374) (0.8959786,0.8006244) (0.9173114,0.8018274)
      (0.9386442,0.8029847) (0.959977,0.804098) (0.9813099,0.8051686) (1.0026427,0.8061982)
      (1.0239755,0.8071881) (1.0453083,0.8081394) (1.0666412,0.8090533) (1.087974,0.8099311)
      (1.1093068,0.8107736) (1.1306396,0.8115818) (1.1519725,0.8123567) (1.1733053,0.8130991)
      (1.1946381,0.8138097) (1.2159709,0.8144892) (1.2373038,0.8151385) (1.2586366,0.815758)
      (1.2799694,0.8163483) (1.3013022,0.8169101) (1.322635,0.8174437) (1.3439679,0.8179497)
      (1.3653007,0.8184285) (1.3866335,0.8188804) (1.4079663,0.8193058) (1.4292992,0.819705)
      (1.450632,0.8200784) (1.4719648,0.8204261) (1.4932976,0.8207484) (1.5146305,0.8210455)
      (1.5359633,0.8213176) (1.5572961,0.8215648) (1.5786289,0.8217873) (1.5999617,0.8219851)
      (1.6212946,0.8221584) (1.6426274,0.8223073) (1.6639602,0.8224318) (1.685293,0.8225318)
      (1.7066259,0.8226075) (1.7279587,0.8226589) (1.7492915,0.8226859) (1.7706243,0.8226885)
      (1.7919572,0.8226667) (1.81329,0.8226203) (1.8346228,0.8225495) (1.8559556,0.8224541)
      (1.8772884,0.822334) (1.8986213,0.8221891) (1.9199541,0.8220194) (1.9412869,0.8218248)
      (1.9626197,0.8216052) (1.9839526,0.8213605) (2.0052854,0.8210905) (2.0266182,0.8207953)
      (2.047951,0.8204746) (2.0692839,0.8201285) (2.0906167,0.8197567) (2.1119495,0.8193593)
      (2.1332823,0.8189362) (2.1546152,0.8184872) (2.175948,0.8180124) (2.1972808,0.8175116)
      (2.2186136,0.8169849) (2.2399464,0.8164321) (2.2612793,0.8158533) (2.2826121,0.8152485)
      (2.3039449,0.8146176) (2.3252777,0.8139607) (2.3466106,0.8132778) (2.3679434,0.812569)
      (2.3892762,0.8118344) (2.410609,0.811074) (2.4319419,0.810288) (2.4532747,0.8094764)
      (2.4746075,0.8086395) (2.4959403,0.8077773) (2.5172731,0.8068902) (2.538606,0.8059782)
      (2.5599388,0.8050417) (2.5812716,0.8040809) (2.6026044,0.803096) (2.6239373,0.8020873)
      (2.6452701,0.8010552) (2.6666029,0.8) (4,0.8)
    };

    \nextgroupplot[limit action,xtick={1.6613582},ytick={0.6,0.8,1}]
    \addplot[limit guide] coordinates {(1.6613582,0.56) (1.6613582,1.02)};
    \addplot[limit guide] coordinates {(0,0.6) (1.6613582,0.6)};
    \addplot[limit static] coordinates {(0,0.8) (4,0.8)};
    \addplot[limit dynamic] coordinates {
      (0,0.6126421) (0.0132909,0.6138787) (0.0265817,0.6150852) (0.0398726,0.616262)
      (0.0531635,0.6174099) (0.0664543,0.6185294) (0.0797452,0.6196208) (0.0930361,0.6206849)
      (0.1063269,0.621722) (0.1196178,0.6227325) (0.1329087,0.623717) (0.1461995,0.6246758)
      (0.1594904,0.6256094) (0.1727813,0.626518) (0.1860721,0.6274022) (0.199363,0.6282621)
      (0.2126539,0.6290983) (0.2259447,0.6299109) (0.2392356,0.6307003) (0.2525264,0.6314668)
      (0.2658173,0.6322107) (0.2791082,0.6329321) (0.292399,0.6336315) (0.3056899,0.634309)
      (0.3189808,0.6349648) (0.3322716,0.6355991) (0.3455625,0.6362123) (0.3588534,0.6368044)
      (0.3721442,0.6373756) (0.3854351,0.6379262) (0.398726,0.6384562) (0.4120168,0.6389659)
      (0.4253077,0.6394553) (0.4385986,0.6399247) (0.4518894,0.6403741) (0.4651803,0.6408036)
      (0.4784712,0.6412135) (0.491762,0.6416037) (0.5050529,0.6419743) (0.5183438,0.6423255)
      (0.5316346,0.6426574) (0.5449255,0.6429699) (0.5582164,0.6432632) (0.5715072,0.6435373)
      (0.5847981,0.6437924) (0.598089,0.6440283) (0.6113798,0.6442452) (0.6246707,0.6444431)
      (0.6379616,0.644622) (0.6512524,0.644782) (0.6645433,0.644923) (0.6778342,0.6450451)
      (0.691125,0.6451484) (0.7044159,0.6452327) (0.7177067,0.6452981) (0.7309976,0.6453445)
      (0.7442885,0.6453721) (0.7575793,0.6453807) (0.7708702,0.6453704) (0.7841611,0.6453411)
      (0.7974519,0.6452928) (0.8107428,0.6452255) (0.8240337,0.6451391) (0.8373245,0.6450337)
      (0.8506154,0.6449091) (0.8639063,0.6447654) (0.8771971,0.6446025) (0.890488,0.6444204)
      (0.9037789,0.644219) (0.9170697,0.6439983) (0.9303606,0.6437582) (0.9436515,0.6434987)
      (0.9569423,0.6432198) (0.9702332,0.6429214) (0.9835241,0.6426035) (0.9968149,0.6422659)
      (1.0101058,0.6419088) (1.0233967,0.6415319) (1.0366875,0.6411353) (1.0499784,0.640719)
      (1.0632693,0.6402828) (1.0765601,0.6398268) (1.089851,0.6393509) (1.1031419,0.638855)
      (1.1164327,0.6383392) (1.1297236,0.6378033) (1.1430145,0.6372474) (1.1563053,0.6366714)
      (1.1695962,0.6360754) (1.182887,0.6354591) (1.1961779,0.6348228) (1.2094688,0.6341662)
      (1.2227596,0.6334895) (1.2360505,0.6327926) (1.2493414,0.6320754) (1.2626322,0.631338)
      (1.2759231,0.6305805) (1.289214,0.6298027) (1.3025048,0.6290047) (1.3157957,0.6281865)
      (1.3290866,0.6273481) (1.3423774,0.6264896) (1.3556683,0.625611) (1.3689592,0.6247123)
      (1.38225,0.6237935) (1.3955409,0.6228547) (1.4088318,0.621896) (1.4221226,0.6209174)
      (1.4354135,0.6199189) (1.4487044,0.6189007) (1.4619952,0.6178628) (1.4752861,0.6168052)
      (1.488577,0.6157282) (1.5018678,0.6146317) (1.5151587,0.6135159) (1.5284496,0.6123808)
      (1.5417404,0.6112266) (1.5550313,0.6100534) (1.5683222,0.6088614) (1.581613,0.6076505)
      (1.5949039,0.6064211) (1.6081948,0.6051732) (1.6214856,0.603907) (1.6347765,0.6026226)
      (1.6480673,0.6013202) (1.6613582,0.6) (4,0.6)
    };

    \nextgroupplot[limit cutoff,xtick={2.6666029},ytick={0.6,0.8,1}]
    \addplot[limit guide] coordinates {(2.6666029,0) (2.6666029,1.02)};
    \addplot[limit guide] coordinates {(0,0.6) (2.6666029,0.6)};
    \addplot[limit static] coordinates {(0,0.8) (4,0.8)};
    \addplot[limit dynamic] coordinates {
      (0,0) (0.0213328,0.0295074) (0.0426656,0.0568748) (0.0639985,0.0823236)
      (0.0853313,0.1060457) (0.1066641,0.1282082) (0.1279969,0.1489574) (0.1493298,0.1684218)
      (0.1706626,0.1867147) (0.1919954,0.2039366) (0.2133282,0.2201768) (0.2346611,0.2355149)
      (0.2559939,0.2500221) (0.2773267,0.2637624) (0.2986595,0.2767933) (0.3199923,0.2891667)
      (0.3413252,0.3009296) (0.362658,0.3121247) (0.3839908,0.3227906) (0.4053236,0.3329625)
      (0.4266565,0.3426728) (0.4479893,0.3519509) (0.4693221,0.3608237) (0.4906549,0.3693162)
      (0.5119878,0.377451) (0.5333206,0.3852492) (0.5546534,0.3927302) (0.5759862,0.3999119)
      (0.5973191,0.406811) (0.6186519,0.4134427) (0.6399847,0.4198214) (0.6613175,0.4259604)
      (0.6826503,0.431872) (0.7039832,0.4375677) (0.725316,0.4430583) (0.7466488,0.4483538)
      (0.7679816,0.4534635) (0.7893145,0.4583963) (0.8106473,0.4631603) (0.8319801,0.4677633)
      (0.8533129,0.4722126) (0.8746458,0.4765149) (0.8959786,0.4806766) (0.9173114,0.4847037)
      (0.9386442,0.488602) (0.959977,0.4923767) (0.9813099,0.496033) (1.0026427,0.4995755)
      (1.0239755,0.5030088) (1.0453083,0.5063371) (1.0666412,0.5095644) (1.087974,0.5126946)
      (1.1093068,0.5157312) (1.1306396,0.5186777) (1.1519725,0.5215374) (1.1733053,0.5243132)
      (1.1946381,0.5270081) (1.2159709,0.5296248) (1.2373038,0.5321661) (1.2586366,0.5346344)
      (1.2799694,0.537032) (1.3013022,0.5393612) (1.322635,0.5416243) (1.3439679,0.5438231)
      (1.3653007,0.5459597) (1.3866335,0.548036) (1.4079663,0.5500536) (1.4292992,0.5520143)
      (1.450632,0.5539197) (1.4719648,0.5557712) (1.4932976,0.5575705) (1.5146305,0.5593187)
      (1.5359633,0.5610173) (1.5572961,0.5626676) (1.5786289,0.5642706) (1.5999617,0.5658276)
      (1.6212946,0.5673397) (1.6426274,0.5688079) (1.6639602,0.5702332) (1.685293,0.5716166)
      (1.7066259,0.5729589) (1.7279587,0.574261) (1.7492915,0.5755238) (1.7706243,0.576748)
      (1.7919572,0.5779343) (1.81329,0.5790836) (1.8346228,0.5801964) (1.8559556,0.5812735)
      (1.8772884,0.5823154) (1.8986213,0.5833227) (1.9199541,0.5842961) (1.9412869,0.585236)
      (1.9626197,0.5861429) (1.9839526,0.5870174) (2.0052854,0.58786) (2.0266182,0.588671)
      (2.047951,0.5894509) (2.0692839,0.5902001) (2.0906167,0.590919) (2.1119495,0.591608)
      (2.1332823,0.5922674) (2.1546152,0.5928977) (2.175948,0.593499) (2.1972808,0.5940718)
      (2.2186136,0.5946164) (2.2399464,0.595133) (2.2612793,0.595622) (2.2826121,0.5960836)
      (2.3039449,0.5965181) (2.3252777,0.5969258) (2.3466106,0.5973069) (2.3679434,0.5976617)
      (2.3892762,0.5979905) (2.410609,0.5982934) (2.4319419,0.5985707) (2.4532747,0.5988226)
      (2.4746075,0.5990495) (2.4959403,0.5992515) (2.5172731,0.5994289) (2.538606,0.5995818)
      (2.5599388,0.5997106) (2.5812716,0.5998154) (2.6026044,0.5998965) (2.6239373,0.5999542)
      (2.6452701,0.5999886) (2.6666029,0.6) (4,0.6)
    };

    \nextgroupplot[limit cutoff,xtick={1.6613582},ytick={0.2,0.6,1}]
    \addplot[limit guide] coordinates {(1.6613582,0) (1.6613582,1.02)};
    \addplot[limit guide] coordinates {(0,0.2) (1.6613582,0.2)};
    \addplot[limit static] coordinates {(0,0.6) (4,0.6)};
    \addplot[limit dynamic] coordinates {
      (0,0) (0.0132909,0.0042868) (0.0265817,0.0084912) (0.0398726,0.0126154)
      (0.0531635,0.0166612) (0.0664543,0.0206304) (0.0797452,0.0245249) (0.0930361,0.0283463)
      (0.1063269,0.0320965) (0.1196178,0.035777) (0.1329087,0.0393894) (0.1461995,0.0429351)
      (0.1594904,0.0464158) (0.1727813,0.0498328) (0.1860721,0.0531874) (0.199363,0.0564811)
      (0.2126539,0.059715) (0.2259447,0.0628906) (0.2392356,0.0660089) (0.2525264,0.0690712)
      (0.2658173,0.0720786) (0.2791082,0.0750322) (0.292399,0.0779331) (0.3056899,0.0807823)
      (0.3189808,0.0835808) (0.3322716,0.0863296) (0.3455625,0.0890296) (0.3588534,0.0916818)
      (0.3721442,0.0942871) (0.3854351,0.0968463) (0.398726,0.0993602) (0.4120168,0.1018297)
      (0.4253077,0.1042555) (0.4385986,0.1066385) (0.4518894,0.1089793) (0.4651803,0.1112787)
      (0.4784712,0.1135374) (0.491762,0.1157561) (0.5050529,0.1179354) (0.5183438,0.1200759)
      (0.5316346,0.1221783) (0.5449255,0.1242433) (0.5582164,0.1262712) (0.5715072,0.1282629)
      (0.5847981,0.1302187) (0.598089,0.1321392) (0.6113798,0.134025) (0.6246707,0.1358765)
      (0.6379616,0.1376943) (0.6512524,0.1394788) (0.6645433,0.1412305) (0.6778342,0.1429498)
      (0.691125,0.1446372) (0.7044159,0.1462931) (0.7177067,0.1479179) (0.7309976,0.1495119)
      (0.7442885,0.1510757) (0.7575793,0.1526095) (0.7708702,0.1541138) (0.7841611,0.1555888)
      (0.7974519,0.157035) (0.8107428,0.1584526) (0.8240337,0.159842) (0.8373245,0.1612035)
      (0.8506154,0.1625375) (0.8639063,0.1638441) (0.8771971,0.1651238) (0.890488,0.1663767)
      (0.9037789,0.1676032) (0.9170697,0.1688034) (0.9303606,0.1699778) (0.9436515,0.1711265)
      (0.9569423,0.1722497) (0.9702332,0.1733478) (0.9835241,0.1744209) (0.9968149,0.1754692)
      (1.0101058,0.176493) (1.0233967,0.1774925) (1.0366875,0.1784679) (1.0499784,0.1794194)
      (1.0632693,0.1803471) (1.0765601,0.1812513) (1.089851,0.1821322) (1.1031419,0.1829899)
      (1.1164327,0.1838247) (1.1297236,0.1846366) (1.1430145,0.1854258) (1.1563053,0.1861926)
      (1.1695962,0.186937) (1.182887,0.1876593) (1.1961779,0.1883595) (1.2094688,0.1890379)
      (1.2227596,0.1896945) (1.2360505,0.1903295) (1.2493414,0.1909431) (1.2626322,0.1915354)
      (1.2759231,0.1921065) (1.289214,0.1926565) (1.3025048,0.1931856) (1.3157957,0.1936939)
      (1.3290866,0.1941816) (1.3423774,0.1946487) (1.3556683,0.1950954) (1.3689592,0.1955218)
      (1.38225,0.195928) (1.3955409,0.1963141) (1.4088318,0.1966803) (1.4221226,0.1970267)
      (1.4354135,0.1973534) (1.4487044,0.1976604) (1.4619952,0.197948) (1.4752861,0.1982162)
      (1.488577,0.1984651) (1.5018678,0.1986949) (1.5151587,0.1989056) (1.5284496,0.1990975)
      (1.5417404,0.1992705) (1.5550313,0.1994248) (1.5683222,0.1995606) (1.581613,0.1996778)
      (1.5949039,0.1997768) (1.6081948,0.1998574) (1.6214856,0.19992) (1.6347765,0.1999645)
      (1.6480673,0.1999911) (1.6613582,0.2) (4,0.2)
    };
  \end{groupplot}
  \limitAxes{1}{a(s)}{s}
  \limitAxes{2}{x(s)}{s}
  \end{tikzpicture}
  \caption{Optimal paths in the limit problem.}
  \label{fig: uniform-limit-top-action}
  \label{fig: uniform-limit-cutoff}
\end{figure}
\endgroup

Figure \ref{fig: uniform-limit-utility} plots the agent's present-discounted payoff under the optimal path. The dotted line represents the first-best payoff $(\theta+\beta)^{2}$, wherein each type $\theta$ takes her ideal action $\theta+\beta$. The dashed orange line represents the payoff under static delegation $D^{*}=[0,1-\beta]$, which coincides with the first-best payoff for $\theta\leq 1-2\beta$ and is linear in $\theta$ for $\theta\geq 1-2\beta$. Intuitively, since the cutoff $x(s)$ never exceeds $1-4\beta$, all types above this threshold follow the same action path, and their payoffs are linear. All other types are skimmed at a finite date and take action $\theta$ thereafter, giving strictly less than their first-best payoffs. These observations suggest Corollary \ref{cor: welfare}.

The law of motion in the limit problem highlights a key tradeoff that the principal faces in Coasian delegation. On the one hand, faster skimming allows the principal to learn the agent's private information more quickly and reduces the continuation loss. On the other hand, faster skimming makes delaying exit more attractive to the agent, because a short delay substantially raises the action the agent obtains upon exit. To preserve incentive compatibility, the principal must therefore raise the current cap. That is, principal trades off the speed of learning against the degree of control over the agent's actions. We find that the principal optimally keeps the cap below the static cap and, in this sense, opts for slower skimming and tighter control.

\begingroup
\definecolor{limitBlue}{HTML}{145B95}
\definecolor{limitRust}{HTML}{CD661F}
\tikzset{
  limit stroke/.style={line width=1.6pt,line join=round},
  limit dynamic/.style={limit stroke,line width=1.8pt,limitBlue,no marks},
  limit static/.style={limit stroke,line width=1.8pt,limitRust,dashed,no marks},
  limit dots/.style={limit stroke,line cap=round,dash pattern=on 0pt off 2.55pt,no marks},
  limit guide/.style={limit dots,black!53},
  limit ideal/.style={limit dots,line width=1.8pt,black!80}
}
\pgfplotsset{
  limit pair/.style={
    scale only axis,width={\dimexpr.5\linewidth-1.94cm\relax},height=3.6cm,
    axis lines*=left,axis line style={limit stroke,black},
    tick style={limit stroke,black},tick align=outside,major tick length=2.5pt,
    tick label style={font=\footnotesize,inner sep=2.5pt},
    scaled ticks=false,enlargelimits=false,xmin=0
  },
  limit utility/.style={
    xmax=1,ymin=-.03,ymax=1.5,ytick=\empty,
    xticklabels={$1{-}4\beta$,$1{-}2\beta$,$1$}
  }
}
\newcommand{\limitAxes}[3]{%
  \foreach \col in {1,2}{
    \node[above=2pt,font=\small] at (group c\col r#1.north west) {$#2$};
    \node[right=3pt,font=\small] at (group c\col r#1.south east) {$#3$};
  }
  \path ([xshift=-1.28cm]group c1r#1.west) -- ([xshift=.64cm]group c2r#1.east);
}

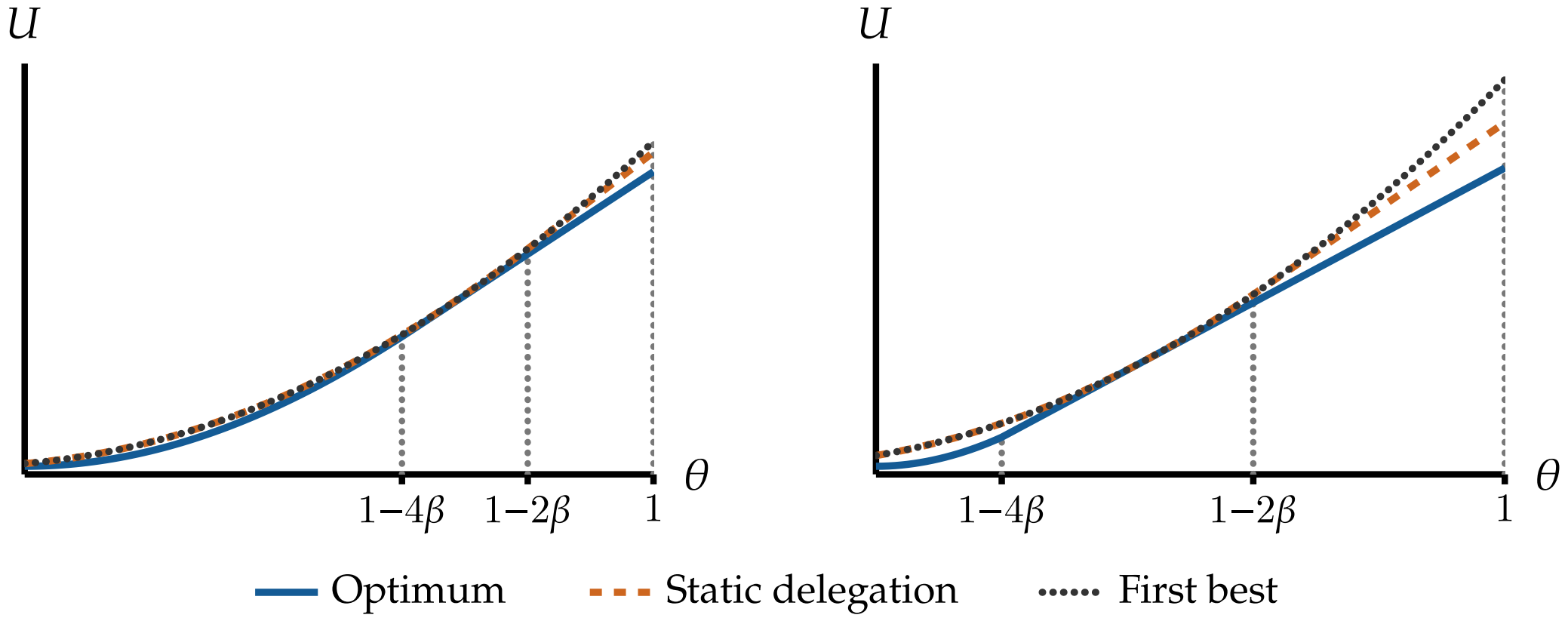
\begin{figure}[htbp]
  \centering
  \begin{tikzpicture}
  \begin{groupplot}[
    group style={group size=2 by 1,horizontal sep=1.95cm},
    limit pair
  ]
    \nextgroupplot[limit utility,xtick={0.6,0.8,1}]
    \addplot[limit guide] coordinates {(0.6,-0.03) (0.6,0.4828153)};
    \addplot[limit guide] coordinates {(0.8,-0.03) (0.8,0.8100000)};
    \addplot[limit guide] coordinates {(1.0,-0.03) (1.0,1.2100000)};
    \addplot[limit dynamic] coordinates {
      (0,0) (0.01,0.0001448) (0.02,0.0005787) (0.03,0.0013011)
      (0.04,0.0023112) (0.05,0.0036084) (0.06,0.0051918) (0.07,0.0070608)
      (0.08,0.0092146) (0.09,0.0116523) (0.1,0.0143731) (0.11,0.0173763)
      (0.12,0.0206609) (0.13,0.0242261) (0.14,0.028071) (0.15,0.0321946)
      (0.16,0.0365959) (0.17,0.0412741) (0.18,0.0462281) (0.19,0.0514568)
      (0.2,0.0569592) (0.21,0.0627342) (0.22,0.0687806) (0.23,0.0750973)
      (0.24,0.081683) (0.25,0.0885366) (0.26,0.0956566) (0.27,0.1030419)
      (0.28,0.1106909) (0.29,0.1186024) (0.3,0.1267747) (0.31,0.1352064)
      (0.32,0.143896) (0.33,0.1528416) (0.34,0.1620418) (0.35,0.1714946)
      (0.36,0.1811982) (0.37,0.1911508) (0.38,0.2013503) (0.39,0.2117946)
      (0.4,0.2224817) (0.41,0.2334091) (0.42,0.2445746) (0.43,0.2559757)
      (0.44,0.2676098) (0.45,0.2794741) (0.46,0.2915659) (0.47,0.3038821)
      (0.48,0.3164197) (0.49,0.3291751) (0.5,0.3421451) (0.51,0.355326)
      (0.52,0.3687139) (0.53,0.3823048) (0.54,0.3960945) (0.55,0.4100787)
      (0.56,0.4242533) (0.57,0.4386141) (0.58,0.4531582) (0.59,0.4678857)
      (0.6,0.4828153) (0.61,0.498185) (0.62,0.5135547) (0.63,0.5289244)
      (0.64,0.5442941) (0.65,0.5596639) (0.66,0.5750336) (0.67,0.5904033)
      (0.68,0.605773) (0.69,0.6211427) (0.7,0.6365124) (0.71,0.6518822)
      (0.72,0.6672519) (0.73,0.6826216) (0.74,0.6979913) (0.75,0.713361)
      (0.76,0.7287308) (0.77,0.7441005) (0.78,0.7594702) (0.79,0.7748399)
      (0.8,0.7902096) (0.81,0.8055793) (0.82,0.8209491) (0.83,0.8363188)
      (0.84,0.8516885) (0.85,0.8670582) (0.86,0.8824279) (0.87,0.8977976)
      (0.88,0.9131674) (0.89,0.9285371) (0.9,0.9439068) (0.91,0.9592765)
      (0.92,0.9746462) (0.93,0.9900159) (0.94,1.0053857) (0.95,1.0207554)
      (0.96,1.0361251) (0.97,1.0514948) (0.98,1.0668645) (0.99,1.0822342)
      (1,1.097604)
    };
    \addplot[limit static] coordinates {
      (0,0.01) (0.01,0.0121) (0.02,0.0144) (0.03,0.0169)
      (0.04,0.0196) (0.05,0.0225) (0.06,0.0256) (0.07,0.0289)
      (0.08,0.0324) (0.09,0.0361) (0.1,0.04) (0.11,0.0441)
      (0.12,0.0484) (0.13,0.0529) (0.14,0.0576) (0.15,0.0625)
      (0.16,0.0676) (0.17,0.0729) (0.18,0.0784) (0.19,0.0841)
      (0.2,0.09) (0.21,0.0961) (0.22,0.1024) (0.23,0.1089)
      (0.24,0.1156) (0.25,0.1225) (0.26,0.1296) (0.27,0.1369)
      (0.28,0.1444) (0.29,0.1521) (0.3,0.16) (0.31,0.1681)
      (0.32,0.1764) (0.33,0.1849) (0.34,0.1936) (0.35,0.2025)
      (0.36,0.2116) (0.37,0.2209) (0.38,0.2304) (0.39,0.2401)
      (0.4,0.25) (0.41,0.2601) (0.42,0.2704) (0.43,0.2809)
      (0.44,0.2916) (0.45,0.3025) (0.46,0.3136) (0.47,0.3249)
      (0.48,0.3364) (0.49,0.3481) (0.5,0.36) (0.51,0.3721)
      (0.52,0.3844) (0.53,0.3969) (0.54,0.4096) (0.55,0.4225)
      (0.56,0.4356) (0.57,0.4489) (0.58,0.4624) (0.59,0.4761)
      (0.6,0.49) (0.61,0.5041) (0.62,0.5184) (0.63,0.5329)
      (0.64,0.5476) (0.65,0.5625) (0.66,0.5776) (0.67,0.5929)
      (0.68,0.6084) (0.69,0.6241) (0.7,0.64) (0.71,0.6561)
      (0.72,0.6724) (0.73,0.6889) (0.74,0.7056) (0.75,0.7225)
      (0.76,0.7396) (0.77,0.7569) (0.78,0.7744) (0.79,0.7921)
      (0.8,0.81) (0.81,0.828) (0.82,0.846) (0.83,0.864)
      (0.84,0.882) (0.85,0.9) (0.86,0.918) (0.87,0.936)
      (0.88,0.954) (0.89,0.972) (0.9,0.99) (0.91,1.008)
      (0.92,1.026) (0.93,1.044) (0.94,1.062) (0.95,1.08)
      (0.96,1.098) (0.97,1.116) (0.98,1.134) (0.99,1.152)
      (1,1.17)
    };
    \addplot[limit ideal] coordinates {
      (0,0.01) (0.01,0.0121) (0.02,0.0144) (0.03,0.0169)
      (0.04,0.0196) (0.05,0.0225) (0.06,0.0256) (0.07,0.0289)
      (0.08,0.0324) (0.09,0.0361) (0.1,0.04) (0.11,0.0441)
      (0.12,0.0484) (0.13,0.0529) (0.14,0.0576) (0.15,0.0625)
      (0.16,0.0676) (0.17,0.0729) (0.18,0.0784) (0.19,0.0841)
      (0.2,0.09) (0.21,0.0961) (0.22,0.1024) (0.23,0.1089)
      (0.24,0.1156) (0.25,0.1225) (0.26,0.1296) (0.27,0.1369)
      (0.28,0.1444) (0.29,0.1521) (0.3,0.16) (0.31,0.1681)
      (0.32,0.1764) (0.33,0.1849) (0.34,0.1936) (0.35,0.2025)
      (0.36,0.2116) (0.37,0.2209) (0.38,0.2304) (0.39,0.2401)
      (0.4,0.25) (0.41,0.2601) (0.42,0.2704) (0.43,0.2809)
      (0.44,0.2916) (0.45,0.3025) (0.46,0.3136) (0.47,0.3249)
      (0.48,0.3364) (0.49,0.3481) (0.5,0.36) (0.51,0.3721)
      (0.52,0.3844) (0.53,0.3969) (0.54,0.4096) (0.55,0.4225)
      (0.56,0.4356) (0.57,0.4489) (0.58,0.4624) (0.59,0.4761)
      (0.6,0.49) (0.61,0.5041) (0.62,0.5184) (0.63,0.5329)
      (0.64,0.5476) (0.65,0.5625) (0.66,0.5776) (0.67,0.5929)
      (0.68,0.6084) (0.69,0.6241) (0.7,0.64) (0.71,0.6561)
      (0.72,0.6724) (0.73,0.6889) (0.74,0.7056) (0.75,0.7225)
      (0.76,0.7396) (0.77,0.7569) (0.78,0.7744) (0.79,0.7921)
      (0.8,0.81) (0.81,0.8281) (0.82,0.8464) (0.83,0.8649)
      (0.84,0.8836) (0.85,0.9025) (0.86,0.9216) (0.87,0.9409)
      (0.88,0.9604) (0.89,0.9801) (0.9,1) (0.91,1.0201)
      (0.92,1.0404) (0.93,1.0609) (0.94,1.0816) (0.95,1.1025)
      (0.96,1.1236) (0.97,1.1449) (0.98,1.1664) (0.99,1.1881)
      (1,1.21)
    };

    \nextgroupplot[limit utility,xtick={0.2,0.6,1}]
    \addplot[limit guide] coordinates {(0.2,-0.03) (0.2,0.1083148)};
    \addplot[limit guide] coordinates {(0.6,-0.03) (0.6,0.6400000)};
    \addplot[limit guide] coordinates {(1.0,-0.03) (1.0,1.4400000)};
    \addplot[limit dynamic] coordinates {
      (0,0) (0.01,0.0002873) (0.02,0.0011455) (0.03,0.0025695)
      (0.04,0.0045538) (0.05,0.0070929) (0.06,0.0101811) (0.07,0.0138125)
      (0.08,0.0179815) (0.09,0.0226822) (0.1,0.0279085) (0.11,0.0336548)
      (0.12,0.0399152) (0.13,0.0466846) (0.14,0.0539581) (0.15,0.0617319)
      (0.16,0.0700042) (0.17,0.0787761) (0.18,0.0880558) (0.19,0.0978678)
      (0.2,0.1083148) (0.21,0.12085) (0.22,0.1333852) (0.23,0.1459205)
      (0.24,0.1584557) (0.25,0.1709909) (0.26,0.1835261) (0.27,0.1960613)
      (0.28,0.2085966) (0.29,0.2211318) (0.3,0.233667) (0.31,0.2462022)
      (0.32,0.2587374) (0.33,0.2712727) (0.34,0.2838079) (0.35,0.2963431)
      (0.36,0.3088783) (0.37,0.3214135) (0.38,0.3339487) (0.39,0.346484)
      (0.4,0.3590192) (0.41,0.3715544) (0.42,0.3840896) (0.43,0.3966248)
      (0.44,0.4091601) (0.45,0.4216953) (0.46,0.4342305) (0.47,0.4467657)
      (0.48,0.4593009) (0.49,0.4718362) (0.5,0.4843714) (0.51,0.4969066)
      (0.52,0.5094418) (0.53,0.521977) (0.54,0.5345123) (0.55,0.5470475)
      (0.56,0.5595827) (0.57,0.5721179) (0.58,0.5846531) (0.59,0.5971883)
      (0.6,0.6097236) (0.61,0.6222588) (0.62,0.634794) (0.63,0.6473292)
      (0.64,0.6598644) (0.65,0.6723997) (0.66,0.6849349) (0.67,0.6974701)
      (0.68,0.7100053) (0.69,0.7225405) (0.7,0.7350758) (0.71,0.747611)
      (0.72,0.7601462) (0.73,0.7726814) (0.74,0.7852166) (0.75,0.7977518)
      (0.76,0.8102871) (0.77,0.8228223) (0.78,0.8353575) (0.79,0.8478927)
      (0.8,0.8604279) (0.81,0.8729632) (0.82,0.8854984) (0.83,0.8980336)
      (0.84,0.9105688) (0.85,0.923104) (0.86,0.9356393) (0.87,0.9481745)
      (0.88,0.9607097) (0.89,0.9732449) (0.9,0.9857801) (0.91,0.9983153)
      (0.92,1.0108506) (0.93,1.0233858) (0.94,1.035921) (0.95,1.0484562)
      (0.96,1.0609914) (0.97,1.0735267) (0.98,1.0860619) (0.99,1.0985971)
      (1,1.1111323)
    };
    \addplot[limit static] coordinates {
      (0,0.04) (0.01,0.0441) (0.02,0.0484) (0.03,0.0529)
      (0.04,0.0576) (0.05,0.0625) (0.06,0.0676) (0.07,0.0729)
      (0.08,0.0784) (0.09,0.0841) (0.1,0.09) (0.11,0.0961)
      (0.12,0.1024) (0.13,0.1089) (0.14,0.1156) (0.15,0.1225)
      (0.16,0.1296) (0.17,0.1369) (0.18,0.1444) (0.19,0.1521)
      (0.2,0.16) (0.21,0.1681) (0.22,0.1764) (0.23,0.1849)
      (0.24,0.1936) (0.25,0.2025) (0.26,0.2116) (0.27,0.2209)
      (0.28,0.2304) (0.29,0.2401) (0.3,0.25) (0.31,0.2601)
      (0.32,0.2704) (0.33,0.2809) (0.34,0.2916) (0.35,0.3025)
      (0.36,0.3136) (0.37,0.3249) (0.38,0.3364) (0.39,0.3481)
      (0.4,0.36) (0.41,0.3721) (0.42,0.3844) (0.43,0.3969)
      (0.44,0.4096) (0.45,0.4225) (0.46,0.4356) (0.47,0.4489)
      (0.48,0.4624) (0.49,0.4761) (0.5,0.49) (0.51,0.5041)
      (0.52,0.5184) (0.53,0.5329) (0.54,0.5476) (0.55,0.5625)
      (0.56,0.5776) (0.57,0.5929) (0.58,0.6084) (0.59,0.6241)
      (0.6,0.64) (0.61,0.656) (0.62,0.672) (0.63,0.688)
      (0.64,0.704) (0.65,0.72) (0.66,0.736) (0.67,0.752)
      (0.68,0.768) (0.69,0.784) (0.7,0.8) (0.71,0.816)
      (0.72,0.832) (0.73,0.848) (0.74,0.864) (0.75,0.88)
      (0.76,0.896) (0.77,0.912) (0.78,0.928) (0.79,0.944)
      (0.8,0.96) (0.81,0.976) (0.82,0.992) (0.83,1.008)
      (0.84,1.024) (0.85,1.04) (0.86,1.056) (0.87,1.072)
      (0.88,1.088) (0.89,1.104) (0.9,1.12) (0.91,1.136)
      (0.92,1.152) (0.93,1.168) (0.94,1.184) (0.95,1.2)
      (0.96,1.216) (0.97,1.232) (0.98,1.248) (0.99,1.264)
      (1,1.28)
    };
    \addplot[limit ideal] coordinates {
      (0,0.04) (0.01,0.0441) (0.02,0.0484) (0.03,0.0529)
      (0.04,0.0576) (0.05,0.0625) (0.06,0.0676) (0.07,0.0729)
      (0.08,0.0784) (0.09,0.0841) (0.1,0.09) (0.11,0.0961)
      (0.12,0.1024) (0.13,0.1089) (0.14,0.1156) (0.15,0.1225)
      (0.16,0.1296) (0.17,0.1369) (0.18,0.1444) (0.19,0.1521)
      (0.2,0.16) (0.21,0.1681) (0.22,0.1764) (0.23,0.1849)
      (0.24,0.1936) (0.25,0.2025) (0.26,0.2116) (0.27,0.2209)
      (0.28,0.2304) (0.29,0.2401) (0.3,0.25) (0.31,0.2601)
      (0.32,0.2704) (0.33,0.2809) (0.34,0.2916) (0.35,0.3025)
      (0.36,0.3136) (0.37,0.3249) (0.38,0.3364) (0.39,0.3481)
      (0.4,0.36) (0.41,0.3721) (0.42,0.3844) (0.43,0.3969)
      (0.44,0.4096) (0.45,0.4225) (0.46,0.4356) (0.47,0.4489)
      (0.48,0.4624) (0.49,0.4761) (0.5,0.49) (0.51,0.5041)
      (0.52,0.5184) (0.53,0.5329) (0.54,0.5476) (0.55,0.5625)
      (0.56,0.5776) (0.57,0.5929) (0.58,0.6084) (0.59,0.6241)
      (0.6,0.64) (0.61,0.6561) (0.62,0.6724) (0.63,0.6889)
      (0.64,0.7056) (0.65,0.7225) (0.66,0.7396) (0.67,0.7569)
      (0.68,0.7744) (0.69,0.7921) (0.7,0.81) (0.71,0.8281)
      (0.72,0.8464) (0.73,0.8649) (0.74,0.8836) (0.75,0.9025)
      (0.76,0.9216) (0.77,0.9409) (0.78,0.9604) (0.79,0.9801)
      (0.8,1) (0.81,1.0201) (0.82,1.0404) (0.83,1.0609)
      (0.84,1.0816) (0.85,1.1025) (0.86,1.1236) (0.87,1.1449)
      (0.88,1.1664) (0.89,1.1881) (0.9,1.21) (0.91,1.2321)
      (0.92,1.2544) (0.93,1.2769) (0.94,1.2996) (0.95,1.3225)
      (0.96,1.3456) (0.97,1.3689) (0.98,1.3924) (0.99,1.4161)
      (1,1.44)
    };
  \end{groupplot}
  \limitAxes{1}{U}{\theta}
  \path (group c1r1.south west) -- (group c2r1.south east) coordinate[midway] (center);
  \node[below=.72cm,font=\footnotesize] at (center) {%
    \tikz[baseline=-.55ex]\draw[limit dynamic](0,0)--(.55,0);\ Optimum\qquad
    \tikz[baseline=-.55ex]\draw[limit static](0,0)--(.55,0);\ Static delegation\qquad
    \tikz[baseline=-.55ex]\draw[limit ideal](0,0)--(.55,0);\ First best};
  \end{tikzpicture}
  \caption{Indirect utility functions in the limit problem.}
  \label{fig: uniform-limit-utility}
\end{figure}
\endgroup

The intuition is as follows. Two forces determine how the cap evolves over time. On the one hand, as the lowest types separate, the principal's preferred action for the remaining types increases. On the other hand, as skimming approaches its end, the principal has less reason to distort the cap upward to accelerate learning. Because of these countervailing forces, the optimal action path can be non-monotone. However, at the static cap, the action would be considerably above the principal's preferred action for the remaining types. The optimality conditions for the Hamiltonian imply that, when the upward distortion is this large, the second force cannot offset the first, and the cap must be increasing. But since the terminal action is below the static cap, the cap cannot be increasing at the last date at which it equals the static cap. Hence, the static cap is never attained.


The sketch leaves several steps to the Appendix. For Theorem \ref{thm: equilibrium partition}, one of the main difficulties is to establish the payoff comparisons uniformly for all sufficiently large $\delta$, without imposing a bound on how long learning takes. 
For Theorem \ref{thm: equilibrium delegation}, the main step is to justify the continuous-time approximation. In the Appendix, we show that, as $\delta\to 1$, any sequence of monotone MPBEs has a subsequence whose outcomes converge to a feasible path of the limit problem. Conversely, we also construct monotone MPBEs that approximate the optimal path, which also verifies the existence of a monotone MPBE. Focusing on the uniform distribution also simplifies exposition, and in the proofs, log-concavity of the density also plays a role in several steps of the proofs. 

\section{Discussion}\label{sec: discussion}

In the following, we discuss two aspects of our analysis. First, we study the role of the monotonicity restriction. Second, we ask how much the principal benefits from her ability to commit to a delegation set within each period, by comparing Coasian delegation to dynamic cheap talk. 


\subsection{Non-monotone equilibrium} 

In the main analysis, we require actions to be weakly increasing in type. As a result, the types choosing any given action form an interval. We briefly discuss a theoretical implication of this restriction. 

We can construct an example of a non-monotone MPBE whose outcome cannot be replicated by any monotone MPBE. A high-level intuition is that in Coasian delegation, the single-crossing property only implies that the average action $A(\theta|h_{t})$ is weakly increasing in types, and the per-period action $a_{t}(\theta)$ may not be monotone. Then, it may be possible that the level sets of $a_{t}(\theta)$ contain a non-convex element. 

Below, we give one simple example for illustration.\footnote{For ease of exposition, we relax the Markov restriction. However, one can construct a non-monotone MPBE with arbitrarily close action paths. The proof is available upon request.}  Suppose $f$ is uniform. Fix $\beta=5/17$ and a sufficiently large $\delta$, which we construct below. By the observation discussed in the proof sketch of Section \ref{sec: main}, since $1-4\beta<0$, the unique monotone PBE is permanent pooling for all sufficiently large $\delta$. That is, the principal posts a singleton delegation $\{1/2\}$ that forces every agent type to take the prior mean at every history. 

Consider now the following non-monotone strategy profile. Fix a sufficiently large integer $N$ and let $x=1/17$. In period $1$, the principal offers two actions, $\mE[\theta]=1/2$ and $(1-x)/2$. Types in $[x,1-x]$ choose $1/2$, while the remaining types choose $(1-x)/2$. The principal then assigns the middle types $1/2$ forever and the remaining types $(1-x)/2$ through period $N$. In period $N+1$, she offers the latter group the delegation set $\{x/2,1-x/2\}$. Types in $[0,x]$ choose $x/2$, while types in $[1-x,1]$ choose $1-x/2$. The principal assigns each group its chosen action in all subsequent periods. Table \ref{tab: non-monotone equilibrium} summarizes the equilibrium action paths.

\begin{table}[ht]
    \centering
    \renewcommand{\arraystretch}{1.4}
    \setlength{\tabcolsep}{18pt}
    \begin{tabular}{r@{${}\leq\theta\leq{}$}l|c|c}
        \multicolumn{2}{c|}{Types $\theta\in\Theta$} & Periods $t\leq N$ & Periods $t>N$ \\
        \hline
        $0$     & $1/17$  & $8/17$ & $1/34$  \\
        $1/17$  & $16/17$ & $1/2$  & $1/2$   \\
        $16/17$ & $1$     & $8/17$ & $33/34$ \\
    \end{tabular}
    \caption{Non-monotone equilibrium.}
    \label{tab: non-monotone equilibrium}
\end{table}

These strategies constitute a PBE when $\delta^{N}=3/35$ and $N$ is sufficiently large. At this discount factor, one can check that the two cutoff types are indifferent between the two initial actions. Since present-discounted average actions increase in types, incentive compatibility follows from single crossing. The principal's sequential optimality also follows if any deviation induces all types to pool immediately, followed by a pooling MPBE at the posterior mean. The principal earns at least her pooling payoff at every on-path history.  

Finally, we again emphasize that we find such equilibria implausible in practice. In this equilibrium, types in both tails choose the same initial action because they expect the principal to offer them a choice between two extreme actions in the distant future. The principal, in turn, is willing to offer this choice precisely because she expects only types in the two tails to choose that initial action, despite the single-crossing property of both players' preferences. We view equilibria that rely on such tacit coordination of beliefs as less relevant for understanding the economic implications of Coasian delegation and therefore exclude them from our main analysis. From a theoretical perspective, it may be interesting to explore whether a natural equilibrium refinement can rule out such non-monotone equilibria. 

\subsection{Coasian cheap talk}

When the discount factor is high, the actions in any given period have a small direct impact on the principal's present-discounted payoff. Delegation thus serves primarily as a means of revealing information, suggesting a natural connection between Coasian delegation and dynamic cheap talk. We briefly discuss the similarities and differences between the two problems. 

Consider the following \emph{Coasian cheap talk} problem. Time is discrete and infinite. At the beginning of the game, the agent privately observes her type $\theta$, which is persistent across time. At each period, the agent sends a message $s\in S$ to the principal, where $S$ is some sufficiently large message space. The principal observes $s$, updates her belief about $\theta$, and then chooses an action $a\in A$. The flow payoffs are the same as before. We call an MPBE in Coasian cheap talk \emph{monotone} if, at every history, the types in the support of the principal's belief who send any given message form an interval.\footnote{As in Coasian delegation, we assume that if a message is sent by no type in the support of the principal's current belief, she assigns probability one to the lowest type in that support.} 

Except for its infinite horizon, Coasian cheap talk is identical to the dynamic cheap talk problem in \citet{golosov2014dynamic}. They show that when the bias $\beta$ is sufficiently small, there exist prior distributions for which a (non-monotone partition) equilibrium fully reveals the agent's private information over time. However, such an equilibrium need not maximize the principal's payoff, and the general structure of equilibria remains largely unexplored. As we show below, the connection to Coasian delegation partially reveals the structure of monotone partition equilibria. 

\begin{proposition}\label{prop: Coasian cheap talk}
    Theorem \ref{thm: equilibrium partition} also holds in Coasian cheap talk. For sufficiently large $\delta$, the principal weakly prefers some monotone MPBE in Coasian delegation to every monotone MPBE in Coasian cheap talk. 
\end{proposition}

The intuition for the first result follows directly from the proof sketch in the previous section. Recall that, under the simplifying assumption that all intervals become absorbing in finite time, the argument for bottom skimming in Coasian delegation focuses primarily on the actions taken in absorbing intervals. In both games, once an interval becomes absorbing, the principal optimally implements the posterior mean in every subsequent period. The same reasoning therefore applies to Coasian cheap talk.

\begingroup
\definecolor{limitBlue}{HTML}{145B95}
\definecolor{limitRust}{HTML}{CD661F}
\tikzset{
  limit stroke/.style={line width=1.6pt,line join=round},
  limit dynamic/.style={limit stroke,line width=1.8pt,limitBlue,no marks},
  limit static/.style={limit stroke,line width=1.8pt,limitRust,dashed,no marks},
  limit dots/.style={limit stroke,line cap=round,dash pattern=on 0pt off 2.55pt,no marks},
  limit guide/.style={limit dots,black!53},
  limit ideal/.style={limit dots,line width=1.8pt,black!80}
}
\pgfplotsset{
  limit pair/.style={
    scale only axis,width={\dimexpr.5\linewidth-1.94cm\relax},height=3.6cm,
    axis lines*=left,axis line style={limit stroke,black},
    tick style={limit stroke,black},tick align=outside,major tick length=2.5pt,
    tick label style={font=\footnotesize,inner sep=2.5pt},
    scaled ticks=false,enlargelimits=false,xmin=0
  },
  limit time/.style={
    xmax=8,ymax=1.02,xtick={2,4,6,8},domain=0:8,samples=161
  },
  limit action/.style={
    limit time,ymin=.45,yticklabels={$1/2$,$1{-}2\beta$,$1{-}\beta$,$1$}
  },
  limit cutoff/.style={
    limit time,ymin=0,yticklabels={$1{-}4\beta$,$1{-}2\beta$,$1$}
  },
  limit utility/.style={
    xmax=1,ymin=-.03,ymax=1.5,ytick=\empty,domain=0:1,samples=101,
    xticklabels={$1{-}4\beta$,$1{-}2\beta$,$1$}
  }
}
\newcommand{\limitAxes}[3]{%
  \foreach \col in {1,2}{
    \node[above=2pt,font=\small] at (group c\col r#1.north west) {$#2$};
    \node[right=3pt,font=\small] at (group c\col r#1.south east) {$#3$};
  }
  \path ([xshift=-1.28cm]group c1r#1.west) -- ([xshift=.64cm]group c2r#1.east);
}

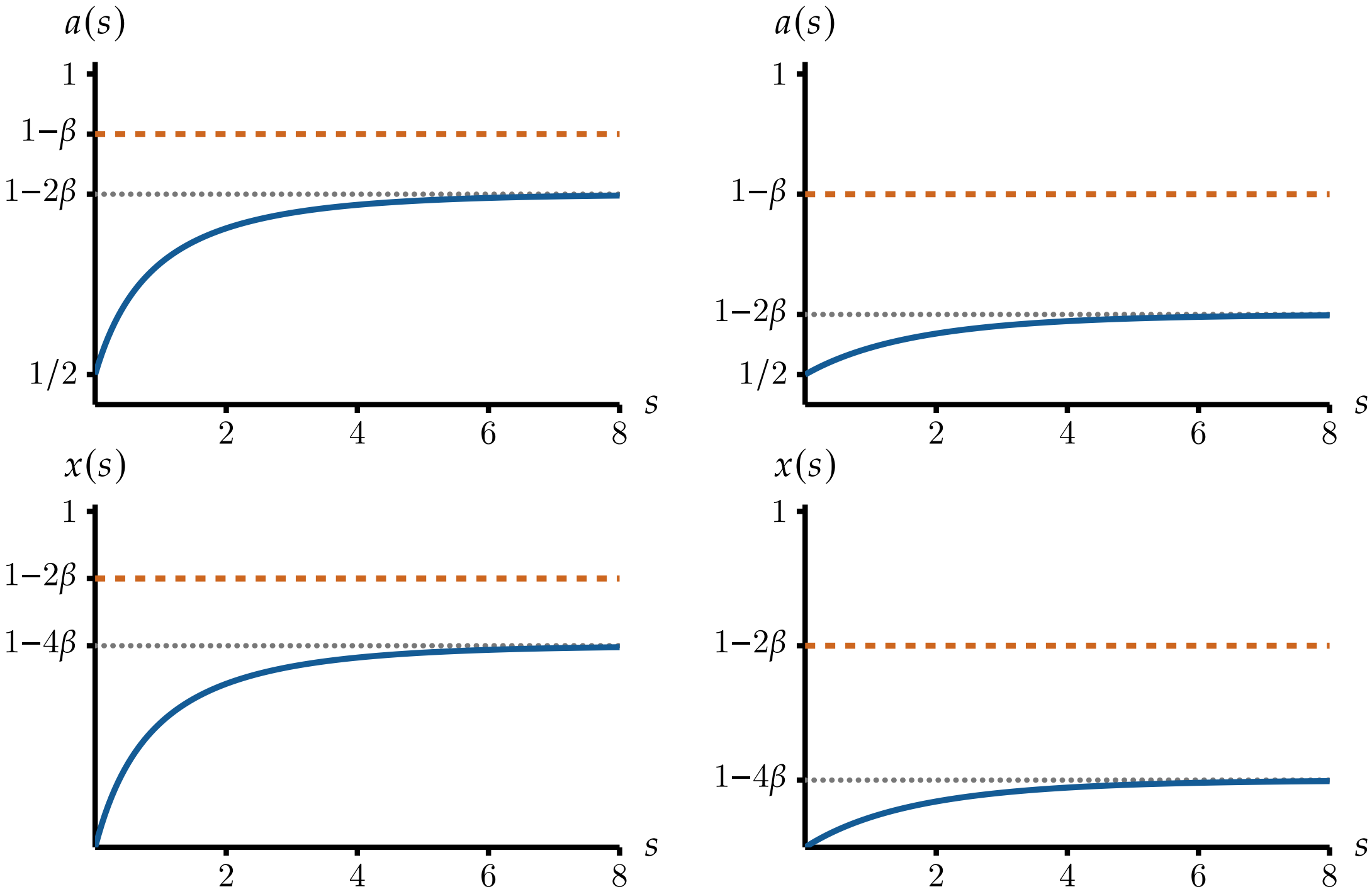
\begin{figure}[htbp]
  \centering
  \begin{tikzpicture}
  \begin{groupplot}[
    group style={group size=2 by 2,horizontal sep=1.95cm,vertical sep=1.05cm},
    limit pair
  ]
    \nextgroupplot[limit action,ytick={0.5,0.8,0.9,1}]
    \addplot[limit guide] coordinates {(0,0.8) (8,0.8)};
    \addplot[limit static] coordinates {(0,0.9) (8,0.9)};
    \addplot[limit dynamic] {1-0.2/(1-0.6*exp(-x/2))};

    \nextgroupplot[limit action,ytick={0.5,0.6,0.8,1}]
    \addplot[limit guide] coordinates {(0,0.6) (8,0.6)};
    \addplot[limit static] coordinates {(0,0.8) (8,0.8)};
    \addplot[limit dynamic] {1-0.4/(1-0.2*exp(-x/2))};

    \nextgroupplot[limit cutoff,ytick={0.6,0.8,1}]
    \addplot[limit guide] coordinates {(0,0.6) (8,0.6)};
    \addplot[limit static] coordinates {(0,0.8) (8,0.8)};
    \addplot[limit dynamic] {1-0.4/(1-0.6*exp(-x/2))};

    \nextgroupplot[limit cutoff,ytick={0.2,0.6,1}]
    \addplot[limit guide] coordinates {(0,0.2) (8,0.2)};
    \addplot[limit static] coordinates {(0,0.6) (8,0.6)};
    \addplot[limit dynamic] {1-0.8/(1-0.2*exp(-x/2))};
  \end{groupplot}
  \limitAxes{1}{a(s)}{s}
  \limitAxes{2}{x(s)}{s}
  \end{tikzpicture}
  \caption{Limit paths under Coasian cheap talk.}
  \label{fig: uniform-limit-cheap-talk-path}
\end{figure}

\endgroup

The two games differ only in the principal's ability to commit within each period. Intuitively, since the weight on any single period's payoff vanishes as $\delta\to 1$, one might expect equilibrium outcomes in the two games to coincide in the limit. We show, however, that whenever $\mE[\theta]>2\beta$, so that full pooling is not a monotone MPBE under Coasian delegation, the principal can earn a strictly higher payoff under Coasian delegation than under Coasian cheap talk. 

To see why this is the case, recall that under Coasian delegation, the principal optimally sets the cap above her preferred action for the remaining types to accelerate learning. Under Coasian cheap talk, however, the principal chooses the action only after observing the agent's message. Since her action does not affect continuation play in a Markov equilibrium, she always chooses the posterior mean. Therefore, the principal cannot credibly promise higher actions to accelerate learning. Figure \ref{fig: uniform-limit-cheap-talk-path} illustrates the resulting paths of actions and cutoffs under Coasian cheap talk.


Of course, however, this result depends on our equilibrium concept. In particular, without the Markov restriction, the principal may choose an action other than the posterior mean in equilibrium because the agent can punish any deviation by pooling forever. In the Appendix, we establish a form of semi-equivalence by showing that any sequence of monotone MPBEs in Coasian delegation can be approximated by a sequence of PBEs in Coasian cheap talk as $\delta\to 1$, and any monotone MPBE in Coasian cheap talk has an outcome-equivalent PBE in Coasian delegation. 

\section{Conclusion}\label{sec: conclusion}

The delegation literature studies how much discretion a principal should grant an informed agent whose interests differ from her own. We have studied this question in a long-term relationship in which the principal cannot commit to future delegation rules. The central difficulty in such relationships is that the agent's use of discretion may reveal the very information that makes delegation valuable to the principal in the first place. Once the principal acquires this information, she has less reason to leave discretion to the agent. Our analysis shows that the resulting ratchet effect can limit both the discretion the principal grants and the information she acquires.

Our findings highlight both similarities and differences between Coasian delegation and durable-good monopoly. In both settings, the principal's incentive to revise future policies undermines her ability to screen today. The welfare implications, however, differ. In durable-good monopoly, buyers benefit from the seller's inability to commit to future prices, whereas in Coasian delegation, almost every agent type benefits from the principal's ability to commit to future delegation rules. Exploring Coasian dynamics in a unified framework is a natural direction for future research. 

\titleformat{\section}
		{\Large\bfseries}     
         {Appendix \thesection:}
        {0.5em}
        {}
        []

\renewcommand{\thetheorem}{A.\arabic{theorem}}
\setcounter{theorem}{0}

\appendix 

\section{Preliminaries}\label{sec: preliminary}

In the Appendix, we provide the proofs of the results in the main sections. To cover the lottery extension discussed after Definition \ref{def: monotone PBE}, we allow for lotteries over actions in the proofs and identify each deterministic action with the corresponding degenerate lottery. 

For each history $h_{t}$ and for each type $\theta\in \Theta(h_{t})$, let $a_{t+s}(\theta|h_{t})$ be her action at period $t+s$ conditional on $h_{t}$. The induced present-discounted moments of continuation actions are defined by 
\begin{align*}
    A^{i}(\theta|h_{t})=(1-\delta)\sum_{s=0}^{\infty}\delta^{s}\mE[a_{t+s}(\theta|h_{t})^{i}], 
\end{align*} 
for $i\in \{1,2\}$. For the first moment $i=1$, we sometimes omit the superscript and write $A(\theta|h_{t})=A^{1}(\theta|h_{t})$. Then, the present-discounted expected payoff to agent type $\theta$ is written as 
\begin{align*}
    U(\theta|h_{t})=2A^{1}(\theta|h_{t})\cdot (\theta+\beta)-A^{2}(\theta|h_{t}). 
\end{align*}
The sequential optimality of the agent's strategy implies the incentive compatibility constraint as in standard mechanism design problems: each type should not have an incentive to mimic another type in $\Theta(h_{t})$. This implies the following observation. 

\begin{lemma}\label{lem: incentive compatibility}
    If the agent's strategy is sequentially optimal, then, at each history $h_{t}$, $U(\theta|h_{t})$ has a convex extension on $\Theta$ and $A(\theta|h_{t})$ is weakly increasing on $\Theta(h_{t})$. 
\end{lemma}

Here, note that $U(\theta|h_{t})$ is defined over a subset $\Theta(h_{t})\subset \Theta$. Therefore, relative to the standard characterization, we modify our claim using a convex extension. A function $g:S\to\mR$ defined on $S\subset \Theta$ is said to have a convex extension on $\Theta$ if there is a function that is convex on $\Theta$ and coincides with $g$ on $S$. The proof is a standard application of the envelope formula and therefore omitted. 

In our game, there are multiple equilibria without any restriction on off-path beliefs. For example, if the common discount factor is sufficiently large, we can always construct an MPBE where the principal posts a singleton delegation set $\{\mE[\theta]\}$ at every on-path history. 

\begin{proposition}\label{prop: pooling}
    Under unrestricted off-path beliefs, there exists $\bar{\delta}\in (0,1)$ such that, for every $\delta\geq\bar{\delta}$ and every truncation of $\mF$ to an interval $[x,y]\subset [0,1]$, permanent pooling at the posterior mean is a PBE outcome.
\end{proposition} 

\begin{proof}[Proof of Proposition \ref{prop: pooling}]
    Let $m=\mE[\theta|\theta\in [x,y]]$ be the mean of the truncated distribution. Note that $\min\{m-x,y-m\}\geq c(y-x)$, where $c=(\min f/\max f)/2>0$. We construct an off-path strategy profile and a belief system that supports pooling $D_{t}=\{m\}$ at every on-path history. Consider any prior density $f$ over an interval $[x,y]\subset [0,1]$ such that $f(\theta)>0$ for all $\theta\in [x,y]$. 

    The construction is as follows. 
    Suppose that the principal posts a delegation set $D_{t}\neq\{m\}$. Then, we fix $a_{t}\in D_{t}$ and let all types choose the same action $a_{t}$, after which the posterior belief does not change and the principal posts $\{m\}$ at all subsequent histories. 
    After any $b_{t}\in D_{t}\setminus\{a_{t}\}$, we assign the off-path belief that is degenerate at some point $z(b_{t})\in[x,y]$, and the principal posts $\{z(b_{t})\}$ forever. These continuations are sequentially optimal because the principal's loss is zero and the agent has a unique action. 
    
    It remains to choose $a_{t}$ and $z(b_{t})$ for each $D_{t}\neq \{m\}$ so that every agent type finds it optimal to choose $a_{t}$. The construction depends on two cases. 

    First, assume $m-x\geq \beta/2$. Then, take $a_{t}\in \arg\min_{a\in D_{t}}\mE[(a-m)^{2}]$. We take expectations because $D_{t}$ may contain randomized actions. Then, set 
    \begin{align*}
        z(b_{t})=m-\frac{1-\delta}{\delta}\cdot (\mE[b_{t}]-\mE[a_{t}]).
    \end{align*}
    The present-discounted payoff from choosing $b_{t}\in D_{t}\setminus\{a_{t}\}$ is then 
    \begin{align*}
        & 2(\theta+\beta)\mE[(1-\delta)b_{t}+\delta z(b_{t})]-\mE[(1-\delta)(b_{t})^{2}+\delta (z(b_{t}))^{2}] \\
        &= 2(\theta+\beta)\mE[(1-\delta)a_{t}+\delta m]-\mE[(1-\delta)(b_{t})^{2}+\delta (z(b_{t}))^{2}] \\
        &\leq 2(\theta+\beta)\mE[(1-\delta)a_{t}+\delta m]-\mE[(1-\delta)(a_{t})^{2}+\delta m^{2}],
    \end{align*}
    where the last inequality follows from the choice of $a_{t}\in D_{t}$, noting that for each $a\in \Delta(A)$, we have $\mE[a^{2}]=\mE[(a-m)^{2}]+2\mE[a]m-m^{2}$. The last expression is the present-discounted payoff from choosing $a_{t}$, and therefore, the agent's sequential optimality is satisfied. Note that the action space $A$ is compact, so there exists a bound $\bar{\delta}\in (0,1)$ such that $z(b_{t})\in [x,y]$ for all $b_{t}\in D_{t}$ whenever $\delta\geq \bar{\delta}$. 

    Second, assume $m-x\leq \beta/2$. Take $a_{t}\in \arg\min_{a\in D_{t}}\mE[(a-x-\beta)^{2}]$ and set
    \begin{align*}
        z(b_{t})=m-(m-x)\cdot \left|\frac{\mE[b_{t}]-\mE[a_{t}]}{\max A-\min A}\right|.
    \end{align*}
    By construction, $z(b_{t})\in[x,m]\subset [x,y]$. For every $\theta\in[x,y]$, we have
    \begin{align*}
        \mE[(b_{t}-\theta-\beta)^{2}] 
        &\geq \mE[(a_{t}-\theta-\beta)^{2}]- 2(\theta-x)(\mE[b_{t}]-\mE[a_{t}]),\\
        (z(b_{t})-\theta-\beta)^{2}
        &=(m-\theta-\beta)^{2}+(z(b_{t})-m)(z(b_{t})+m-2(\theta+\beta)) \\
        &\geq (m-\theta-\beta)^{2}+\beta(m-z(b_{t}))\\
        &\geq (m-\theta-\beta)^{2}+2\kappa\beta(\theta-x)|\mE[b_{t}]-\mE[a_{t}]|,
    \end{align*}
    for a constant $\kappa>0$ that is independent of the posterior, where the first inequality follows from $\mE[(b_{t}-x-\beta)^{2}]-\mE[(a_{t}-x-\beta)^{2}]\geq 0$ and the second inequality follows from $z(b_{t})\leq m\leq x+\beta/2$. The last inequality uses $m-x\geq c(y-x)$. Thus, if $\delta$ is sufficiently large so that $\delta\beta\kappa\geq (1-\delta)$, then every agent type finds it optimal to choose $a_{t}$. Since all types pool after any deviation by the principal, the principal's sequential optimality is also satisfied. 
\end{proof}

The proof constructs off-path plays that make pooling an equilibrium. Intuitively, whenever the principal posts a different delegation set $D_{t}\neq \{\mE[\theta]\}$ on the path of play, we let every agent type choose a common action $a_{t}\in D_{t}$, so that the principal does not have an incentive to change her delegation sets. To ensure that every agent type does not have an incentive to deviate from such a pooling, we assign an appropriate off-path belief for the principal at each action $b_{t}\in D_{t}\setminus \{a_{t}\}$. The construction must depend on $b_{t}$ because different types have different preferences over actions. We need that $\delta$ is large, because if $\delta$ is very small, the game is essentially a static delegation problem, and we know that the optimal delegation set is generally not a singleton. 

\section{Proof of Proposition \ref{prop: commitment}} 

\begin{proof}[Proof of Proposition \ref{prop: commitment}]
    Consider any strategy profile that satisfies the sequential optimality of the agent. For any history $h_{t}$ such that the posterior $\mF(\theta|h_{t})$ is a truncation of the prior $\mF$ on a non-degenerate interval $\Theta(h_{t})=[x,y]$, we have 
    \begin{align*}
        V(h_{t})&=\int_{x}^{y} 2A(\theta|h_{t})\theta -A^{2}(\theta|h_{t})d\mF(\theta|h_{t})\\
        &=\int_{x}^{y} \left\{\frac{dU(\theta|h_{t})}{d\theta}\theta-\left(\frac{dU(\theta|h_{t})}{d\theta}(\theta+\beta)-U(\theta|h_{t})\right)\right\}d\mF(\theta|h_{t})\\
        &=\int_{x}^{y} \left\{U(\theta|h_{t})-\beta\frac{dU(\theta|h_{t})}{d\theta}\right\}f(\theta|h_{t})d\theta, 
    \end{align*} 
    where the second line uses the envelope formula. Note that, even in the static delegation problem, the same computation implies that the principal's expected payoff is the identical linear functional on the agent's indirect utility function. 
    
    In the static problem with lotteries, the principal can implement the same indirect utility function $U(\theta|h_{1})$ by offering each type $\theta$ the lottery that draws period $t$ with probability $(1-\delta)\delta^{t-1}$ and implements the action prescribed for $\theta$ in that period. This menu is incentive compatible because each type can mimic the entire strategy of any other type. Thus, the static optimum with lotteries bounds the principal's commitment payoff from above. Under log-concavity, a deterministic interval is optimal even among menus of lotteries by Corollary 3 of \citet{kleiner2022optimal}. The principal therefore attains the bound by committing to offer $D^{*}$ at every history. 
\end{proof}

\section{Proof of Theorem \ref{thm: equilibrium partition}}

Note that the agent's indirect utility function is convex and therefore differentiable at almost every point. At the endpoints of a support, we take the left- and right-derivatives whenever they appear. 

The first lemma below provides an alternative representation of the principal's payoff as a functional of the slopes of the agent's indirect utility functions. 

\begin{lemma}\label{lem: indirect utility slope}
    At any history $h_{t}$ with an interval support $\Theta(h_{t})=[x,y]$, the principal's present-discounted payoff can be expressed as
    \begin{align*}
        V(h_{t})
        =U(x|h_{t})+(\mE[\theta|h_{t}]-x-\beta)U'(x|h_{t})
        +\int_{x}^{y}\Phi(s|h_{t})dU'(s|h_{t}),
    \end{align*}
    where
    \begin{align*}
        \Phi(s|h_{t})
        =\int_{s}^{y}(\theta-s-\beta)d\mF(\theta|h_{t}).
    \end{align*}
    If there exists $c\in(x,y)$ such that $\mE[\theta|c\leq\theta\leq y]=c+\beta$, then, for $s\in[x,y)$, we have $\Phi(s|h_{t})\geq0$ if and only if $s\leq c$. Otherwise, $\Phi(s|h_{t})\leq0$ for all $s\in[x,y]$. 
\end{lemma}

\begin{proof}[Proof of Lemma \ref{lem: indirect utility slope}] 
    An analogous rearrangement is used in some papers in static delegation problems, such as \citet{kleiner2022optimal}. However, since our model itself is different, we present the proof for completeness. By the definition of $\Phi$, 
    \begin{align*}
        \Phi(x|h_{t})
        &=\mE[\theta|h_{t}]-x-\beta,\\
        \Phi(y|h_{t})
        &=0,\\
        d\Phi(s|h_{t})/ds 
        &=-(1-\mF(s|h_{t}))+\beta f(s|h_{t}).
    \end{align*}
    Hence, integration by parts gives
    \begin{align*}
        & \int_{x}^{y}\Phi(s|h_{t})dU'(s|h_{t})\\
        &=-\Phi(x|h_{t})U'(x|h_{t})
        -\int_{x}^{y}\Phi'(s|h_{t})U'(s|h_{t})ds\\
        &=-\Phi(x|h_{t})U'(x|h_{t})+\int_{x}^{y}(1-\mF(s|h_{t}))U'(s|h_{t})ds-\beta\int_{x}^{y}U'(s|h_{t})d\mF(s|h_{t})\\
        &=-\Phi(x|h_{t})U'(x|h_{t})+\int_{x}^{y}(U(\theta|h_{t})-U(x|h_{t}))d\mF(\theta|h_{t})-\beta\int_{x}^{y}U'(s|h_{t})d\mF(s|h_{t})\\
        &=V(h_{t})-U(x|h_{t})-(\mE[\theta|h_{t}]-x-\beta)U'(x|h_{t}),
    \end{align*}
    where the fourth equality follows by the envelope formula applied to the definition of $V(h_{t})$. Rearranging terms, we get the expression in the statement. 

    Finally, $\Phi(s|h_{t})=[1-\mF(s|h_{t})][\mE[\theta|\theta\in [s,y]]-s-\beta]$, which one can check using integration by parts. It is known that if the posterior density is log-concave, its "mean residual life" $\mE[\theta|\theta\in [s,y]]-s$ is strictly decreasing in $s$.\footnote{We use this property throughout the Appendix. See \citet{bagnoli2005log} for a detailed discussion on the relation between log-concave densities and mean-residual-life functions.} This completes the latter statement. 
\end{proof}

Recall that we focus on monotone equilibria. In these equilibria, any history and the strategy profile induce a posterior belief that is either a degenerate belief or a truncation of the prior over a non-degenerate interval. We will therefore focus on such posteriors for the rest of the proof. 

The next lemma characterizes the sizes of the posterior intervals that are absorbing. 

\begin{lemma}\label{lem: absorbing threshold}
    For any $\epsilon>0$, if $\delta$ is sufficiently large, then, in any monotone MPBE, every posterior interval $I=[x,y]$ such that $\mE[\theta|I]-x\leq 2\beta-\epsilon$ is absorbing. 
\end{lemma}

\begin{proof}[Proof of Lemma \ref{lem: absorbing threshold}]
    Fix $\epsilon>0$ and consider any posterior interval $I=[x,y]$ such that $\mE[\theta|I]-x\leq 2\beta-\epsilon$. As discussed in the proof of Lemma \ref{lem: indirect utility slope}, log-concavity implies that the mean residual life is decreasing. Hence,
    \begin{align*}
        \mE[\theta|\theta\in [s,r]]-s
        \leq 2\beta-\epsilon,
    \end{align*}
    for every $[s,r]\subset I$. Moreover, note that every interval of length at most $\beta$ is absorbing: in this case, $\Phi$ is nonpositive, and therefore, Lemma \ref{lem: indirect utility slope} implies that permanent pooling induces the uniquely optimal outcome even under commitment. 
    
    Here, we show that, for sufficiently large $\delta$, every history with a non-absorbing interval $J=[l,r]\subseteq I$ has a future history with a non-absorbing interval. Suppose not. Then, there is a first period in which $J$ is divided into absorbing intervals. Let $m(\theta)$ be the posterior mean of the next-period interval containing $\theta$, and let $a_{t}(\theta)$ be the action selected in that period. 
    
    Since every interval is absorbing, we have
    \begin{align*}
        A^{i}(\theta|h_{t})
        &=(1-\delta)\mE[a_{t}(\theta)^{i}]
        +\delta m(\theta)^{i},
    \end{align*}
    for each $i\in \{1,2\}$. Now, note that the envelope formula implies
    \begin{align*}
        U(r|h_{t})-U(l|h_{t})
        =2\int_{l}^{r}A(\theta|h_{t})d\theta.
    \end{align*}
    Therefore, substituting the expressions for $A^{i}$ into the envelope formula, 
    \begin{align*}
        &\delta\left\{
        u_{A}(m(r),r)-u_{A}(m(l),l)
        -2\int_{l}^{r}m(\theta)d\theta
        \right\}\\
        &=(1-\delta)\left\{
        2\int_{l}^{r}\mE[a_{t}(\theta)]d\theta
        -\mE[u_{A}(a_{t}(r),r)]+\mE[u_{A}(a_{t}(l),l)]
        \right\}. 
    \end{align*}
    Since the action space is compact and flow payoffs are continuous, the right-hand side is bounded above by $(1-\delta)\cdot M$ for some finite constant $M$. 

    For the left-hand side, consider any $l\leq s<t\leq r$. If we have $m(s)<m(t)$, then, by assumption, it holds that $m(s)\leq t$ and $m(t)-t\leq 2\beta-\epsilon$. Thus,
    \begin{align*}
        u_{A}(m(t),t)-u_{A}(m(s),s)
        &=2m(s)(t-s)+(m(t)-m(s))(2(t+\beta)-m(s)-m(t))\\
        &\geq 2m(s)(t-s)+\epsilon(m(t)-m(s)).
    \end{align*}
    Summing over adjacent partition points and taking the limit of the resulting Riemann sums, we obtain $\delta\epsilon(m(r)-m(l))\leq(1-\delta)M$. 

    Now, since the density function $f$ is continuous and $f(\theta)>0$ for all $\theta\in \Theta$, there exists a positive number $\eta>0$ such that, for any interval $J=[l,r]\subseteq I$ with $r-l\geq\beta$ and for any non-singleton partition of $J$ into intervals, we have $m(r)-m(l)\geq\eta$. Hence, $\delta\epsilon\eta\leq(1-\delta)\cdot M$. If $\delta$ is sufficiently large, we cannot have this inequality. Therefore, $J$ must have a future history with a non-absorbing interval. 

    Suppose now that $I$ is non-absorbing. By the above argument, we can repeatedly choose non-absorbing posteriors $\{I_{n}\}_{n\in \mN}$ such that $I_{n}\subset I_{n-1}$ with $I_{n}\neq I_{n-1}$ for all $n$, where $I_{0}=I$. Let 
    \begin{align*}
        I_{\infty}=\bigcap_{n=1}^{\infty}I_{n}=[u,v],
    \end{align*}
    for some $u<v$. Note that each interval $I_{n}$ has length greater than $\beta$, and thus, we have $v-u\geq\beta$. Let $m_{\infty}=\mE[\theta|\theta\in I_{\infty}]$. 

    At each history $h_{n}$ with posterior $I_{n}$, all types in $I_{\infty}$ follow the same action path. Hence, for all types $\theta\in I_{\infty}$,
    \begin{align*}
        0
        &\leq A^{2}(\theta|h_{n})-2m_{\infty}A(\theta|h_{n})+m_{\infty}^{2}\\
        &=\mE[A^{2}(\theta|h_{n})-2\theta A(\theta|h_{n})+\theta^{2}|I_{\infty}]
        -\mV(\theta|I_{\infty})\\
        &\leq\frac{\mE[A^{2}(\theta|h_{n})-2\theta A(\theta|h_{n})+\theta^{2}|I_{n}]}{\mP(I_{\infty}|I_{n})}
        -\mV(\theta|I_{\infty})\\
        &\leq \frac{\mathbb V(\theta|I_{n})}{\mP(I_{\infty}|I_{n})}
        -\mV(\theta|I_{\infty}), 
    \end{align*}
    where the third inequality follows because the principal can choose to assign the posterior mean forever, and therefore, in equilibrium, her present-discounted quadratic loss must be bounded above by the variance $\mV(\theta|I_{n})$. Hence, $A(\theta|h_{n})$ converges to $m_{\infty}$ as $n\to \infty$. 

    Since $I_{n}$ are strictly nested, infinitely many intervals must separate from below or above $I_{\infty}$. These separated intervals have vanishing lengths in the limit and hence are eventually absorbing, with their posterior means converging to $u$ or $v$. The agent's incentive compatibility for these cutoff types therefore implies
    \begin{align*}
        \delta\min\{\beta^{2}-(u+\beta-m_{\infty})^{2},(v+\beta-m_{\infty})^{2}-\beta^{2}\}
        \leq(1-\delta)\cdot M,
    \end{align*}
    where the left-hand side represents the difference in continuation quadratic losses for these cutoff types, and $M<\infty$ is a bound for current quadratic loss differences as constructed in the earlier paragraph. However, since $v-u\geq\beta$ and $f$ is continuous with full support, both $m_{\infty}-u$ and $v-m_{\infty}$ are uniformly bounded away from zero. Moreover, note that $m_{\infty}-u\leq 2\beta-\epsilon$ by assumption. Therefore, the left-hand side is uniformly bounded away from zero as $\delta\to 1$. This is a contradiction, and hence, $I$ is absorbing.
\end{proof}

The next lemma is a simple implication of Markov equilibria: non-absorbing intervals immediately get refined in the next period. 

\begin{lemma}\label{lem: immediate separation}
    If $P_{t}\in \mathcal{P}_{t}$ is not absorbing, then $P_{t}\notin \mathcal{P}_{t+1}$. 
\end{lemma}

\begin{proof}[Proof of Lemma \ref{lem: immediate separation}]
    Suppose, seeking a contradiction, that $P_{t}\in\mathcal{P}_{t+1}$. Consider a history $h_{t+1}$ such that $\Theta(h_{t+1})=P_{t}$. 

    Since the posterior does not change in period $t+1$, all types choose the same action $a\in A$, and the resulting history $h_{t+2}$ has the same posterior. Therefore, the Markov property implies $P_{t}\in \mathcal{P}_{t+2}$. Repeating the same argument, we conclude that $P_{t}$ is absorbing, which contradicts the assumption. 
\end{proof}

If the principal knew type $y$, she would choose action $y$ in every period, giving type $y$ the payoff $u_{A}(y,y)$. Lemma \ref{lem: payoff bound} shows that the highest type of a non-absorbing interval does strictly worse, by an amount bounded away from zero as $\delta$ tends to one. The next technical lemma is preliminary: we do not need this lemma when $f$ is uniform, in which case its implication is trivial. 

\begin{lemma}\label{lem: top loss mean}
    Consider a posterior support $[x,y]$. Take $c\in [x,y)$. Suppose that assigning $y$ to types in $[c,y]$ and $\theta$ to each type $\theta<c$ gives the principal at least her payoff from pooling $[x,y]$ at its mean. Then, $y-c>\sqrt{2}(\mE[\theta|\theta\in [c,y]]-c)$. 
\end{lemma}

\begin{proof}[Proof of Lemma \ref{lem: top loss mean}]
    Condition on $[x,y]$ and consider $X=(y-\theta)/(y-c)$. Relative to always choosing $y$, assigning the ideal action $\theta$ below $c$ gives the  principal an expected gain of $\mE[(y-\theta)^{2}\mathbf{1}_{\{\theta<c\}}]$. Likewise, pooling at the posterior mean $\mE[\theta]$ gives an expected gain of $(y-\mE[\theta])^{2}$. Hence, by assumption, 
    \begin{align*}
        \mE[X^{2}\mathbf{1}_{\{X>1\}}]
        \geq(\mE X)^{2}.
    \end{align*} 
    This implies $\mP(X>1)>0$. Write $\mS(s)=\mP(X>s)$ and $\mS(1)=e^{-q}$. 

    Since $X$ has a log-concave density, it follows from \citet{bagnoli2005log} that the survival function $\mS$ is also log-concave. Hence, $\log \mS$ is concave, and therefore, $\mS(s)\geq e^{-qs}$ on $[0,1]$ and $\mS(s)\leq e^{-qs}$ for $s\geq 1$.  

    For $q\geq1$, the inequality in the assumption implies
    \begin{align*}
        0
        &\leq (\mE X-1/q)^{2} \\
        &\leq \mE[X^{2}\mathbf{1}_{\{X>1\}}]-2\mE X/q+1/q^{2}\\
        &=\mS(1)-\frac{2}{q}\int_{0}^{1} \mS(s)ds
        +2\int_{1}^{\infty}\left\{s-\frac{1}{q}\right\}\mS(s)ds+1/q^{2} \\
        &\leq \frac{e^{-q}(q^{2}+2q+2)-1}{q^{2}},
    \end{align*}
    where the equality follows from integration by parts and the last line substitutes the bounds for $\mS$ in the two integrals. Also, 
    \begin{align*}
        \frac{y-\mE[\theta|\theta\in [c,y]]}{y-c}
        = \mE[X|X\leq1]
        = \frac{\int_{0}^{1} \mS(s)ds-e^{-q}}{1-e^{-q}}
        \geq \frac{1}{q}-\frac{1}{e^{q}-1}>1-\frac{1}{\sqrt{2}}.
    \end{align*}
    To see the last inequality, note that $e^{-q}(q^{2}+2q+2)$ and $q^{-1}-(e^{q}-1)^{-1}$ are decreasing in $q$. One can check that the former is less than one and the latter exceeds $1-1/\sqrt{2}$ when $q=11/4$, and the result thus follows from the earlier bound. Rearranging terms, we get the desired inequality. 
\end{proof}

\begin{lemma}\label{lem: payoff bound}
    There exist $g>0$ and $\bar{\delta}<1$ such that, for $\delta>\bar{\delta}$, in any monotone MPBE, if $\Theta(h_{t})=[x,y]$ is non-absorbing, then $U(y|h_{t})\leq u_{A}(y,y)-g$. 
\end{lemma}

\begin{proof}[Proof of Lemma \ref{lem: payoff bound}]
    For any type $\theta$, the gain from action $a$ rather than action $\theta$ is
    \begin{align*}
        u_{A}(a,\theta)-u_{A}(\theta,\theta)=(a-\theta)(2\beta-a+\theta). 
        \label{eq: top loss benchmark}\tag{Diff}
    \end{align*}
    Thus actions in $[\theta,\theta+2\beta]$ are weakly preferred to $\theta$, and the largest possible gain is $\beta^{2}$. Suppose, seeking a contradiction, that the lemma is false. 

    For each sufficiently small $\epsilon>0$, choose an equilibrium in which the highest type $v$ of some non-absorbing interval receives more than $u_{A}(v,v)-\epsilon$. Choose a sufficiently large $\delta$ so that $(1-\delta)M<\delta\epsilon$, where $M$ bounds differences in flow payoffs for the same type. If at a later history the posterior is strictly smaller and non-absorbing and the same strict inequality holds for its highest type, start there instead. 

    Note that, for small $\epsilon$, this procedure must stop. Otherwise, the nested posterior intervals have an intersection $I_{\infty}$ of length at least $\beta$, since intervals of length at most $\beta$ are absorbing, as seen in the proof of Lemma \ref{lem: absorbing threshold}. Write $v=\sup I_{\infty}$ and $m_{\infty}=\mE[\theta|I_{\infty}]$. As in that proof, the common actions of the types in $I_{\infty}$ converge in discounted mean square to $m_{\infty}$ along these histories. The upper endpoints converge to $v$, so their payoffs converge to $u_{A}(m_{\infty},v)$, because the payoffs from imitating any type have slopes bounded by $2A^{\texttt{max}}$. By \eqref{eq: top loss benchmark}, the difference $u_{A}(m_{\infty},v)-u_{A}(v,v)$ is bounded away from zero independently of $\epsilon$, since the mean of any interval $I$ lies at least $|I|\min f/(2\max f)$ from either endpoint. Thus the bound cannot fail throughout the sequence. 

    Write $[x,y]$ for the posterior where we stop. We first show that a positive interval of types remains pooled with $y$ forever. Consider any refinement of the interval containing $y$. Before it is refined it has length greater than $\beta$. Fix $0<r<\beta/2$. If every new interval had length less than $r$, all would be absorbing. Take two interior types $\theta$ and $\theta+\beta$. From the next period on, the action of type $\theta$ would be at least $\beta-r$ from her ideal, whereas imitating type $\theta+\beta$ would bring her within $r$ of it. Since $r<\beta-r$, she would prefer to imitate for sufficiently large $\delta$. Therefore, at least one of the new intervals must have length at least $r$. 

    Take the highest of the new intervals of length at least $r$ and let $v$ be its upper endpoint. From the next period on, this interval gives type $v$ at most $u_{A}(v,v)-\epsilon$. If it is non-absorbing, this follows from our choice of history; if it is absorbing, its mean is uniformly below $v$, so the bound holds for small $\epsilon$. Now, if $v<y$, a type just above $v$ belongs to a shorter, absorbing interval with mean in $[v,v+2\beta]$. Hence, by imitating her, type $v$ could obtain at least $u_{A}(v,v)$ from the next period on. Since $\delta\epsilon>(1-\delta)M$, the current action cannot offset this gain. Thus $v=y$. At every refinement the new top interval has length at least $r$, as does their intersection, $[c,y]$. 

    Let $m=\mE[\theta|\theta\in [c,y]]$. To locate $m$, consider a refinement at history $h_{s}$ and let $[z,y]$ be its new top interval. In each interval below it the upper endpoint $v$ receives at most $u_{A}(v,v)$ from the next period on: its mean is at most $v$ if it is absorbing, and our choice of history gives the bound otherwise. Including the current action can add at most $(1-\delta)\beta^{2}$ to this benchmark. These upper endpoints either include $z$ or approach it from below. Hence, 
    \begin{align*}
        U(z|h_{s})\leq u_{A}(z,z)+(1-\delta)\beta^{2},
        \label{eq: top loss cutoff payoff}\tag{B}
    \end{align*}
    by continuity and cutoff indifference. 

    Here, we show $m-c\geq 2\beta$ in the limit. At any cutoff $z$, the continuation below gives type $z$ at most $u_{A}(z,z)$, by the same logic as in the above paragraph. Therefore, by cutoff indifference, the continuation above $z$ can exceed $u_{A}(z,z)$ by at most $(1-\delta)M/\delta$, since any larger difference would outweigh the current action. At the last refinement the upper continuation gives type $c$ the payoff $u_{A}(m,c)$. If refinements continue forever, the same payoff is obtained in the limit as $z$ approaches $c$, by the mean-square convergence argument above. Hence, in either case, we have
    \begin{align*} 
        (m-c)(2\beta-(m-c))
        = u_{A}(m,c)-u_{A}(c,c)
        \leq \frac{1-\delta}{\delta}M.
    \end{align*} 
    Since $[c,y]$ has length at least $r$, its mean stays a positive distance above $c$. Dividing by $m-c$ gives $m-c\geq 2\beta$ in the limit.

    We next show that $m-y$ is bounded away from zero. Recall that, at the chosen history, we have $U(y|h_{t})>u_{A}(y,y)-\epsilon$. Since 
    \begin{align*}
        u_{A}(a,y)-u_{A}(y,y)
        =2\beta(a-y)-(a-y)^{2}
        \leq 2\beta(a-y),
    \end{align*}
    taking discounted averages gives $A(y|h_{t})>y-\epsilon/(2\beta)$. All types in $[c,y]$ follow this same action path. 
    
    Here, note that replacing the above path by its discounted mean weakly benefits the principal, since it removes variation in actions. Moreover, if the mean is above $y$, lowering it to $y$ also benefits her for every type in $[c,y]$. If it is below $y$, it differs from $y$ by at most $\epsilon/(2\beta)$, so the payoff cost of moving it to $y$ vanishes with $\epsilon$. Thus, in the limit, a hypothetical allocation, without imposing incentive compatibility, that assigns action $y$ to all types in $[c,y]$ and action $\theta$ to each type $\theta<c$ gives the principal at least her equilibrium payoff, which is itself at least her payoff from pooling $[x,y]$ at its mean. Hence, Lemma \ref{lem: top loss mean} implies $y-c>\sqrt{2}(m-c)$ in every subsequential limit. Since $m-c\geq 2\beta$ in the limit, this gives $y-c>2\sqrt{2}\beta$ and $y-m>2(\sqrt{2}-1)\beta$. 

    Since both inequalities are strict in every subsequential limit, they hold for all sufficiently small $\epsilon$. By \eqref{eq: top loss benchmark}, the latter implies $u_{A}(m,y)<u_{A}(y,y)-2\beta^{2}$. It remains to show that the loss of type $y$ relative to $u_{A}(y,y)$ is also bounded away from zero over the entire equilibrium path.

    Fix $0<\eta<\beta$. Consider a stretch of periods that begins and ends with a refinement of the interval containing $y$. Let $l$ be its lower endpoint before the first refinement and $z$ its lower endpoint after the last, with $z-l\leq\eta$. Note that type $z$ is in the same interval as $y$ until the last refinement, at which $z$ is the cutoff type. Assume $\delta$ is sufficiently large so that 
    \begin{align*}
        (1-\delta)(a-\theta-\beta)^{2}\leq\eta^{2}
    \end{align*}
    for all $a\in A$ and $\theta\in [0,1]$. Note that this is feasible because $A$ is compact. 

    First, we derive a lower bound on the payoff gain of type $z$ during this stretch. Suppose the stretch lasts $k$ periods. If $a_{i}$ is the action of type $y$ in the $i$th period of the stretch, let 
    \begin{align*}
        G(\theta)
        =(1-\delta)\sum_{i=1}^{k}\delta^{i-1}\mE[u_{A}(a_{i},\theta)-u_{A}(\theta,\theta)]
    \end{align*}
    be the payoff of type $\theta$ from taking the same actions as $y$ during this stretch, minus her payoff from always taking action $\theta$ during it. 
    
    Now, at the first refinement, all intervals that separate from below lie in $[l,z]$. They are shorter than $\beta$ and hence absorbing. If type $z$ chooses any one of these intervals, she receives its mean from the next period on. Every such mean lies between $l$ and $z$, so she weakly prefers it to action $l$. Even allowing for the first period, this gives her at least $u_{A}(l,z)-\eta^{2}$. At the last refinement, which we denote by $h_{s}$, type $z$ is indifferent at the cutoff. Thus, \eqref{eq: top loss cutoff payoff} implies 
    \begin{align*}
        \delta (U(z|h_{s+1})-u_{A}(z,z)) 
        &= U(z|h_{s})-(1-\delta)\mE[u_{A}(a,z)]-\delta u_{A}(z,z) \\
        &\leq (1-\delta)(\beta^{2}-\mE[u_{A}(a,z)]+u_{A}(z,z)) \\
        &= (1-\delta)\mE[(a-z-\beta)^{2}] \\
        &\leq \eta^{2},
    \end{align*}
    where $a$ denotes a lottery assigned to $y$. Since $\delta^{k}\leq\delta$, her continuation gain after the stretch contributes at most $\eta^{2}$ to her present-discounted payoff. Hence, 
    \begin{align*}
        G(z)
        &= U(z|h_{s-k+1})-u_{A}(z,z)
        -\delta^{k}(U(z|h_{s+1})-u_{A}(z,z)) \\
        &\geq u_{A}(l,z)-\eta^{2}-u_{A}(z,z)-\delta^{k-1}\eta^{2} \\
        &\geq -2\beta(z-l)-(z-l)^{2}-2\eta^{2},
        \label{eq: top loss imitation}\tag{LB}
    \end{align*}
    which gives a lower bound. 

    Second, we derive an upper bound on $G(y)$. Let $p(z)=\beta/(\beta+c-z)$. We show 
    \begin{align*}
        G(y)+p(z)^{2}G(z)
        \leq -2\beta^{2}p(z)(1-\delta^{k}).
        \label{eq: top loss quadratic}\tag{Sum UB}
    \end{align*}
    To see this, write $p=p(z)$ for brevity. Then, by completing the square, we get 
    \begin{align*}
        (a-y-\beta)^{2}+p^{2}(a-z-\beta)^{2}
        \geq \frac{(y-z)^{2}}{1+p^{-2}} 
        \geq \beta^{2}(1+p)^{2},
    \end{align*}
    for any $a\in A$, where the second inequality follows from
    \begin{align*}
        \beta^{2}(1+p)^{2}(1+p^{-2})
        &\leq (2\beta)^{2}+(2\beta+c-z)^{2} \\
        &\leq (2\sqrt{2}\beta+c-z)^{2} \\
        &\leq (y-z)^{2}.
    \end{align*}
    Hence, by using \eqref{eq: top loss benchmark}, we have
    \begin{align*}
        u_{A}(a,y)-u_{A}(y,y)+p^{2}(u_{A}(a,z)-u_{A}(z,z)) 
        &\leq \beta^{2}(1+p^{2})-\beta^{2}(1+p)^{2} \\
        &= -2\beta^{2}p.
    \end{align*}
    Therefore, taking expectations and summing over $k$ periods with discount weights implies \eqref{eq: top loss quadratic}. Combining \eqref{eq: top loss imitation} and \eqref{eq: top loss quadratic}, we obtain
    \begin{align*}
        G(y)
        &\leq -2\beta^{2}p(z)(1-\delta^{k})-p(z)^{2}G(z) \\
        &\leq -2\beta^{2}p(z)(1-\delta^{k})
        +p(z)^{2}(2\beta(z-l)+(z-l)^{2}+2\eta^{2}) \\
        &\leq -2\beta^{2}p(l)+2\delta^{k}\beta^{2}p(z)+3(z-l)^{2}+2\eta^{2},
        \label{eq: top loss discount}\tag{UB}
    \end{align*}
    where the last inequality follows from $p(l)\leq p(z)\leq 1$ and 
    \begin{align*}
        \beta(p(z)-p(l)) 
        &= p(z)p(l)(z-l), \\
        2\beta p(z)^{2}(z-l)
        &=2\beta^{2}(p(z)-p(l))+2p(z)^{2}p(l)(z-l)^{2}.
    \end{align*}
    The second equation follows from applying the first equation twice. 

    To sum this bound, partition $[x,c]$ into subintervals of length $\eta$, allowing the last one to be shorter. Mark each period in which the lower endpoint moves from one subinterval to another. Since the lower endpoint is weakly increasing and $c-x\leq 1$, there are at most $1+1/\eta$ marked periods. Within each maximal stretch of unmarked periods, the lower endpoint increases by at most $\eta$, so we can apply \eqref{eq: top loss discount} from the first to the last refinement in each such stretch. If the interval containing $y$ is not refined in a given period and is therefore not marked, Lemma \ref{lem: immediate separation} implies that it is absorbing, and the action is $m$ thereafter. As shown above, $u_{A}(m,y)-u_{A}(y,y)\leq -2\beta^{2}$. Since $p(c)=1$, the continuation loss offsets the final term in \eqref{eq: top loss discount} when we sum across stretches, as $2\beta^{2}p(c)+u_{A}(m,y)-u_{A}(y,y)\leq 0$. 

    It remains to consider the marked periods. In each such period, \eqref{eq: top loss benchmark} implies $G(y)\leq(1-\delta)\beta^{2}$. Since $p(l)\leq p(z)\leq 1$, the first two terms on the right-hand side of \eqref{eq: top loss discount} sum to at least $-2\beta^{2}(1-\delta)$. Hence, $G(y)$ exceeds their sum by at most $3\beta^{2}(1-\delta)$, which is below $\eta^{2}$ for sufficiently large $\delta$. We first sum over finitely many refinement periods, discounting each stretch back to the initial history. Since the final cutoff of each stretch is the initial cutoff of the next, all intermediate cutoff terms cancel. If refinements continue indefinitely, the discounted final term vanishes as the number of periods tends to infinity. For each unmarked stretch, $z-l\leq\eta$, so the last two terms in \eqref{eq: top loss discount} sum to at most $5\eta^{2}$. Since there are at most $2+1/\eta$ unmarked stretches and $1+1/\eta$ marked periods, their sum can be made arbitrarily small by choosing $\eta$ sufficiently small and then $\delta$ sufficiently close to one. Since $p(x)\geq\beta/(\beta+1)$, for all sufficiently large $\delta$,
    \begin{align*}
        U(y|h_{t})-u_{A}(y,y)
        \leq -\frac{\beta^{3}}{\beta+1}. 
    \end{align*}
    For $\epsilon<\beta^{3}/(\beta+1)$, this contradicts our choice of $h_{t}$.
\end{proof}

Intuitively, the next lemma proves the converse of Lemma \ref{lem: absorbing threshold}. That is, for sufficiently large $\delta$, the intervals that violate the condition in Lemma \ref{lem: absorbing threshold} are non-absorbing. This step is where we use the restriction on off-path beliefs. 

\begin{lemma}\label{lem: absorbing upper bound}
    For sufficiently large $\delta$, in any monotone MPBE, every absorbing interval $I=[x,y]$ satisfies $\mE[\theta|I]-x\leq 2\beta$. 
\end{lemma}

\begin{proof}[Proof of Lemma \ref{lem: absorbing upper bound}]
    Let $I=[x,y]$ be an absorbing interval and let $m=\mE[\theta|\theta\in I]$. Suppose, seeking a contradiction, that $m-x>2\beta$. Since $I$ is absorbing, every agent type in $I$ takes a common action $m$ for every subsequent history. 

    Now, consider a deviation by the principal to the delegation set $\{m-\epsilon,m\}$ for sufficiently small $\epsilon>0$. If all agent types take a common action, then the other action induces a belief degenerate at $x$. However, $m-x>2\beta$ implies that $x$ is closer to $x+\beta$ than $m$. Therefore, for small $\epsilon$, type $x$ has a profitable deviation. Hence, both actions must be chosen by some agent type. 

    By monotonicity, there is a cutoff type $c$ such that types $\theta\leq c$ choose $m-\epsilon$ and the other types choose $m$. Here, we show that $c<\max\{m,y-\beta\}<y$. Note that the above argument also implies $x<c$ by continuity. 
    
    Suppose not. Then, we have $y-c\leq \beta$. This implies $\mE[\theta|\theta\in [c,y]]-c<\beta$, and therefore, Lemma \ref{lem: absorbing threshold} implies that the posterior interval induced by the higher action $m$ is absorbing. Since $\mE[\theta|\theta\in [c,y]]\in [c,c+\beta]$, type $c$ obtains a payoff of at least $u_{A}(c,c)$ from the next period. However, the lower action gives type $c$ at most $u_{A}(c,c)$. In fact, if the lower interval is non-absorbing, then Lemma \ref{lem: payoff bound} proves this claim, and if it is absorbing, then $\mE[\theta|\theta\in [x,c]]<c$ again implies the claim. Moreover, since $c\geq m$, type $c$ strictly prefers $m$ to $m-\epsilon$ in the current period. Thus, the cutoff type $c$ is not indifferent between the two action paths, contradicting incentive compatibility. 

    Finally, with a slight abuse of notation, let $m(c)=\mE[\theta|\theta\in[x,c]]$. It follows by definition that $m(c)\leq m(\max\{m,y-\beta\})<m$. Therefore, the principal's flow payoff increases by $\mF(c|h_{t})(2(m-m(c))\epsilon-\epsilon^{2})$, which is strictly positive for small $\epsilon>0$. Since the principal can secure her original continuation payoff by posting $\{m\}$ at every subsequent history, this deviation is strictly profitable, contradicting the sequential optimality of the principal. 
\end{proof}

The following lemma then proves Theorem \ref{thm: equilibrium partition}. 

\begin{lemma}\label{lem: non-absorbing uniqueness}
    For all sufficiently large $\delta$, in any monotone MPBE, the partition $\mathcal{P}_{t}(h_{t})$ at each on-path history $h_{t}$ contains at most one non-absorbing interval. If there is one, it is the top interval.
\end{lemma}

\begin{proof}[Proof of Lemma \ref{lem: non-absorbing uniqueness}]
    Suppose, seeking a contradiction, that a non-absorbing interval is not at the top of the partition. Let $c$ be its upper endpoint. Assume first that there is an interval $I$ immediately above $c$. 

    By Lemma \ref{lem: payoff bound}, the lower interval gives type $c$ a continuation payoff of at most $u_{A}(c,c)-g$. If $I$ is absorbing, then Lemma \ref{lem: absorbing upper bound} implies that $\mE[\theta|I]\in [c,c+2\beta]$. Therefore, type $c$ choosing $I$ receives at least $u_{A}(c,c)$ from the next period on. Since flow payoffs are bounded, type $c$ would therefore strictly prefer the upper interval $I$ when $\delta$ is large enough. This contradicts cutoff indifference. 

    Thus, $I$ must be non-absorbing. Then, by Lemma \ref{lem: immediate separation}, it is refined in the next period. If the refinement contains no bottom interval, the argument in the final paragraph applies with a one-period delay. Therefore, assume that there is a bottom interval $J=[c,d]$ in the partition. 
    
    Then, by the same comparison, in order for cutoff indifference to hold, the bottom interval of that refinement $J$ must also be non-absorbing. Since intervals of length at most $\beta$ are absorbing, $d>c+\beta$. But $J$ itself has types above it in this refinement. So one period later there is again a non-absorbing interval that is not at the top, but its upper endpoint is now more than $\beta$ higher. Repeating the argument would eventually give an upper endpoint above $1$, a contradiction.

    Finally, suppose that there is no interval immediately above $c$. This implies that there are arbitrarily small intervals immediately to the right of $c$. By Lemma \ref{lem: absorbing threshold}, these intervals are absorbing, and their means converge to $c$. Again, by Lemma \ref{lem: payoff bound}, this contradicts incentive compatibility for sufficiently large $\delta$. 
\end{proof}

Finally, we note that a monotone MPBE exists, so that the statement is not vacuously true. 

\begin{lemma}\label{lem: PBE existence}
    For every sufficiently large $\delta$, there exists a monotone MPBE. 
\end{lemma}

\begin{proof}[Proof of Lemma \ref{lem: PBE existence}] 
    For $\mE[\theta]>2\beta$, in the proof of Lemma \ref{lem: limit problem lower continuous}, without recourse to Theorem \ref{thm: equilibrium partition}, we directly construct a monotone MPBE for sufficiently large $\delta$, which proves the statement. 

    For $\mE[\theta]\leq 2\beta$, consider a strategy profile in which the principal offers $\{0,\mE[\theta]\}$ whenever the belief is the prior, and all agent types choose $\mE[\theta]$. For any off-path delegation set, let all types choose a common action that maximizes the flow payoff of type $0$. On the path of play,  $\mE[\theta]\leq 2\beta$ implies that it is optimal for every agent type to choose $\mE[\theta]$. Off the path of play, the continuation payoff of type $\theta$ is given by $2\mE[\theta](\theta+\beta)-\mE[\theta]^{2}\geq 2\mE[\theta]\theta$. Since choosing an off-path action implies that her continuation payoff is $0$, for sufficiently large $\delta$, every agent type has no incentive to deviate. By construction, the sequential optimality of the principal is trivial, and therefore, this is a monotone MPBE. 
\end{proof}

\begin{proof}[Proof of Theorem \ref{thm: equilibrium partition}]
    This is a corollary of Lemmas \ref{lem: non-absorbing uniqueness} and \ref{lem: PBE existence}.
\end{proof}

\begin{proof}[Proof of Corollary \ref{cor: limit partition}]
    Consider any sequence of monotone MPBEs. Let $\mathcal{P}_{\delta}$ be the limit information partition for each $\delta$ and let $c_{\delta}$ be the lower endpoint of the highest interval. Lemma \ref{lem: absorbing limit} below shows that every interval below the highest interval has length at most $K(1-\delta)$ for some constant $K>0$. If $\mE[\theta]>2\beta$, then the proof of Lemma \ref{lem: limit problem upper continuous} below implies $c_{\delta}\to c$. Hence, the definition of the metric implies $\mathcal{P}_{\delta}$ converges to the partition in the statement. If $\mE[\theta]\leq 2\beta$, then for any $\epsilon\in (0,1)$, log-concavity of $f$ implies that the mean residual life is strictly decreasing, hence $m(\epsilon)-\epsilon<2\beta$. Therefore, by Lemma \ref{lem: absorbing threshold}, for sufficiently large $\delta$, every highest interval with lower endpoint above $\epsilon$ is absorbing. Lemma \ref{lem: absorbing total limit} below shows that the total length of all intervals other than the top is also $K(1-\delta)$ for some $K>0$, and hence, $c_{\delta}\leq \epsilon+K(1-\delta)$. Since this holds for any $\epsilon$, we have $c_{\delta}\to c=0$. This completes the proof. 
\end{proof}

\section{Proof of Theorem \ref{thm: equilibrium delegation}}

The proof of Theorem \ref{thm: equilibrium delegation} formulates a continuous-time approximation of Coasian delegation and proves that the optimal action path in the limiting problem is strictly bounded above by the cap in static delegation. 

The following lemmas give two observations. First, absorbing intervals that are skimmed from below at each history must uniformly vanish as $\delta\to 1$. Second, we can further show that the total length of all such intervals is also arbitrarily small. 

\begin{lemma}\label{lem: absorbing limit}
    There exists a constant $K>0$ such that, for all sufficiently large $\delta$, in any monotone MPBE, every absorbing interval other than the top interval has length at most $K(1-\delta)$.
\end{lemma}

\begin{proof}[Proof of Lemma \ref{lem: absorbing limit}]
    Fix an absorbing interval $I$ and consider the history at which $I$ first separates from the types above it. Let $J$ be the adjacent interval above $I$.\footnote{As seen in the proof of Lemma \ref{lem: non-absorbing uniqueness}, if the adjacent interval does not exist, we can instead consider a sequence of absorbing intervals approaching the upper cutoff of $I$. The same comment applies to the case where the refinement of $J$ in the next period has no bottom interval.} Define $m_{I}=\mE[\theta|\theta\in I]$. 
    Then, by the definition of absorbing intervals and the sequential optimality of the principal, the action in $I$ is $m_{I}$ for all future periods. Let $c$ be the cutoff type between $I$ and $J$. 

    There are two cases to consider. First, if $J$ is absorbing, then its continuation action is $m_{J}=\mE[\theta|\theta\in J]$. By Lemma \ref{lem: absorbing upper bound}, we have
    \begin{align*}
        c\leq m_{J}\leq c+2\beta.
    \end{align*}
    Second, if $J$ is non-absorbing, Lemmas \ref{lem: immediate separation} and \ref{lem: non-absorbing uniqueness} together imply that it separates an absorbing interval at its bottom in the next period. Let $m_{J}$ denote the posterior mean of this bottom interval. Again, Lemma \ref{lem: absorbing upper bound} implies $c\leq m_{J}\leq c+2\beta$. 

    In either case, the two action paths adjacent to $c$ give the agent $m_{I}$ and $m_{J}$, respectively, after at most two periods. Incentive compatibility requires that the cutoff type $c$ be indifferent between these paths, so we obtain
    \begin{align*}
        \delta^{2}(c+\beta-m_{I})^{2}
        -\delta^{2}(c+\beta-m_{J})^{2}
        \leq(1-\delta^{2})\left\{\max_{a\in A}\max_{\theta\in \Theta}\ (a-\theta-\beta)^{2}\right\},
    \end{align*}
    where the inequality follows because, otherwise, the difference in losses over the first two periods would be strictly smaller than the difference over the remaining periods. 

    Since $m_{I}\leq c\leq m_{J}\leq c+2\beta$, we have
    \begin{align*}
        &(c+\beta-m_{I})^{2}-(c+\beta-m_{J})^{2}\\
        &=2\beta(c-m_{I})+(c-m_{I})^{2}+(m_{J}-c)(2\beta-m_{J}+c)\\
        &\geq2\beta(c-m_{I}).
    \end{align*}
    Therefore, by the definition of $m_{I}$, we obtain
    \begin{align*}
        c-\mE[\theta|\theta\in I]
        \leq \frac{1-\delta^{2}}{2\beta\delta^{2}}\cdot \left\{\max_{a\in A}\max_{\theta\in \Theta}\ (a-\theta-\beta)^{2}\right\}.
    \end{align*}
    Now, let $l$ denote the lower endpoint of $I$. Since $f$ is continuous and strictly positive on $\Theta$, we have
    \begin{align*}
        c-m_{I}
        &=\frac{\int_{l}^{c}(c-\theta)f(\theta)d\theta}{\int_{l}^{c}f(\theta)d\theta}
        \geq \frac{\min_{\theta} f(\theta)}{2\max_{\theta} f(\theta)}(c-l).
    \end{align*}
    Combining the two inequalities and noting that $(1+\delta)/\delta^{2}$ is bounded for sufficiently large $\delta$, we obtain $|I|\leq K(1-\delta)$ for some uniform constant $K>0$.
\end{proof}

\begin{lemma}\label{lem: absorbing total limit}
    There exists a constant $K>0$ such that, for all sufficiently large $\delta$, in any monotone MPBE and at every on-path history $h_{t}$, the length of the union of the intervals in $\mathcal{P}_{t}(h_{t})$ other than the top interval is at most $K(1-\delta)$. 
\end{lemma}

\begin{proof}[Proof of Lemma \ref{lem: absorbing total limit}]
    Fix an on-path history $h_{t}$ with posterior support $[x,y]$. By Theorem \ref{thm: equilibrium partition}, all intervals in $\mathcal{P}_{t}(h_{t})$ other than the top interval are absorbing, and their union is given by $[x,x+L]$ for some $L\geq 0$, up to endpoints. By Lemma \ref{lem: absorbing limit}, for every such interval $I$ and every $\theta\in I$, we have $|\theta-m_{I}|\leq |I|\leq K(1-\delta)$.

    Suppose that $L>0$. Consider two types $\theta$ and $\theta+d$ in $(x,x+L)$ with $0<d\leq\beta/2$. Let $m_{L}\leq m_{H}$ denote the means of their respective absorbing intervals. The incentive compatibility of type $\theta$ implies
    \begin{align*}
        \delta (m_{H}-m_{L})(2(\theta+\beta)-m_{L}-m_{H})
        \leq (1-\delta) \left\{\max_{a\in A}\max_{\theta\in \Theta}\ (a-\theta-\beta)^{2}\right\}.
    \end{align*}
    Note that $m_{H}-m_{L}\geq d-2K(1-\delta)$ and the bracket is at least $2\beta-d-2K(1-\delta)\geq \beta$ for a small $1-\delta$. Therefore, $d\leq (1-\delta)(2K+M/(\delta\beta))$, where $M$ is the maximum quadratic loss on the right-hand side. Letting $d$ approach $\min\{L,\beta/2\}$ from below, we obtain
    \begin{align*}
        \min\{L,\beta/2\}
        \leq (1-\delta)\left\{2K+\frac{M}{\delta\beta}\right\}.
    \end{align*}
    Since the right-hand side is strictly below $\beta/2$ for sufficiently large $\delta$, we conclude that $L=O(1-\delta)$.
\end{proof}

Here, we formally define a \emph{limit problem}, in which time is continuous and indexed by $s\geq 0$. In this problem, the principal chooses two functions, $x(s)\in [0,c]\subset \Theta$ and $a(s)\in \Delta(A)$. Here, $x(s)$ satisfies $x(0)=0$, and is absolutely continuous and weakly increasing, representing a cutoff such that types below $x(s)$ are skimmed by date $s$, and $a(s)$ represents an action assigned to the remaining types $\theta\geq x(s)$ at date $s$. For the analysis of the limit problem, assume $\mE[\theta]>2\beta$. Note that $c\in (0,1)$. 

Let $\mS(x)=1-\mF(x)$ and $m(x)=\mE[\theta|\theta\geq x]$ be the mass and the conditional mean of types above $x$. Let
\begin{align*}
    C(x)=\int_{x}^{1}(\theta-m(x))^{2}d\mF(\theta).
\end{align*}
In the continuous-time analogue of Coasian delegation, the principal attains flow payoffs $0$ from all skimmed types and flow payoffs $-(a(s)-\theta)^{2}$ from the remaining types $\theta\geq x(s)$. The principal's objective function can then be expressed as
\begin{align*}
    \min_{x,a} \left\{\int_{0}^{\infty}e^{-s} (C(x(s))+\mS(x(s))\mE[(a(s)-m(x(s)))^{2}])ds\right\}, \tag{Lim OBJ}\label{eq: limit OBJ} 
\end{align*}
subject to the incentive compatibility constraint, 
\begin{align*}
    2\beta \frac{dx(s)}{ds} = \mE[(a(s)-x(s)-\beta)^{2}]-\beta^{2}.  \tag{Lim IC}\label{eq: limit IC}
\end{align*}
This condition will follow from the local incentive compatibility of the cutoff type, who must have no incentive to misreport her type and exit either earlier or later. For the rest of this proof, we call this optimization the \emph{limit problem}. 

The lemma below shows that Theorem \ref{thm: equilibrium delegation} holds in the unique solution to this limit problem. 

\begin{lemma}\label{lem: limit problem sol}
    The limit problem has a unique optimal path, up to dates of measure zero. The action is deterministic and $a(s)\leq b_{0}<b$, where $D^{*}=[0,b]$.  
\end{lemma}

\begin{proof}[Proof of Lemma \ref{lem: limit problem sol}]
    We first check that optimal $a(s)$ is deterministic. Note that for a fixed cutoff path $x(s)$, \eqref{eq: limit OBJ} depends only on the second term of the integrand $\mE[(a-m(x))^{2}]$, which can also be written as 
    \begin{align*}
        \mE[(a-x-\beta)^{2}]+\mE[(m(x)-x-\beta)^{2}]-2(m(x)-x-\beta)\mE[a-x-\beta]. 
    \end{align*}
    By \eqref{eq: limit IC}, the first term does not depend on $a(s)$. Since log-concavity implies $m(x)-x\geq 2\beta\geq \beta$ for all $x<c$, optimal $a(s)$ must maximize $\mE[a(s)-x(s)-\beta]$ at each date $s$. Solving \eqref{eq: limit IC}, we therefore obtain
    \begin{align*}
        a(s)=x(s)+\beta+\sqrt{\beta^{2}+2\beta\frac{dx(s)}{ds}},
    \end{align*}
    if $a(s)\in A$, which we check later. Hence, we will assume deterministic actions.

    The limit problem is an optimal control problem with state $x$ and control $a$. In the following, we use the Hamiltonian to construct a candidate path $(x,a)$, show that $a(s)<b$ for every $s$, and then verify that this path is the unique optimal solution up to a measure zero set of dates. 
    
    Define the Hamiltonian 
    \begin{align*}
        H(x,a,p)=\int_{x}^{1}(a-\theta)^{2}d\mF(\theta)+p\cdot ((a-x-\beta)^{2}-\beta^{2}),
    \end{align*}
    where we use $2\beta p(s)$ as a costate variable. The first-order conditions imply
    \begin{align*}
        H_{a}(x,a,p)&=2\mS(x)(a-m(x))+2p(a-x-\beta)=0, \\
        H_{x}(x,a,p)&=-f(x)(a-x)^{2}-2p(a-x-\beta)=2\beta p-2\beta \dot{p},
    \end{align*}
    where $H_{a}$ and $H_{x}$ represent partial derivatives. Differentiating $\mS(x)(a-m(x))$ with respect to time, we get $\mS(x)\dot{a}-f(x)(a-x)\dot{x}$. The above first-order conditions therefore imply
    \begin{align*}
        (\mS(x)+p)\dot{a} 
        &= (f(x)(a-x)+p)\dot{x}-(a-x-\beta)\dot{p} \\
        &= p\left(\dot{x}-\frac{(a-x)(a-x-\beta)}{\beta}\right)+f(x)(a-x)\left(\dot{x}-\frac{(a-x)(a-x-\beta)}{2\beta} \right) \\
        &= -\frac{(a-x)^{2}}{2\beta}(p+\beta f(x)), 
    \end{align*}
    where the first equality follows from differentiating $H_{a}(x,a,p)=0$, the second line uses $H_{x}(x,a,p)=2\beta p-2\beta \dot{p}$, and the last equation uses \eqref{eq: limit IC}. Dividing both sides by $\mS(x)+p$, we obtain
    \begin{align*}
        \dot{a} 
        &= -\frac{1}{\mS(x)+p}\frac{(a-x)^{2}}{2\beta}(p+\beta f(x)) \\
        &= -\frac{1}{\mS(x)+p}\frac{(a-x)^{2}}{2\beta}\left[\frac{m(x)-a}{a-x-\beta}\mS(x)+\beta f(x)\right] \\
        &= \frac{(a-x)^{2}}{2\beta(m(x)-x-\beta)}\left[a-m(x)-\frac{\beta f(x)}{\mS(x)}(a-x-\beta)\right], \tag{OPT}\label{eq: OPT Hamiltonian}
    \end{align*}
    where we use $H_{a}(x,a,p)=0$ to remove dependence on the costate $p$. 

    Here, to construct a candidate path, consider integrating \eqref{eq: limit IC} and \eqref{eq: OPT Hamiltonian} backward in time from a terminal condition $(x,a)=(c,m(c))$. Since $m(c)-c-\beta=\beta>0$ and $\mS(c)>0$, the right-hand sides of \eqref{eq: limit IC} and \eqref{eq: OPT Hamiltonian} are continuously differentiable near $(c,m(c))$. Thus, there is a unique local solution through this point. To see that the path reaches $x=0$ and satisfies $\dot{x}\geq 0$, note that $a=m(x)$ implies $\dot{x}\geq 0$ and $\dot{a}<0$. Moreover, whenever $a=m(x)$ and $x\leq c$, we have 
    \begin{align*}
        \frac{d(a-m(x))}{ds}=\dot{a}-\frac{dm(x)}{dx}\dot{x}<0.
    \end{align*}
    Hence, since $a=m(x)$ at the terminal point, $a>m(x)>x+2\beta$ and $\dot{x}>0$. 

    Now, we show that the constructed path satisfies $a(s)\leq b_{0}<b$ for some $b_{0}$. Consider any date such that $a(s)=b$, if any. Note that $b=m(c^{*})$ for $m(c^{*})=c^{*}+\beta$. By \eqref{eq: OPT Hamiltonian}, the sign of $\dot{a}$ is positive:
    \begin{align*}
        b-m(x)-\frac{\beta f(x)}{\mS(x)}(b-x-\beta) 
        &= \int_{x}^{c^{*}}\frac{dm(y)}{dy}dy-\frac{\beta f(x)}{\mS(x)}(b-x-\beta) \\
        &= \int_{x}^{c^{*}}\frac{f(y)}{\mS(y)}(m(y)-y)dy-\frac{\beta f(x)}{\mS(x)}(b-x-\beta) \\
        &> \int_{x}^{c^{*}}\frac{\beta f(y)}{\mS(y)}dy-\frac{\beta f(x)}{\mS(x)}(b-x-\beta) \\
        &\geq \frac{\beta f(x)}{\mS(x)}(c^{*}-x)-\frac{\beta f(x)}{\mS(x)}(b-x-\beta) 
        = 0,
    \end{align*}
    where the second equality follows from $d(\mS(y)m(y))/dy=-yf(y)$, the first inequality follows from $m(y)-y\geq m(c^{*})-c^{*}=\beta$, and the second inequality follows because log-concavity implies an increasing hazard rate; see \citet{bagnoli2005log}. If the path reaches $b$, then, since the terminal action is $m(c)<b$, we have $\dot{a}(s)\leq 0$ for some date $s$ at which $a(s)=b$. Hence, the above computation implies that the solution stays in the compact region $0\leq x\leq c$ and $m(x)\leq a\leq b$, where the differential equation admits a unique continuation. Note that for each $y<c$, \eqref{eq: limit IC} and $a\geq m(x)>x+2\beta$ imply that $\dot{x}$ is bounded away from zero on $[0,y]$. Hence the solution reaches $x=0$ in finite backward time. Since $a$ is continuous and constant after reaching $(x,a)=(c,m(c))$ in finite time, we get $b_{0}=\max_{s\geq 0}a(s)<b$. Note also that every candidate action lies in $[0,b]\subset A$.

    It remains to show that the constructed path is uniquely optimal. Let $B(x(s))=a(s)$ be the action when the cutoff is $x(s)$. Likewise, set $p(x(s))=p(s)$, and let $W(x)=H(x,B(x),p(x))$. Note that 
    \begin{align*}
        \frac{dW(x(s))}{ds}
        &= H_{x}\dot{x}+H_{a}\dot{a}+H_{p}\dot{p} \\
        &= 2\beta (p-\dot{p})\dot{x}+2\beta \dot{x}\dot{p} 
        = 2\beta p \dot{x}.
    \end{align*}
    Since $\dot{x}>0$ before reaching $(c,m(c))$, we therefore have $dW(x)/dx=2\beta p(x)$. Note that $W$ is continuous and $W(c)=C(c)$. In particular, $W$ is bounded on $[0,c]$, and therefore, we have the transversality condition $e^{-t}W(x(t))\to 0$ as $t\to \infty$. Moreover, using $H_{a}(x,B(x),p(x))=0$, we get
    \begin{align*}
        H_{aa}
        &=2(\mS(x)+p) 
        =2\mS(x)\frac{m(x)-x-\beta}{B(x)-x-\beta} > 0,
    \end{align*}
    because $m(x)-x\geq 2\beta$ for $x\leq c$. Hence, $B(x)$ uniquely minimizes $H(x,a,p(x))$. For later use, note $B(x)>m(x)>x+2\beta$ for $x<c$. Thus, the first-order condition implies
    \begin{align*}
        p(x)=\mS(x)\frac{m(x)-B(x)}{B(x)-x-\beta}<0.
    \end{align*}
    It then follows that
    \begin{align*}
        W(x)
        &=H(x,B(x),p(x)) \\
        &\leq H(x,m(x),p(x)) \\
        &=C(x)+p(x)(m(x)-x)(m(x)-x-2\beta)
        <C(x).
    \end{align*}
    
    Now, for any feasible path $(x,a)$, we get 
    \begin{align*}
        \int_{x}^{1}\mE[(a(s)-\theta)^{2}]d\mF(\theta)+\frac{dW(x)}{dx}\dot{x}=\mE[H(x,a(s),p(x))]\geq W(x),
    \end{align*}
    with equality if and only if $a(s)=B(x(s))$ almost surely. We then have
    \begin{align*}
        e^{-s}\int_{x}^{1}\mE[(a(s)-\theta)^{2}]d\mF(\theta)\geq -\frac{d(e^{-s}W(x(s)))}{ds}.
    \end{align*}
    Therefore, integrating both sides of the above inequality and using the transversality condition $e^{-s}W(x(s))\to 0$, we find that the loss of any feasible path is at least $W(0)$. The candidate attains this bound and is therefore optimal. Every optimum must satisfy $a(s)=B(x(s))$ almost surely at almost every date. Then, \eqref{eq: limit IC} uniquely pins down the cutoff path until it reaches $c$, after which it remains constant. To see uniqueness, let $v(x)=((B(x)-x-\beta)^{2}-\beta^{2})/2\beta$. Then, $v(x)$ is continuous and strictly positive on $[0,c)$, so every optimal path must satisfy 
    \begin{align*}
        s = \int_{0}^{x(s)}\frac{1}{v(u)}du,
    \end{align*} 
    whenever $x(s)<c$, where we use the change of variables from \eqref{eq: limit IC}. The right-hand side is strictly increasing in $x(s)$ and converges to $T$ as $x(s)$ approaches $c$. Therefore, the path is uniquely determined until it reaches $c$. 
\end{proof}

By Lemma \ref{lem: limit problem sol}, it remains to show the limit problem corresponds to the limit outcomes of Coasian delegation. The following lemmas prove it. For convenience, we sometimes write $h=1-\delta$ in the proofs of the following two lemmas. 

\begin{lemma}\label{lem: limit problem upper continuous} 
    Assume $\mE[\theta]>2\beta$. Every sequence of monotone MPBEs with $\delta\to 1$ has a subsequence whose paths converge to a feasible path in the limit problem and whose losses converge to the loss along that path. 
\end{lemma}

\begin{proof}[Proof of Lemma \ref{lem: limit problem upper continuous}]
    By Theorem \ref{thm: equilibrium partition}, any monotone MPBE induces a cutoff $x_{i}$ in each period $i$ such that $[x_{i},1]\in\mathcal{P}_{i}$ and all other elements are absorbing. Set $x_{0}=0$. Let $a_{i}$ be the action assigned to types in $[x_{i},1]$. Note that $x_{i}$ is increasing in period $i$. By Lemma \ref{lem: absorbing total limit}, there exists a constant $K>0$ such that $0\leq x_{i}-x_{i-1}\leq Kh$ for all $i\geq 1$.

    We first construct a corresponding path of the limit problem. Give each period length $\eta=-\log \delta$, and define a continuous-time cutoff path by linearly interpolating the points $(i\eta,x_{i})$ for $i\geq 0$. The slope is uniformly bounded by $Kh/\eta\leq K$, and therefore, a subsequence converges locally uniformly to a weakly increasing and Lipschitz continuous path $x(s)$ such that $x(0)=0$. Taking a further subsequence if necessary, let $T\in \mR\cup\{\infty\}$ be the limit of the time at which all intervals have become absorbing. 

    To construct an action path, note that for each $\delta$, the step functions of the first two moments of $a_{i}$ are bounded because $A$ is compact. Therefore, we can take a further subsequence such that these moment functions converge in the topology of weak$^{*}$ convergence on every bounded time interval. The limit can be represented by a measurable lottery $a(s)$. 

    Here, we show that the loss converges to that in the limit problem. In period $i$, each type below $x_{i-1}$ is permanently assigned an action within $Kh$ of her type by Lemma \ref{lem: absorbing limit}. Moreover, by Lemma \ref{lem: absorbing total limit}, the mass of types skimmed in period $i$ can be expressed as $O(h)$. Therefore, the principal's flow loss is within $Kh$ of
    \begin{align*}
        \int_{x_{i}}^{1}\mE[(a_{i}-\theta)^{2}]d\mF(\theta),
    \end{align*}
    for some $K$. Note that this is linear in two moments and their slopes are continuous in the cutoffs $x_{i}$. Since the flow loss is bounded and 
    \begin{align*}
        \int_{(i-1)\eta}^{i\eta}e^{-s}ds
        = \delta^{i-1} - \delta^{i}
        = h\delta^{i-1},
    \end{align*}
    convergence of $x_{i}$ and $a_{i}$ on every bounded time interval implies the convergence of the loss to the one in the limit problem. 

    Next, we prove \eqref{eq: limit IC} holds in the limit. For any time $s\in [0,T)$, consider types $\theta$ skimmed at periods converging to $s$. By Lemma \ref{lem: absorbing total limit}, $\theta$ converges to $x(s)$. If $\theta$ deviates to exit at $t\in [0,T)$, the limiting loss is 
    \begin{align*}
        \int_{0}^{t}e^{-r}\mE[(a(r)-\theta-\beta)^{2}]dr + e^{-t}(x(t)-\theta-\beta)^{2},
    \end{align*}
    noting that an action at which the agent is skimmed has weight at most $h$. For almost every interior date $s$, we differentiate this expression with respect to $t$ at $t=s$ and $\theta=x(s)$. Incentive compatibility then implies the first-order condition 
    \begin{align*}
        0 = e^{-t}\mE[(a(t)-\theta-\beta)^{2}]-e^{-t}\beta^{2}-e^{-t}2\beta \frac{dx(t)}{dt}, 
    \end{align*}
    which implies \eqref{eq: limit IC}. Note that $x(t)-\theta-\beta=-\beta$ at $\theta=x(t)$. If $T<\infty$, the limit path for dates $s\geq T$ is $(x,a)=(c,m(c))$, which also satisfies \eqref{eq: limit IC}.   
    
    Finally, we check that $x(s)\in [0,c]$ for all $s$. Let $z$ be the supremum of the cutoffs $x_{i}$ for a fixed $\delta$. If $1-x_{i}\leq \beta$, then $m(x_{i})-x_{i}\leq \beta<2\beta$, and the interval $[x_{i},1]$ is absorbing. Thus, since the cutoff in each period increases by at most $Kh$, we have $1-z\geq \beta-Kh$. Moreover, the actions assigned to types above $z$ converge in time to $m(z)$. In fact, this is trivial when there is a final period in which every interval becomes absorbing. Otherwise, we can take an infinite sequence of non-absorbing intervals $\{I_{n}\}_{n\in \mN}$ such that $I_{n}\subset I_{n-1}$ with $I_{n}\neq I_{n-1}$, whose intersection is $[z,1]$. Then, we can apply the logic in the proof of Lemma \ref{lem: absorbing threshold} and show that the present-discounted actions assigned to types in $[z,1]$ converge to $m(z)$. 
    
    Then, choose a cutoff $v=x_{i}$ such that $z-v\leq h$ and $C(v)-C(z)\leq h^{2}\mS(z)$. Take a type who exits at this split and a type in $[z,1]$ within $h$ of $z$. By Lemma \ref{lem: absorbing total limit}, the exiting type and her permanent action are both within $O(h)$ of $z$. Since the current period has weight $h$, for either type, following the path of the lower type gives a discounted loss within $Kh$ of $\beta^{2}$ for some constant $K$ independent of $h$. On the other hand, if $a_{i}$ is the common action of types above $z$ from the next period on, the sequential optimality of the principal implies
    \begin{align*}
        h \sum_{i=0}^{\infty}\delta^{i}\mE[(a_{i}-m(z))^{2}] 
        \leq \frac{C(v)-C(z)}{\mS(z)} 
        \leq h^{2}.
    \end{align*}
    Hence, by the Cauchy-Schwarz inequality, following the path of the higher type gives either type a discounted loss within $Kh$ of $(m(z)-z-\beta)^{2}$, by increasing $K$ if necessary. Therefore, the incentive compatibility of the two types implies  $\beta^{2}\leq (m(z)-z-\beta)^{2}+2Kh$ and $(m(z)-z-\beta)^{2}\leq\beta^{2}+2Kh$. Hence, $(m(z)-z-\beta)^{2}$ lies within $2Kh$ of $\beta^{2}$. Since $1-z\geq\beta-Kh$ implies that $m(z)-z$ is uniformly bounded away from zero for all sufficiently small $h$, this implies $m(z)-z=2\beta+O(h)$. Therefore, $m(z)-z\to 2\beta$, and since log-concavity implies that $m(x)-x$ is strictly decreasing, $z\to c$. Thus, $x(s)\leq c$.
\end{proof}

\begin{lemma}\label{lem: limit problem lower continuous}
    For each sufficiently large $\delta$, there is a monotone MPBE such that, as $\delta\to 1$, its equilibrium path and the principal's present-discounted loss converge to the unique solution of the limit problem and its value. 
\end{lemma}

\begin{proof}[Proof of Lemma \ref{lem: limit problem lower continuous}]
    Let $(x^{*},a^{*})$ be the solution to the limit problem which we derive in Lemma \ref{lem: limit problem sol}. Then, there exists $T\in \mR$ at which $(x^{*}(T),a^{*}(T))=(c,m(c))$.  We construct a sequence of monotone MPBEs whose paths and losses converge to $(x^{*},a^{*})$ and $W(0)$, respectively. 

    First, we construct cutoffs. Let $y_{h}$ be such that $m(y_{h})-y_{h}=\beta (1+\sqrt{\delta})$. Then, set $N=\lceil T/h\rceil$ and $\Delta=T/N$, and define the cutoff $x_{i}$ as
    \begin{align*}
        x_{i}=\frac{y_{h}}{c}x^{*}(i\Delta),
    \end{align*}
    for $i\in\{0,\dots,N\}$. Thus, $x_{0}=0$ and $x_{N}=y_{h}$. Let $w_{i}=x_{i+1}-x_{i}$ for $i<N$.

    Here, note that we have $y_{h}=c+O(h)$. To see this, note that log-concavity implies that $r(x)=m(x)-x$ is strictly decreasing. 
    \begin{align*}
        \frac{dm(c)}{dc}
        &= \frac{f(c)}{\mS(c)}(m(c)-c)\\
        &= \frac{f(c)}{\mS(c)^{2}}\int_{c}^{1}(t-c)f(t)dt \\
        &= \frac{f(c)}{\mS(c)^{2}}\int_{c}^{1}\mS(t)dt 
        < \frac{1}{\mS(c)}\int_{c}^{1}f(t)dt = 1, 
    \end{align*}
    where the first equality follows from $dm(x)/dx=f(x)(m(x)-x)/\mS(x)$, which we show in the proof of Lemma \ref{lem: limit problem sol}, and the third equality follows from integration by parts, and the inequality follows because log-concavity implies that $f(t)/\mS(t)$ is increasing and approaches infinity as $t$ approaches $1$. This implies $dr(c)/dc<0$. Then, by Taylor expansion, there exists $x\in (c,y_{h})$ such that
    \begin{align*}
        \frac{dr(x)}{dx} (y_{h}-c) 
        = r(y_{h})-r(c) 
        = -\beta (1-\sqrt{\delta}) 
        = -\frac{\beta h}{1+\sqrt{\delta}}.
    \end{align*} 
    Since $y_{h}>c$ and $y_{h}\to c$ as $h\to 0$, we obtain $y_{h}=c+O(h)$. 

    Second, for $i<N$, a delegation set at each on-path history with support $[x_{i},1]$ consists of three actions $D_{i}=\{x_{i},e_{i},H_{i}\}$. Types in $[x_{i},x_{i+1}]$ choose $e_{i}=x_{i}+\beta$, after which the delegation set is $\{x_{i},m_{i}\}$ and every type chooses $m_{i}=\mE[\theta|\theta\in [x_{i},x_{i+1}]]$. The remaining types in $[x_{i+1},1]$ choose $H_{i}$, which is defined so that the cutoff indifference holds; that is, type $x_{i+1}$ is indifferent between choosing $e_{i}$ and $H_{i}$, so 
    \begin{align*}
        h(w_{i})^{2}+\delta (m_{i}-x_{i+1}-\beta)^{2}
        &= h(H_{i}-x_{i+1}-\beta)^{2}+ \delta^{2}q_{i+1}(x_{i+1}), 
    \end{align*}
    where we set $q_{i}(z)=(m_{i}-z-\beta)^{2}$ for $i<N$ and $q_{N}(x_{N})=\beta^{2}$. 
    We take the larger root of this equation, hence
    \begin{align*}
        H_{i} = x_{i+1} + \beta + \sqrt{(w_{i})^{2}+\frac{\delta q_{i}(x_{i+1})-\delta^{2} q_{i+1}(x_{i+1})}{1-\delta}}.
    \end{align*}
    Note that we set $q_{N}(x_{N})=\beta^{2}$ because, at the terminal posterior $[x_{N},1]$, the delegation set is $\{x_{N},m(x_{N})\}$ and all types in the support choose $m(x_{N})$ forever.

    Here, we check the convergence to  $(x^{*},a^{*})$ and $W(0)$. Note that the definition of $x_{i}$ and $w_{i}=x_{i+1}-x_{i}$ imply that
    \begin{align*}
        \frac{w_{i}}{h}
        = \frac{y_{h}}{c}\frac{\Delta}{h}\frac{x^{*}((i+1)\Delta)-x^{*}(i\Delta)}{\Delta}.
    \end{align*}
    Since $x^{*}$ has a bounded second derivative $\ddot{x}^{*}$ on $[0,T]$, Taylor expansion implies that the last term is $\dot{x}^{*}(i\Delta)+O(h)$. Since $y_{h}/c=1+O(h)$ and $\Delta/h=1+O(h)$, we have $w_{i}/h=\dot{x}^{*}(i\Delta)+O(h)$. Likewise, for $i\leq N-2$, we have $w_{i+1}/h=\dot{x}^{*}(i\Delta)+O(h)$. Since $f$ is positive and continuously differentiable, we have $m_{i}=x_{i}+w_{i}/2+O(h^{2})$ uniformly in $i<N$. Thus, for $i<N-1$,
    \begin{align*}
        q_{i}(x_{i+1})
        &=\beta^{2}+\beta w_{i}+O(h^{2}), \\
        q_{i+1}(x_{i+1})
        &=\beta^{2}-\beta w_{i+1}+O(h^{2}).
    \end{align*}
    At the last split, $\dot{x}^{*}(T-)=0$ implies $w_{N-1}=O(h^{2})$, so $q_{N-1}(x_{N})=\beta^{2}+O(h^{2})$ and $q_{N}(x_{N})=\beta^{2}$. In both cases, substituting these expressions into $H_{i}$ and using \eqref{eq: limit IC}, we get
    \begin{align*}
        H_{i} &= x_{i+1}+\beta+\sqrt{\beta^{2}+2\beta\dot{x}^{*}(i\Delta)+O(h)}, \\
        a^{*}(i\Delta) &= x^{*}(i\Delta)+\beta+\sqrt{\beta^{2}+2\beta\dot{x}^{*}(i\Delta)}.
    \end{align*}
    Since $x_{i+1}=x^{*}(i\Delta)+O(h)$, we have $H_{i}=a^{*}(i\Delta)+O(h)$. Note that the proof of Lemma \ref{lem: limit problem sol} shows $a^{*}\in [x^{*}+2\beta,b_{0}]$, so $H_{i}>e_{i}$ for small $h$. Since $N=O(1/h)$,  $\Delta=h+O(h^{2})$, and $C(y_{h})\to C(c)$ as $h\to 0$, as seen in the proof of Lemma \ref{lem: limit problem upper continuous}, the continuation loss at history  $[x_{i},1]$ converges to $W(x^{*}(i\Delta))$ uniformly in $i$.

    It remains to check that the constructed path forms a monotone MPBE with the following off-path strategy profile. For any off-path delegation set $D$, we let every agent type in the support $[x,y]$ of the posterior choose an action $a_{0}$ that minimizes $\mE[(a-x-\beta)^{2}]$. Choosing $a_{0}$ leaves the posterior unchanged, and the principal returns to her equilibrium strategy in the next period. Choosing any other action in $D$ induces a posterior belief degenerate at $x$, and the principal posts $\{x\}$ in all subsequent periods. 

    First, we check the incentive compatibility of the agent on the path of play. Choosing $H_{i}$ and following the path for the next interval yields a higher discounted action than choosing $e_{i}$ and receiving $m_{i}$ thereafter. By construction, the cutoff type $x_{i+1}$ is indifferent between these paths. Therefore, the single-crossing property applied to each pair of adjacent intervals implies that no type $\theta\in[x_{i},x_{i+1}]$ gains by following the path for another type. 
    
    For deviations that involve choosing $x_{i}$, consider two cases. If $\theta\geq x_{i}$, then for sufficiently small $h$,
    \begin{align*}
        x_{i}
        < m_{i}
        \leq e_{i}
        = x_{i}+\beta
        \leq \theta+\beta.
    \end{align*}
    Thus, type $\theta$ prefers choosing $e_{i}$ and receiving $m_{i}$ thereafter to choosing $x_{i}$ either immediately or after choosing $e_{i}$. If $\theta<x_{i}$, then $e_{i-1}<H_{i-1}$ and $m_{i-1}<x_{i}$ imply
    \begin{align*}
        h e_{i-1}+\delta m_{i-1} 
        < hH_{i-1}+\delta x_{i}.
    \end{align*}
    The right-hand side is a lower bound on the discounted action from choosing $H_{i-1}$ and then choosing $x_{i}$ either immediately or after choosing $e_{i}$. By construction, type $x_{i}$ is indifferent between choosing $e_{i-1}$ and choosing $H_{i-1}$ followed by $e_{i}$ and then $m_{i}$ forever. By the first case, type $x_{i}$ thus weakly prefers choosing $e_{i-1}$ to any such deviation. The above inequality and single crossing imply that every type $\theta<x_{i}$ strictly prefers choosing $e_{i-1}$. The same argument applies at the last cutoff $x_{N}$, since type $x_{N}$ prefers $m(x_{N})$ to $x_{N}$. 

    Second, we show the incentive compatibility of the agent off the path of play. Consider any off-path delegation set $D$ at a posterior $[x_{i},1]$. Recall that $a_{0}\in D$  minimizes $\mE[(a_{0}-x_{i}-\beta)^{2}]$. Note that for each type $x_{i}+s$, 
    \begin{align*}
        u_{A}(a,x_{i}+s)-u_{A}(a_{0},x_{i}+s) 
        &= 2\mE[a-a_{0}](x_{i}+s+\beta)-\mE[a^{2}]+\mE[(a_{0})^{2}]\\
        &= u_{A}(a,x_{i})-u_{A}(a_{0},x_{i}) + 2\mE[a-a_{0}]s \\
        &\leq 2\mE[a-a_{0}]s.
    \end{align*}
    Therefore, since the action space $A=[A^{\texttt{min}},A^{\texttt{max}}]$ is compact, the flow gain of type $x_{i}+s$ from choosing $a\in D\setminus \{a_{0}\}$ is at most $2(A^{\texttt{max}}-A^{\texttt{min}})s$. 
    
    Now, we compare the continuation payoffs. For type $x_{i}$, by choosing $a_{0}$, she can choose $e_{i}=x_{i}+\beta$ in the next period and $m_{i}$ thereafter. Since choosing $a\in D\setminus \{a_{0}\}$ results in $x_{i}$ for all subsequent periods, the continuation gain of type $x_{i}$ from choosing $a_{0}$ is at least
    \begin{align*}
        \beta^{2}-(h\cdot 0+\delta (m_{i}-x_{i}-\beta)^{2}) 
        \geq \beta^{2}-\delta \beta^{2} 
        = h\beta^{2},
    \end{align*}
    where the inequality follows from $m_{i}\in [x_{i},x_{i}+\beta]$ for small $h$. If a type $x_{i}+t$ chooses $a_{0}$ today, she receives an action of at least $x_{i}+\beta$ while separation continues, and once she enters an absorbing interval, she receives either the mean of an interval of width at most $Kh$ for some $K\geq 0$, or the mean of the terminal interval. Hence, her discounted action is at least $x_{i}+\min\{t,\beta\}-Kh$. 

    Let $U(\theta)$ be the continuation payoff to type $\theta$ following action $a_{0}$. Then, the preceding argument and the envelope formula imply 
    \begin{align*}
        U(x_{i}+s)-u_{A}(x_{i},x_{i}+s) 
        &\geq h\beta^{2}+2\int_{0}^{s}(\min\{t,\beta\}-Kh)dt \\
        &\geq h\beta^{2}+2\int_{0}^{s}(t\min\{1,\beta\}-Kh)dt \\
        &= h\beta^{2}+\min\{1,\beta\}s^{2}-2Khs.
    \end{align*}
    Combining these two observations, we find that the discounted payoff from choosing $a_{0}$ net of the one from $a\in D\setminus\{a_{0}\}$ is at least 
    \begin{align*}
        \delta (h\beta^{2}+\min\{1,\beta\}s^{2}-2Khs) - 2h(A^{\texttt{max}}-A^{\texttt{min}})s,
    \end{align*}
    which one can check is a convex quadratic function in $s$ where the minimum value is $\delta h\beta^{2}-O(h^{2})$. Hence, for small $h$, this is positive for all $s\geq 0$, and every type prefers $a_{0}$ to $a\in D\setminus \{a_{0}\}$. 

    It remains to check the agent's incentive compatibility at absorbing intervals. Consider an absorbing interval $[x,y]$ and let $d=\mE[\theta|\theta\in[x,y]]-x$. Let $a_{0}$ be the prescribed common action following an off-path delegation set $D$. Then, choosing $a_{0}$ does not change the posterior, while any other action induces a belief degenerate at $x$. Thus, the continuation gain of type $x+s$ from choosing $a_{0}$ is
    \begin{align*}
        u_{A}(x+d,x+s)-u_{A}(x,x+s)
        = d(2\beta-d+2s).
    \end{align*}
    If $[x,y]=[x_{i},x_{i+1}]$ for some $i<N$, then we have $d\leq y-x=O(h)$, and 
    \begin{align*}
        d
        = \frac{\int_{x}^{y}(\theta-x)f(\theta)d\theta}{\int_{x}^{y}f(\theta)d\theta}
        \geq \frac{\min f}{2\max f}(y-x)
        \geq \frac{\min f}{2\max f}s.
    \end{align*}
    Hence, for small $h$, the continuation gain is at least $\beta s\min f/(2\max f)$. If $[x,y]=[x_{N},1]$, then, by construction, we have $d=\beta(1+\sqrt{\delta})$, and therefore, the continuation gain is $h\beta^{2}+2ds\geq 2\beta s$. Thus, for sufficiently small $h$, the present-discounted continuation gain is weakly higher than the maximal current gain from deviating, $2h(A^{\texttt{max}}-A^{\texttt{min}})s$, uniformly over all absorbing intervals and types. Thus, choosing $a_{0}$ is optimal.

    Finally, we show that the principal does not have a profitable deviation. Note that it is sufficient to show that at each on-path history with support $[x_{i},1]$, the principal's normalized continuation loss $L_{i}$ weighted by $\mS(x_{i})$ is at most $C(x_{i})$, because every agent type takes a common action at any off-path delegation set. Note that $L_{N}=C(x_{N})$ by construction. 
    
    We show $L_{i}\leq C(x_{i})$ by mathematical induction. Assume $L_{i+1}\leq C(x_{i+1})$. By definition, for $I_{i}=[x_{i},x_{i+1}]$,
    \begin{align*}
        L_{i} 
        &= h \left[\int_{x_{i}}^{x_{i+1}}(e_{i}-\theta)^{2}d\mF(\theta)+\int_{x_{i+1}}^{1}(H_{i}-\theta)^{2}d\mF(\theta)\right] + \delta (\mF(I_{i})\mV(\theta|I_{i})+L_{i+1}) \\
        &= h \left[\mF(I_{i})(e_{i}-m_{i})^{2}+\int_{x_{i+1}}^{1}(H_{i}-\theta)^{2}d\mF(\theta)\right] + \mF(I_{i})\mV(\theta|I_{i})+\delta L_{i+1} \\
        &= h (\mF(I_{i})(e_{i}-m_{i})^{2}+C(x_{i+1})+\mS(x_{i+1})(H_{i}-m(x_{i+1}))^{2}) + \mF(I_{i})\mV(\theta|I_{i}) + \delta L_{i+1} \\
        &\leq h (\mF(I_{i})(e_{i}-m_{i})^{2}+\mS(x_{i+1})(H_{i}-m(x_{i+1}))^{2})+\mF(I_{i})\mV(\theta|I_{i})+C(x_{i+1}),
    \end{align*} 
    where the last inequality uses $L_{i+1}\leq C(x_{i+1})$. We also have
    \begin{align*}
        C(x_{i})
        &= \int_{x_{i}}^{x_{i+1}}(\theta-m(x_{i}))^{2}d\mF(\theta)
        + \int_{x_{i+1}}^{1}(\theta-m(x_{i}))^{2}d\mF(\theta) \\
        &= \mF(I_{i})\mV(\theta|I_{i})+\mF(I_{i})(m_{i}-m(x_{i}))^{2} + C(x_{i+1}) + \mS(x_{i+1})(m(x_{i+1})-m(x_{i}))^{2} \\
        &= \mF(I_{i})\mV(\theta|I_{i}) + C(x_{i+1})
        + \frac{\mF(I_{i})\mS(x_{i+1})}{\mS(x_{i})}(m(x_{i+1})-m_{i})^{2},
    \end{align*}
    where we use $\mS(x_{i})m(x_{i})=\mF(I_{i})m_{i}+\mS(x_{i+1})m(x_{i+1})$ and $\mS(x_{i})=\mF(I_{i})+\mS(x_{i+1})$. Therefore, we have $L_{i}<C(x_{i})$ if 
    \begin{align*}
        h\left[(e_{i}-m_{i})^{2}+\frac{\mS(x_{i+1})}{\mF(I_{i})}(H_{i}-m(x_{i+1}))^{2}\right]
        <\frac{\mS(x_{i+1})}{\mS(x_{i})}(m(x_{i+1})-m_{i})^{2}.
    \end{align*} 
    We show below that this holds for small $h$. 

    Consider first indices $i$ where $\tau_{i}=T-i\Delta$ is around zero. As $h$ and $\tau_{i}=T-i\Delta$ tend to zero, $x_{i}$, $x_{i+1}$, and $m_{i}$ converge to $c$. Hence, the right-hand side converges to $(m(c)-c)^{2}=4\beta^{2}$. To see the left-hand side, let $k_{0}=-\ddot{x}^{*}(T-)/2>0$, where the inequality follows from $\ddot{x}^{*}(T-)=\dot{a}(T-)=-2\beta^{2}f(c)/\mS(c)<0$ by \eqref{eq: OPT Hamiltonian} and \eqref{eq: limit IC}. Then, by continuity of $\ddot{x}^{*}$ from the left, we have $-\ddot{x}^{*}(s)\geq k_{0}$ if $s$ is sufficiently close to $T$. Thus, $\dot{x}^{*}(T)=0$ implies $\dot{x}^{*}(s)\geq k_{0}(T-s)$. Therefore, 
    \begin{align*}
        x_{i+1}-x_{i}
        &=\frac{y_{h}}{c}\int_{i\Delta}^{(i+1)\Delta}\dot{x}^{*}(s)ds \\
        &\geq \frac{y_{h}}{c}k_{0}\Delta\left(\tau_{i}-\frac{\Delta}{2}\right)
        \geq \frac{y_{h}}{2c}k_{0}\Delta\tau_{i},
    \end{align*}
    where the last inequality uses $\tau_{i}\geq\Delta$ for $i<N$. This implies that $\mF(I_{i})\geq kh\tau_{i}$ for some $k>0$ because $y_{h}\to c$, $\Delta/h\to 1$, and the density is uniformly bounded away from zero. Also, note that $H_{i}=a^{*}(i\Delta)+O(h)$ and $a^{*}(T)=m(c)$. Thus, since $a^{*}$, $x^{*}$, and $m$ have bounded derivatives, $x_{i+1}=(y_{h}/c)x^{*}((i+1)\Delta)$ and $y_{h}=c+O(h)$, 
    \begin{align*}
        |H_{i}-m(x_{i+1})|
        &\leq |H_{i}-a^{*}(i\Delta)|+|a^{*}(i\Delta)-a^{*}(T)|+|m(c)-m(x_{i+1})| \\
        &= O(h)+O(\tau_{i})+O(h+\tau_{i})=O(\tau_{i}),
    \end{align*}
    where $h=O(\Delta)$ and $\Delta\leq\tau_{i}$. Since $e_{i}-m_{i}$ is bounded, we therefore get
    \begin{align*}
        h\left[(e_{i}-m_{i})^{2}+\frac{\mS(x_{i+1})}{\mF(I_{i})}(H_{i}-m(x_{i+1}))^{2}\right]
        &=O(h)+\frac{1}{kh\tau_{i}}O(h\tau_{i}^{2})
        =O(h+\tau_{i}).
    \end{align*}
    Hence, for some $\epsilon>0$ and small $h$, the inequality holds for $0<\tau_{i}\leq\epsilon$. Moreover, Lemma \ref{lem: limit problem sol} and its proof imply that $C(x^{*}(s))-W(x^{*}(s))$ is continuous and strictly positive. Therefore, it has a strictly positive minimum on $[0,T-\epsilon]$. The uniform convergence of the cutoffs and continuation losses therefore shows $L_{i}<C(x_{i})$ for these periods. 

    In summary, we have constructed a sequence of monotone MPBEs whose paths and losses converge to the solution and the value of the limit problem, completing the proof. 
\end{proof}

Then, we are ready to complete the proof of Theorem \ref{thm: equilibrium delegation}. 

\begin{proof}[Proof of Theorem \ref{thm: equilibrium delegation}]
    Let $c^{*}$ solve $\mE[\theta|\theta\geq c^{*}]=c^{*}+\beta$. Then, in the static-optimal delegation, agent types $\theta\leq c^{*}$ take the first-best action $\theta+\beta$ and the remaining types in $[c^{*},1]$ take $b=c^{*}+\beta$. 
    
    There are two cases to consider. If $\mE[\theta]\in (\beta, 2\beta]$, then we have $m(\epsilon)-\epsilon<2\beta$ for all small $\epsilon>0$. Then, Lemma \ref{lem: absorbing threshold} and Lemma \ref{lem: absorbing total limit} imply that the limit cutoff $z$ satisfies $z\leq \epsilon+K(1-\delta)$. This holds for any $\epsilon>0$, so $z\to 0$. Moreover, the sequential optimality of the principal implies $\mS(z)(A(1)-m(z))^{2}\leq C(0)-C(z)$.
    Hence, $A(1)\to m(0)=\mE[\theta]<c^{*}+\beta$. By Lemma \ref{lem: incentive compatibility}, $A(\theta)<c^{*}+\beta$ for all $\theta$ in the limit. All types except type $\mE[\theta]-\beta$ strictly prefer the static-optimal delegation. 
    

    Suppose that $\mE[\theta]>2\beta$. Suppose, toward a contradiction, that the conclusion is false. Then, there exist sequences $\delta_{n}\to 1$ and $\epsilon_{n}\to 0$ and a sequence of monotone MPBEs such that the principal's payoffs are within $\epsilon_{n}$ of the supremum at $\delta_{n}$. Moreover, the present-discounted action $A_{n}(\theta)$ of some type $\theta$ is weakly higher than $b$. By Lemma \ref{lem: incentive compatibility}, we have $A_{n}(1)\geq b$ for every $n$. Moreover, Lemma \ref{lem: limit problem upper continuous} implies that the sequence of monotone MPBEs has a subsequence such that the equilibrium paths and the principal losses converge to a feasible path $(x,a)$ and to the loss of this path of the limit problem, respectively. By Lemma \ref{lem: limit problem lower continuous} and $\varepsilon_{n}\to0$, this loss is at most $W(0)$, and therefore, $(x,a)$ is optimal in the limit problem. Finally, weak$^{*}$ convergence of the first moments implies 
    \begin{align*}
        \lim_{n\to \infty} A_{n}(1) 
        = \int_{0}^{\infty} e^{-s}\mE[a(s)]ds
        \leq b_{0} < b,
    \end{align*}
    where the inequality follows from Lemma \ref{lem: limit problem sol}. This is a contradiction. 
\end{proof}

\begin{proof}[Proof of Corollary \ref{cor: welfare}]
    For any type $\theta\geq c^{*}$, Theorem \ref{thm: equilibrium delegation} implies
    \begin{align*}
        (1-\delta)\sum_{t=1}^{\infty}\delta^{t-1}\mE[(a_{t}-\theta-\beta)^{2}]
        \geq (A(\theta)-\theta-\beta)^{2}
        > (b-\theta-\beta)^{2},
    \end{align*}
    where the first inequality follows from Jensen's inequality. If any type $\theta<c^{*}$ is skimmed at some finite period and belongs to an absorbing interval $I$, then Lemma \ref{lem: absorbing limit} implies that $m_{I}\leq \theta+K(1-\delta)<\theta+\beta$, where the last inequality holds for sufficiently large $\delta$. Since type $\theta<c^{*}$ obtains the first-best action $\theta+\beta$ under commitment, she strictly prefers commitment. Finally, all types who are never skimmed face the same action path, and therefore at most one such type obtains her first-best payoff in every period. This completes the proof. 
\end{proof}

\section{Proof of Proposition \ref{prop: Coasian cheap talk}}

Recall that we write $m_{I}=\mE[\theta|\theta\in I]$ and $m(x)=\mE[\theta|\theta\geq x]$. We use the same notation as in the above section. 

\begin{proof}[Proof of Proposition \ref{prop: Coasian cheap talk}]
    We first show that $\mathcal{P}_{t}$ is finite in each period $t$. Note that, since the principal's action does not affect continuation play, she chooses the posterior mean after each message. Moreover, for almost every type who sends a message $s_{t}$, the current and all future actions $a_{t+s}$ with $s\geq 0$ are in the interval of types who send $s_{t}$. Therefore, if there are two such intervals $[x,y]$ and $[z,w]$ such that $w-x<\beta$, type $x$ has an incentive to send a message for the higher interval $[z,w]$. Hence, $w-x\geq \beta$ must hold. Therefore, for any finite collection of $n$ such intervals $[x_{i},y_{i}]$, we have
    \begin{align*}
        1\geq \sum_{i=1}^{\lfloor n/2 \rfloor}(y_{2i}-x_{2i-1})
        \geq \left\lfloor \frac{n}{2} \right\rfloor \beta,
    \end{align*}
    which implies that the partition contains at most $1+2/\beta$ intervals. In particular, there is an unused message. 

    Now, consider adjacent intervals $I=[x,y]$ and $J=[y,z]$. Let $L$ denote the limit of the present-discounted loss of the agent as her type approaches $y$ from below. Then, since $m_{I}<y$ and all subsequent actions are at most $y$, $L>\beta^{2}$. Note that sending a message for $J$ today and an off-path message next period induces $m_{J}$ today and $y$ from the next period on. Hence,
    \begin{align*}
        0\leq L-\beta^{2}
        \leq (1-\delta)((m_{J}-y-\beta)^{2}-\beta^{2}) \label{eq: cheap talk IC}\tag{IC-CT}
    \end{align*}
    by incentive compatibility. In particular, $m_{J}>y$ implies $m_{J}-y>2\beta$, and the length of every interval above the bottom interval is above $2\beta$. 

    Here, we show the lower interval $I=[x,y]$ has length $O(1-\delta)$. Any top interval of its subsequent history contains $y$ and has length at least $\min\{y-x,2\beta\}$. As in the proof of Lemma \ref{lem: absorbing limit}, its mean is smaller than $y$ by at least $\kappa \min\{y-x,2\beta\}$, where $\kappa=2^{-1}\min f/\max f$. Thus, by applying this bound at each subsequent history, 
    \begin{align*}
        L-\beta^{2} 
        &= (1-\delta)\sum_{t=0}^{\infty}\delta^{t}((m_{t}-y-\beta)^{2}-\beta^{2}) \\
        &= (1-\delta)\sum_{t=0}^{\infty}\delta^{t}((y-m_{t})^{2}+2\beta(y-m_{t})) \\
        &\geq 2\beta \kappa \min\{y-x,2\beta\}, 
    \end{align*}
    where $m_{t}$ represents the mean of the top interval containing $y$. Together with the above incentive compatibility, we obtain $y-x=O(1-\delta)$. 
    
    Note that, for sufficiently large $\delta$, the interval $I$ can neither be refined nor have an interval below it, because either condition implies $y-x>2\beta$. Hence, every history induces at most two intervals, and the lower interval is absorbing. This proves the first statement. 

    For the latter statement, first assume $\mE[\theta]\leq 2\beta$. Then, log-concavity implies that the mean residual life $m(x)-x$ is decreasing, so $m(x)-x<2\beta$ for every $x\in (0,1)$. Hence, \eqref{eq: cheap talk IC} implies that pooling is the unique monotone MPBE. In Coasian delegation, the principal can always attain the pooling payoff. 

    Second, assume $\mE[\theta]>2\beta$. Note that if $m(x)-x>2\beta$, the interval $[x,1]$ must be refined immediately. Otherwise, as in Lemma \ref{lem: immediate separation}, pooling persists forever, and by $m(x)-x>2\beta$, type $x$ strictly prefers to send an off-path message. Moreover, \eqref{eq: cheap talk IC} implies that the next upper interval $[y,1]$ again satisfies $m(y)-y>2\beta$. Hence, skimming continues in every period, and since $m(x)-x$ is strictly decreasing, the lower endpoint $x_{i}$ of the top interval always satisfies $x_{i}<c$ for all periods $i$. 

    Suppose now that the latter statement does not hold. Then, there is a sequence of monotone MPBEs in Coasian cheap talk as $\delta\to 1$ under which the principal's loss is no greater than that in the sequence of MPBEs constructed in Lemma \ref{lem: limit problem lower continuous}. Since $x_{i}-x_{i-1}=O(1-\delta)$ and $a_{i}=m(x_{i})$, the arguments on interpolation and incentive compatibility in the proof of Lemma \ref{lem: limit problem upper continuous} can be directly applied. Taking a subsequence, we therefore obtain a feasible limit path of the limit problem such that $a(s)=m(x(s))$. By assumption, the loss is at most $W(0)$. However, this is a contradiction to Lemma \ref{lem: limit problem sol}, because its proof shows that there exists a unique optimum $(a^{*},x^{*})$ such that $a^{*}(s)>m(x^{*}(s))$ for $x^{*}(s)<c$.
\end{proof}

We conclude with the semi-equivalence result that we discussed in Section \ref{sec: discussion}. The proof of the former statement is somewhat involved, as we need to construct PBEs in Coasian cheap talk that approximately implement the outcomes of PBEs in Coasian delegation. The proof of the latter statement, by contrast, is much more intuitive, as we can construct equilibria that implement the benchmark outcomes exactly, and is provided in the final paragraph.

\begin{proposition}\label{prop: Coasian cheap talk semi-equivalence}
    For any sequence of monotone MPBEs in Coasian delegation as $\delta\to 1$, there exists a sequence of PBEs in Coasian cheap talk that gives a weakly higher payoff to the principal in the limit. Conversely, for all sufficiently large $\delta$, every monotone MPBE in Coasian cheap talk has an outcome-equivalent PBE in Coasian delegation. 
\end{proposition}

\begin{proof}[Proof of Proposition \ref{prop: Coasian cheap talk semi-equivalence}]
    Consider a sequence of monotone MPBEs in Coasian delegation as $\delta\to 1$. By Theorem \ref{thm: equilibrium partition} and Lemma \ref{lem: immediate separation}, every non-absorbing interval is immediately refined. Moreover, by Lemma \ref{lem: absorbing total limit}, the total length of the intervals skimmed in each period is uniformly $O(1-\delta)$. As shown in the proof of Lemma \ref{lem: limit problem upper continuous}, when $\mE[\theta]>2\beta$, the limiting top interval $[c_{\delta},1]$ converges to $[c,1]$, where $c$ solves $\mE[\theta|\theta\geq c]=c+2\beta$.

    In the proof, we work with quadratic payoffs. Let $m(x)=\mE[\theta|\theta\geq x]$ and
    \begin{align*}
        C(x)=\int_{x}^{1}(\theta-m(x))^{2}d\mF(\theta),
    \end{align*}
    for each $x\in[0,1]$, which will roughly represent the principal's continuation loss. As discussed earlier, log-concavity implies the monotonicity of mean residual life $m(x)-x$, and thus, we have $m(x)>x+2\beta$ for every $x<c$. The proof is obvious when $c=0$, and hence, we assume $c>0$.

    In the following, we construct an equilibrium in Coasian cheap talk, where an absorbing interval separates from below in each period and is assigned an action equal to its conditional mean from that period on. If it consecutively skims from below two adjacent intervals with means $\mu_{1}$ and $\mu_{2}$ and lengths $h_{1}$ and $h_{2}$, the indifference condition for a cutoff type $z$ is written as
    \begin{align*}
        (1-\delta)(a-z)(a-z-2\beta)
        &= (z+\beta-\mu_{1})^{2}
        -\delta(z+\beta-\mu_{2})^{2}
        -(1-\delta)\beta^{2}\\
        &= \beta(h_{1}+h_{2})+O((1-\delta)^{2}),
        \tag{IC}\label{eq: IC cheap talk}
    \end{align*}
    where $a$ is the action assigned to the remaining types. The last equality uses $\mu_{1}=z-h_{1}/2+O((h_{1})^{2})$ and $\mu_{2}=z+h_{2}/2+O((h_{2})^{2})$, provided that $h_{i}=O(1-\delta)$ for each $i\in\{1,2\}$. For later use, let $G_{z}(a)=(a-z)(a-z-2\beta)$.

    We first construct a partition. Fix $b<c$ that is sufficiently close to $c$. Then, for a given $z\in(b,c)$, divide $[b,z]$ into $N=\lceil 1/(1-\delta)\rceil$ intervals of equal length $h=(z-b)/N$. Type $z$ will be the cutoff type of the final separation, and we choose $z$ so that this type is indifferent:
    \begin{align*}
        m(z)+\mE[\theta|z-h\leq\theta\leq z]=2(z+\beta).
    \end{align*}
    Such a $z\in(b,c)$ exists for sufficiently large $\delta$ by $m(b)>b+2\beta$, $m(c)=c+2\beta$, and the intermediate value theorem. Moreover, $z\to c$ as $\delta\to1$.

    We next divide $[0,b]$ into $K$ intervals of length $\Delta=b/K$. Each cutoff is given by $x_{i}=i\Delta$. Then, for each interval $[x_{i},x_{i+1}]$, we further divide it into $N_{i}$ smaller intervals of equal length, starting from the highest one, where $N_{i}$ is to be determined below. For each $i$, let $t_{i}$ be the first period in Coasian delegation at which the cutoff reaches or exceeds $x_{i}$, with $t_{0}=0$. Then, let $X_{i}$ be the lottery over the higher actions in periods $t\in\{t_{i}+1,\dots,t_{i+1}\}$, with probabilities proportional to the discount weights.

    Second, we construct a strategy profile in Coasian cheap talk. In each period, the agent sends a binary message according to whether the type is weakly below or above the cutoff of the lowest remaining interval of the partition constructed above. If the lower message is observed, the principal chooses the conditional mean in that and all subsequent periods. The action $a$ following the higher message is the larger solution in \eqref{eq: IC cheap talk}. In the last period in which an interval separates, the higher message also induces its conditional mean. Following any deviation by the principal, the agent babbles forever and the principal chooses the posterior mean in every subsequent period. Any off-path message is followed by the same continuation as the lower message.

    Here, we set $N_{i}$. Let $W_{i+1}$ be the principal's present-discounted average quadratic loss under this strategy profile from $[x_{i+1},1]$, evaluated before the agent sends a message and weighted by the unconditional probability of the remaining types. Consider the action
    \begin{align*}
        a=x_{i}+\beta+\sqrt{\mE[(X_{i}-x_{i}-\beta)^{2}]}.
    \end{align*}
    By construction, we have $G_{x_{i}}(a)=\mE[G_{x_{i}}(X_{i})]$. Then, if $a<m(x_{i})$, raise it to $m(x_{i})$, and if $a>A^{\texttt{max}}$, set $a=A^{\texttt{max}}$. We then define $B_{i}\in\{a,m(x_{i})\}$ to be the one of these two actions that gives the smaller ratio, and let
    \begin{align*}
        R_{i}
        =\frac{1}{G_{x_{i}}(B_{i})}
        \left\{\int_{x_{i}}^{1}(B_{i}-\theta)^{2}d\mF(\theta)-W_{i+1}\right\}.
    \end{align*}
    We set $N_{i}=\lceil2\beta\Delta/((1-\delta)G_{x_{i}}(B_{i}))\rceil$ for each index $i$, starting from $i=K-1$.

    To ensure feasibility of actions, before determining $N_{i}$, we redefine $B_{i}$ as the smaller of $B_{i}$ and $A^{\texttt{max}}-2\Delta$, while keeping $R_{i}$ unchanged. Note that
    \begin{align*}
        (1-\delta)G_{x_{i}}(B_{i})
        =2\beta\frac{\Delta}{N_{i}}
        +O((1-\delta)^{2}/\Delta).
    \end{align*}
    Therefore, \eqref{eq: IC cheap talk} implies that the upper actions at interior cutoffs $z=x_{i}+k\Delta/N_{i}$ for some $k$ within each block $i$ can be written as $B_{i}+(z-x_{i})+O((1-\delta)/\Delta)$. Since $z-x_{i}\leq\Delta$, the truncation of $B_{i}$ ensures feasibility for sufficiently large $\delta$. Similar logic implies feasibility of actions at the boundaries between blocks $i$ and $i+1$.

    Third, we check that this is a PBE in Coasian cheap talk. The sequential optimality of the agent follows by construction. The larger solution in \eqref{eq: IC cheap talk} implies $a>z\geq\mu_{1}$, hence $(1-\delta)a+\delta\mu_{2}>\mu_{1}$. Hence, the present-discounted average actions are increasing in types. Together with the cutoff indifference, this implies that the payoff difference between exiting in two consecutive periods satisfies single crossing at the corresponding cutoff. Hence, no type has an incentive to mimic another type in every period.

    Next, we show that the sequential optimality of the principal is satisfied. By the construction of the off-path strategies, it is enough to show that, after each message, the principal's continuation loss is not larger than her loss from permanent pooling. Note that sequential optimality after observing lower messages is obvious. 
    
    First, consider histories such that the support of the posterior is $[x,1]$ for some $x\in (b,c)$. At $x=z$, the principal pools at $m(z)$ from then on, so the constraint holds with equality. Otherwise, $x+h\leq z<c$. Then, by \eqref{eq: IC cheap talk} and by $h=(z-b)/N$, the higher action $a$ is expressed as $x+2\beta+O(c-b)$. Since $m(c)=c+2\beta$ implies $m(x)=x+2\beta+O(c-b)$, the action $a$ differs from the posterior mean by $O(c-b)$. Thus, after the principal observes a message that induces the posterior $[x,1]$, the payoff from choosing the on-path action today and pooling separately after the next period, net of the payoff from pooling all types from today on, is given by
    \begin{align*}
        & C(x)-(1-\delta)\int_{x}^{1}(a-\theta)^{2}d\mF(\theta)
        -\delta C(x+h)-O(h^{3}) \\
        &= \delta (C(x)-C(x+h))-O((1-\delta)(c-b)^{2}+h^{3}) \\
        &= \delta \int_{x}^{x+h}f(s)(m(s)-s)^{2}ds-O(h(c-b)+h^{3}) \\
        &\geq 4\delta\beta^{2}h \min f(\theta)-O(h(c-b)+h^{3}) \\
        &\geq kh/2,
    \end{align*}
    for some $k>0$, where the second equality uses $dC(s)/ds=-f(s)(m(s)-s)^{2}$ and $h/(1-\delta)\to c-b$ as $\delta\to 1$ and the first inequality follows from $m(\theta)\geq \theta+2\beta$ for $\theta\leq c$. The last inequality follows by taking $b$ sufficiently close to $c$ and then $\delta$ sufficiently close to one, since the remainder divided by $h$ is $O(c-b+h^{2})$. By backward induction, this implies that for $b$ sufficiently close to $c$, the principal's sequential optimality is satisfied for all $x\in (b,c)$. Moreover, summing these inequalities over the remaining periods, this implies that, for any fixed $b$ sufficiently close to $c$, $C(b)-W_{K}$ is bounded away from zero as $\delta\to 1$. 

    Consider next histories such that $x\leq b$. Recall that the higher actions within block $i$ are given by $B_{i}+O(\Delta+(1-\delta)/\Delta)$, and the cutoffs by $x_{i}+O(\Delta)$, as seen in earlier paragraphs. Moreover, 
    \begin{align*}
        1-\delta^{N_{i}} 
        = (1-\delta)N_{i}+O(((1-\delta)N_{i})^{2}) 
        = \frac{2\beta\Delta}{G_{x_{i}}(B_{i})}
        +O(\Delta^{2}+1-\delta).
    \end{align*}
    Therefore, by the definition of $R_{i}$, we obtain 
    \begin{align*}
        W_{i}
        &=\delta^{N_{i}}W_{i+1}+(1-\delta^{N_{i}})\int_{x_{i}}^{1}(B_{i}-\theta)^{2}d\mF(\theta)
        +O(\Delta^{2}+1-\delta) \\
        &=W_{i+1}+2\beta\Delta R_{i}
        +O(\Delta^{2}+1-\delta) 
        \tag{W}\label{eq: Payoff cheap talk} \\
        &\leq W_{i+1}+\frac{2\beta\Delta}{G_{x_{i}}(m(x_{i}))}(C(x_{i})-W_{i+1})
        +O(\Delta^{2}+1-\delta), 
    \end{align*}
    where the first equality also uses $1-\delta^{N_{i}}=O(\Delta)$, and the last inequality follows from the construction of $B_{i}$. Note also that redefining $B_{i}$ changes the ratio $R_{i}$ by at most $O(\Delta)$, so it changes \eqref{eq: Payoff cheap talk} by at most $O(\Delta)^{2}$. Hence, 
    \begin{align*}
        C(x_{i})-W_{i}
        &\geq \left\{1-\frac{2\beta\Delta}{G_{x_{i}}(m(x_{i}))}\right\}(C(x_{i})-W_{i+1})
        -O(\Delta^{2}+1-\delta)\\
        &\geq(1-O(\Delta))(C(x_{i+1})-W_{i+1})
        -O(\Delta^{2}+1-\delta)\\
        &\geq(1-O(\Delta))^{K-i}(C(b)-W_{K})
        -O(\Delta+(1-\delta)/\Delta),
    \end{align*}
    where the last inequality follows by iterating the second inequality. Note that $K\Delta=b$ implies that the coefficient on $C(b)-W_{K}$ is uniformly bounded below by $(1-k\Delta)^{K}\to e^{-kb}$ for some $k>0$. Therefore, $C(b)-W_{K}$ is bounded away from zero, and so is $C(x_{i})-W_{i}$ for sufficiently small $\Delta$ and subsequently sufficiently large $\delta$. This implies sequential optimality for each $x=x_{i}$. The same inequalities hold after all higher messages within each block, since the losses from on-path continuations and permanent pooling change by at most $O(\Delta)$ within a block. 

    Now, we are ready to show that the payoff is asymptotically larger than the one under Coasian delegation. We first prove an auxiliary inequality
    \begin{align*}
        \mE\left[\int_{x_{i}}^{1}(X_{i}-\theta)^{2}d\mF(\theta)\right]-W_{i+1}
        \geq R_{i}\mE[G_{x_{i}}(X_{i})].
        \tag{R}\label{eq: bound R cheap talk}
    \end{align*}
    Note that the above paragraph implies $C(x_{i})-W_{i+1}\geq C(x_{i+1})-W_{i+1}\geq 0$, and hence, \eqref{eq: bound R cheap talk} is obvious when $\mE[G_{x_{i}}(X_{i})]\leq 0$. Assume $\mE[G_{x_{i}}(X_{i})]>0$. Let $a$ be the original action such that $G_{x_{i}}(a)=\mE[G_{x_{i}}(X_{i})]$. If $a<m(x_{i})$, then \eqref{eq: bound R cheap talk} follows from $G_{x_{i}}(a)<G_{x_{i}}(m(x_{i}))$ and the definition of $R_{i}$. If $m(x_{i})\leq a\leq A^{\texttt{max}}$, then
    \begin{align*}
        \mE[(X_{i}-m(x_{i}))^{2}]-(a-m(x_{i}))^{2}
        = 2(m(x_{i})-x_{i}-\beta)(a-\mE[X_{i}])
        \geq 0,
    \end{align*}
    and hence, the definition of $R_{i}$ implies \eqref{eq: bound R cheap talk}. If $a>A^{\texttt{max}}$, redefine $a=A^{\texttt{max}}$. Then, 
    \begin{align*}
        R_{i}
        &\leq\frac{1}{G_{x_{i}}(a)}\int_{x_{i}}^{1}(a-\theta)^{2}d\mF(\theta)
        \leq\frac{(1-\mF(x_{i}))(a-m(x_{i}))}{a-x_{i}-2\beta}
        <1-\mF(x_{i}),
    \end{align*}
    where the last inequality follows from $m(x_{i})>x_{i}+2\beta$. Then, the left-hand side of \eqref{eq: bound R cheap talk} can be written as 
    \begin{align*}
        &\int_{x_{i}}^{1}(a-\theta)^{2}d\mF(\theta)-W_{i+1}
        +(1-\mF(x_{i}))(\mE[(X_{i}-m(x_{i}))^{2}]-(a-m(x_{i}))^{2})\\
        &\geq\int_{x_{i}}^{1}(a-\theta)^{2}d\mF(\theta)-W_{i+1}+(1-\mF(x_{i}))(\mE[(X_{i}-x_{i}-\beta)^{2}]-(a-x_{i}-\beta)^{2})\\
        &\geq R_{i}G_{x_{i}}(a)+(1-\mF(x_{i}))(\mE[G_{x_{i}}(X_{i})]-G_{x_{i}}(a))\\
        &\geq R_{i}\mathbb E[G_{x_{i}}(X_{i})],
    \end{align*}
    where the second inequality follows from the definition of $R_{i}$. 

    Let $L_{i}$ be the continuation loss of the principal in Coasian delegation following period $t_{i}$, weighted by the unconditional probability of the remaining types. Let $Q_{i}=\delta^{t_{i+1}-t_{i}}$. The lowest remaining type at period $t_{i}+1$, which differs from $x_{i}$ by at most $O(1-\delta)$, prefers exiting immediately to exiting in period $t_{i+1}+1$. Thus, 
    \begin{align*}
        \beta^{2}
        &\leq(1-Q_{i})\mE[(X_{i}-x_{i}-\beta)^{2}]+Q_{i}(\beta-\Delta)^{2}
        +O(1-\delta)\\
        &=\beta^{2}+(1-Q_{i})\mE[G_{x_{i}}(X_{i})]-2\beta Q_{i}\Delta
        +O(\Delta^{2}+1-\delta).
    \end{align*}
    Now, the lowest type at period $t_{i+1}$ differs from $x_{i}$ by at most $\Delta+O(1-\delta)$. Therefore, combining this inequality with \eqref{eq: bound R cheap talk}, we obtain
    \begin{align*}
        L_{i}
        &\geq Q_{i}L_{i+1}
        +(1-Q_{i})\mE\left[
        \int_{x_{i}}^{1}(X_{i}-\theta)^{2}d\mF(\theta)\right]
        -O(\Delta(1-Q_{i})+1-\delta) \\
        &\geq Q_{i}L_{i+1}+(1-Q_{i})W_{i+1}+2\beta Q_{i}\Delta R_{i}
        -O(\Delta^{2}+\Delta(1-Q_{i})+1-\delta) \\
        &= W_{i}+Q_{i}(L_{i+1}-W_{i+1})
        +O(\Delta^{2}+\Delta(1-Q_{i})+1-\delta), 
    \end{align*}
    where the last equality follows from \eqref{eq: Payoff cheap talk}. By iterating this inequality, 
    \begin{align*}
        W_{0}-L_{0}
        &\leq\left\{\prod_{i=0}^{K-1}Q_{i}\right\}(W_{K}-L_{K})
        +O(\Delta+(1-\delta)/\Delta)\\
        &\leq C(b)-C(c_{\delta})
        +O(\Delta+(1-\delta)/\Delta),
    \end{align*}
    because $W_{K}\leq C(b)$ and $L_{K}\geq C(c_{\delta})$. By taking $\delta\to1$, then $\Delta\to0$, and then $b\to c$, we obtain a sequence of PBEs in Coasian cheap talk such that $\limsup_{\delta\to 1}(W_{0}-L_{0})\leq 0$, which completes the proof of the first statement. 

    Finally, we prove the latter statement. Fix a monotone MPBE in Coasian cheap talk. At each history, let the principal offer the posterior means induced by the messages used in equilibrium. Distinct messages used at that history induce distinct means because the types sending them form disjoint intervals. Each type chooses the action induced by her equilibrium message. If the principal posts another delegation set, the agent pools on a common action at all later periods. By Proposition \ref{prop: pooling}, such a continuation constitutes a PBE for a sufficiently large $\delta$. By construction, the agent's sequential optimality is satisfied. Moreover, at any history $h_{t}$, any deviation by the principal gives her a quadratic payoff of at most $-\mV(\theta|h_{t})$, which she can also always guarantee in Coasian cheap talk. In summary, the constructed strategy profile is a PBE in Coasian delegation.
\end{proof}


\singlespacing 
\bibliography{Reference}

@article{alonso2007relational,
  title={Relational delegation},
  author={Alonso, Ricardo and Matouschek, Niko},
  journal={The RAND Journal of Economics},
  volume={38},
  number={4},
  pages={1070--1089},
  year={2007},
  publisher={Wiley Online Library}
}

@article{amador2013theory,
  title={The theory of optimal delegation with an application to tariff caps},
  author={Amador, Manuel and Bagwell, Kyle},
  journal={Econometrica},
  volume={81},
  number={4},
  pages={1541--1599},
  year={2013},
  publisher={Wiley Online Library}
}

@article{ausubel1989reputation,
  title={Reputation in bargaining and durable goods monopoly},
  author={Ausubel, Lawrence M and Deneckere, Raymond J},
  journal={Econometrica: Journal of the Econometric Society},
  pages={511--531},
  year={1989},
  publisher={JSTOR}
}

@article{ali2023sequential,
  title={Sequential veto bargaining with incomplete information},
  author={Ali, S Nageeb and Kartik, Navin and Kleiner, Andreas},
  journal={Econometrica},
  volume={91},
  number={4},
  pages={1527--1562},
  year={2023},
  publisher={Wiley Online Library}
}

@article{alonso2008optimal,
  title={Optimal delegation},
  author={Alonso, Ricardo and Matouschek, Niko},
  journal={The Review of Economic Studies},
  volume={75},
  number={1},
  pages={259--293},
  year={2008},
  publisher={Wiley-Blackwell}
}

@article{bag2026signaling,
  title={Signaling in repeated delegation},
  author={Bag, Parimal and Suen, Wing},
  journal={Journal of Economic Theory},
  pages={106275},
  year={2026},
  publisher={Elsevier}
}

@article{bagnoli2005log,
  title={Log-concave probability and its applications},
  author={Bagnoli, Mark and Bergstrom, Ted},
  journal={Economic theory},
  volume={26},
  number={2},
  pages={445--469},
  year={2005},
  publisher={Springer}
}

@article{brzustowski2023smart,
  title={Smart contracts and the coase conjecture},
  author={Brzustowski, Thomas and Georgiadis-Harris, Alkis and Szentes, Bal{\'a}zs},
  journal={American Economic Review},
  volume={113},
  number={5},
  pages={1334--1359},
  year={2023},
  publisher={American Economic Association 2014 Broadway, Suite 305, Nashville, TN 37203}
}

@article{bester2001contracting,
  title={Contracting with imperfect commitment and the revelation principle: the single agent case},
  author={Bester, Helmut and Strausz, Roland},
  journal={Econometrica},
  volume={69},
  number={4},
  pages={1077--1098},
  year={2001},
  publisher={Wiley Online Library}
}

@article{bester2007contracting,
  title={Contracting with imperfect commitment and noisy communication},
  author={Bester, Helmut and Strausz, Roland},
  journal={Journal of Economic Theory},
  volume={136},
  number={1},
  pages={236--259},
  year={2007},
  publisher={Elsevier}
}

@article{board2014outside,
  title={Outside options and the failure of the Coase conjecture},
  author={Board, Simon and Pycia, Marek},
  journal={American Economic Review},
  volume={104},
  number={2},
  pages={656--671},
  year={2014},
  publisher={American Economic Association 2014 Broadway, Suite 305, Nashville, TN 37203}
}

@article{bulow1982durable,
  title={Durable-goods monopolists},
  author={Bulow, Jeremy I},
  journal={Journal of political Economy},
  volume={90},
  number={2},
  pages={314--332},
  year={1982},
  publisher={The University of Chicago Press}
}

@article{chen2022dynamic,
  title={Dynamic delegation with a persistent state},
  author={Chen, Yi},
  journal={Theoretical Economics},
  volume={17},
  number={4},
  pages={1589--1618},
  year={2022},
  publisher={Wiley Online Library}
}

@article{coase1972durability,
  title={Durability and monopoly},
  author={Coase, Ronald H},
  journal={The Journal of Law and Economics},
  volume={15},
  number={1},
  pages={143--149},
  year={1972},
  publisher={The University of Chicago Law School}
}

@article{crawford1982strategic,
  title={Strategic information transmission},
  author={Crawford, Vincent P and Sobel, Joel},
  journal={Econometrica: Journal of the Econometric Society},
  pages={1431--1451},
  year={1982},
  publisher={JSTOR}
}

@article{doval2024optimal,
  title={Optimal mechanism for the sale of a durable good},
  author={Doval, Laura and Skreta, Vasiliki},
  journal={Theoretical Economics},
  volume={19},
  number={2},
  pages={865--915},
  year={2024},
  publisher={Wiley Online Library}
}

@article{doval2022mechanism,
  title={Mechanism design with limited commitment},
  author={Doval, Laura and Skreta, Vasiliki},
  journal={Econometrica},
  volume={90},
  number={4},
  pages={1463--1500},
  year={2022},
  publisher={Wiley Online Library}
}

@article{fudenberg1985infinite,
  title={Infinite-horizon models of bargaining with one-sided incomplete information},
  author={Fudenberg, Drew and Levine, David and Tirole, Jean},
  journal={Game-theoretic models of bargaining},
  pages={73--98},
  year={1985}
}

@article{freixas1985planning,
  title={Planning under incomplete information and the ratchet effect},
  author={Freixas, Xavier and Guesnerie, Roger and Tirole, Jean},
  journal={The review of economic studies},
  volume={52},
  number={2},
  pages={173--191},
  year={1985},
  publisher={Wiley-Blackwell}
}

@article{guo2016dynamic,
  title={Dynamic delegation of experimentation},
  author={Guo, Yingni},
  journal={American Economic Review},
  volume={106},
  number={8},
  pages={1969--2008},
  year={2016},
  publisher={American Economic Association 2014 Broadway, Suite 305, Nashville, TN 37203}
}

@article{golosov2014dynamic,
  title={Dynamic strategic information transmission},
  author={Golosov, Mikhail and Skreta, Vasiliki and Tsyvinski, Aleh and Wilson, Andrea},
  journal={Journal of Economic Theory},
  volume={151},
  pages={304--341},
  year={2014},
  publisher={Elsevier}
}

@article{gul1986foundations,
  title={Foundations of dynamic monopoly and the Coase conjecture},
  author={Gul, Faruk and Sonnenschein, Hugo and Wilson, Robert},
  journal={Journal of economic Theory},
  volume={39},
  number={1},
  pages={155--190},
  year={1986},
  publisher={Elsevier}
}

@article{guo2021dynamic,
  title={Dynamic allocation without money},
  author={Guo, Yingni and H{\"o}rner, Johannes},
  journal={Working Paper},
  year={2021}
}

@article{horner2026dynamic,
  title={Dynamic Screening of Buyers With Heterogeneous Purchase Frequency},
  author={H{\"o}rner, Johannes and Sanktjohanser, Anna},
  journal={Econometrica},
  volume={94},
  number={4},
  pages={1245--1278},
  year={2026},
  publisher={Wiley Online Library}
}

@article{hart1988contract,
  title={Contract renegotiation and Coasian dynamics},
  author={Hart, Oliver D and Tirole, Jean},
  journal={The Review of Economic Studies},
  volume={55},
  number={4},
  pages={509--540},
  year={1988},
  publisher={Wiley-Blackwell}
}

@techreport{holmstrom1980theory,
  title={On the theory of delegation},
  author={Holmstrom, Bengt},
  year={1980},
  institution={Discussion Paper}
}

@article{kartik2009strategic,
  title={Strategic communication with lying costs},
  author={Kartik, Navin},
  journal={The Review of Economic Studies},
  volume={76},
  number={4},
  pages={1359--1395},
  year={2009},
  publisher={Wiley-Blackwell}
}

@article{kartik2021delegation,
  title={Delegation in veto bargaining},
  author={Kartik, Navin and Kleiner, Andreas and Van Weelden, Richard},
  journal={American Economic Review},
  volume={111},
  number={12},
  pages={4046--4087},
  year={2021},
  publisher={American Economic Association, 2014 Broadway, Suite 305, Nashville, TN 37203}
}

@article{kovavc2009stochastic,
  title={Stochastic mechanisms in settings without monetary transfers: The regular case},
  author={Kov{\'a}{\v{c}}, Eugen and Mylovanov, Tymofiy},
  journal={Journal of Economic Theory},
  volume={144},
  number={4},
  pages={1373--1395},
  year={2009},
  publisher={Elsevier}
}

@article{kolotilin2025persuasion,
  title={Persuasion meets delegation},
  author={Kolotilin, Anton and Zapechelnyuk, Andriy},
  journal={Econometrica},
  volume={93},
  number={1},
  pages={195--228},
  year={2025},
  publisher={Wiley Online Library}
}

@article{kleiner2021extreme,
  title={Extreme points and majorization: Economic applications},
  author={Kleiner, Andreas and Moldovanu, Benny and Strack, Philipp},
  journal={Econometrica},
  volume={89},
  number={4},
  pages={1557--1593},
  year={2021},
  publisher={Wiley Online Library}
}

@article{kleiner2022optimal,
  title={Optimal delegation in a multidimensional world},
  author={Kleiner, Andreas},
  journal={arXiv preprint arXiv:2208.11835},
  year={2022}
}

@article{kostadinov2026regret,
  title={Regret in durable-good monopoly},
  author={Kostadinov, Rumen},
  journal={Theoretical Economics},
  volume={21},
  number={2},
  pages={615--667},
  year={2026},
  publisher={Wiley Online Library}
}

@article{krishna2001model,
  title={A model of expertise},
  author={Krishna, Vijay and Morgan, John},
  journal={The Quarterly Journal of Economics},
  volume={116},
  number={2},
  pages={747--775},
  year={2001},
  publisher={MIT Press}
}

@article{laiho2026coasian,
  title={Coasian dynamics and endogenous learning},
  author={Laiho, Tuomas and Salmi, Julia},
  journal={Journal of Economic Theory},
  pages={106136},
  year={2026},
  publisher={Elsevier}
}

@article{laffont1988dynamics,
  title={The dynamics of incentive contracts},
  author={Laffont, Jean-Jacques and Tirole, Jean},
  journal={Econometrica: Journal of the Econometric Society},
  pages={1153--1175},
  year={1988},
  publisher={JSTOR}
}

@article{li2022sequentially,
  title={Sequentially optimal pricing under informational robustness},
  author={Li, Zihao and Libgober, Jonathan and Mu, Xiaosheng},
  journal={arXiv preprint arXiv:2202.04616},
  year={2022}
}

@article{lipnowski2020repeated,
  title={Repeated delegation},
  author={Lipnowski, Elliot and Ramos, Joao},
  journal={Journal of Economic Theory},
  volume={188},
  pages={105040},
  year={2020},
  publisher={Elsevier}
}

@article{melumad1991communication,
  title={Communication in settings with no transfers},
  author={Melumad, Nahum D and Shibano, Toshiyuki},
  journal={The RAND Journal of Economics},
  pages={173--198},
  year={1991},
  publisher={JSTOR}
}

@article{nava2019differentiated,
  title={Differentiated durable goods monopoly: a robust Coase conjecture},
  author={Nava, Francesco and Schiraldi, Pasquale},
  journal={American Economic Review},
  volume={109},
  number={5},
  pages={1930--1968},
  year={2019},
  publisher={American Economic Association 2014 Broadway, Suite 305, Nashville, TN 37203}
}

@article{ortner2017durable,
  title={Durable goods monopoly with stochastic costs},
  author={Ortner, Juan},
  journal={Theoretical Economics},
  volume={12},
  number={2},
  pages={817--861},
  year={2017},
  publisher={Wiley Online Library}
}

@article{skreta2015optimal,
  title={Optimal auction design under non-commitment},
  author={Skreta, Vasiliki},
  journal={Journal of Economic Theory},
  volume={159},
  pages={854--890},
  year={2015},
  publisher={Elsevier}
}

@article{skreta2006sequentially,
  title={Sequentially optimal mechanisms},
  author={Skreta, Vasiliki},
  journal={The Review of Economic Studies},
  volume={73},
  number={4},
  pages={1085--1111},
  year={2006},
  publisher={Wiley-Blackwell}
}

@article{stokey1981rational,
  title={Rational expectations and durable goods pricing},
  author={Stokey, Nancy L},
  journal={The Bell Journal of Economics},
  pages={112--128},
  year={1981},
  publisher={JSTOR}
}

@article{sugaya2021revelation,
  title={The revelation principle in multistage games},
  author={Sugaya, Takuo and Wolitzky, Alexander},
  journal={The Review of Economic Studies},
  volume={88},
  number={3},
  pages={1503--1540},
  year={2021},
  publisher={Oxford University Press}
}

@article{wang2026coasian,
  title={A Coasian Theory of Coarse Product Lines},
  author={Wang, Michael},
  journal={Working Paper},
  year={2026}
}
\addcontentsline{toc}{section}{References}

\end{document}